\documentclass[a4paper,fleqn]{./els-cas-templates/cas-sc}

\usepackage[authoryear,longnamesfirst]{natbib}

\ExplSyntaxOn
\ProvideDocumentCommand \IfBlankF { m +m }
  { \tl_if_blank:nF {#1} {#2} }
\ExplSyntaxOff

\usepackage[utf8]{inputenc}%
\usepackage[T1]{fontenc}%
\usepackage{graphicx}%
\usepackage{multirow}%
\usepackage{amsmath,amssymb,amsfonts}%
\usepackage{amsthm}%
\usepackage{xspace}
\usepackage[capitalize]{cleveref}
\usepackage{mathrsfs}%
\usepackage[title]{appendix}%
\usepackage{xcolor}%
\usepackage{textcomp}%
\usepackage{manyfoot}%
\usepackage{booktabs}%
\usepackage[vlined,linesnumbered,boxruled]{algorithm2e}%
\SetAlFnt{\small}
\usepackage{algpseudocode}%
\usepackage{listings}%
\usepackage{tabularx}%
\usepackage{makecell}%
\usepackage{arydshln}%
\usepackage{xspace}%
\usepackage{enumitem}%
\usepackage{tikz}%
\usepackage{pgfplots}%
\pgfplotsset{compat=1.18}%
\usetikzlibrary{arrows, automata, shapes, positioning, tikzmark, patterns, calc, decorations, matrix}%
\tikzset{cross/.style={cross out, draw=black, minimum size=2*(#1-\pgflinewidth),
         inner sep=0pt, outer sep=0pt}}%
\usepackage{subcaption}%
\usepackage{bussproofs}%
\usepackage{mathpartir}
\usepackage{bm}%
\usepackage{forest}
\usepackage{soul}%
\definecolor{hlcolor}{HTML}{
    E3D7D4
}
\sethlcolor{hlcolor}

\definecolor{darkblue}{rgb}{0.0, 0.0, 0.55}
\definecolor{darkgreen}{rgb}{0.0, 0.55, 0.13}
\definecolor{darkred}{rgb}{0.55, 0.0, 0.0}
\definecolor{darkviolet}{rgb}{0.58, 0.0, 0.83}
\definecolor{lightblue}{rgb}{0.68, 0.85, 0.9}
\usepackage{lstrocq}

\usepackage{lipsum}

\def\tsc#1{\csdef{#1}{\textsc{\lowercase{#1}}\xspace}}
\tsc{WGM}
\tsc{QE}

\newtheorem{theorem}{Theorem}
\newtheorem{corollary}{Corollary}
\newtheorem{lemma}[theorem]{Lemma}
\newdefinition{rmk}{Remark}
\newtheorem{example}{Example}
\newtheorem{definition}{Definition}
\newtheorem{conjecture}{Conjecture}
\newproof{pf}{Proof}
\newproof{pot}{Proof of Theorem \ref{thm}}

\AddToHook{env/lemma/begin}{\crefalias{theorem}{lemma}}

\crefname{algorithm}{Procedure}{Procedures}
\crefname{algocf}{Procedure}{Procedures}
\Crefname{algorithm}{Procedure}{Procedures}

\NewDocumentCommand{\mynote}{%
  m 
  m 
}{{\color{red} \fbox{\bfseries\sffamily\scriptsize#1}
    {\small$\blacktriangleright$\textsf{\emph{#2}}$\blacktriangleleft$}}~}

\NewDocumentCommand\tType{}{\Box\xspace}

\NewDocumentCommand\prodT{
  m 
  m 
}{\Pi (#1 : \tType).\ #2}

\makeatletter
\DeclareDocumentCommand \galinferrule { o m m }{%
  \IfValueTF{#1}%
  {\mpr@inferstar*[right=#1]{#2}{#3}%
   \def\@currentlabelname{\textsc{#1}}}%
  {\mpr@inferstar*{#2}{#3}}}
\makeatother

\NewDocumentCommand\contextsep{}{\operatorname{|}}

\NewDocumentCommand\wfterm%
    { m 
      m 
      m 
      m 
    }{#1 \contextsep #2 \vdash #3 : #4}
    \NewDocumentCommand\wfsubst%
    { m 
      m 
      m 
    }{#1 \vdash #2 : #3}
\NewDocumentCommand\hasTableau{
  m 
  m 
  m 
}{\ensuremath{\mathsf{hasTableau}_{#1}(#2,#3)}}
\NewDocumentCommand\mono{
  m 
  O{} 
  O{} 
}{\ensuremath{{[\![ #1 ]\!]^{\IfBlankF{#2}{#2}}_{\IfBlankF{#3}{#3}}}}}
\NewDocumentCommand\erasure{
  m 
  O{\theta} 
  O{\nu} 
}{\ensuremath{| #1 |^{\IfBlankF{#2}{#2}}_{\IfBlankF{#3}{#3}}}}
\NewDocumentCommand\lift{
  m 
}{\ensuremath{\uparrow #1}}

\NewDocumentCommand\tff{
  m 
}{\text{\color{RoyalBlue}\sffamily #1}}
\NewDocumentCommand\fol{
  m 
}{\text{\color{RedOrange}\bf #1}}

\NewDocumentCommand\interpFol{
  m 
  O{} 
}{\fol{$\mathfrak{#1}$}\textsubscript{$\IfBlankF{#2}{#2}$}}

\NewDocumentCommand\interpTff{
  m 
  O{} 
  O{} 
}{\tff{$\mathfrak{#1}$}\textsubscript{$\IfBlankF{#2}{#2}$}\textsuperscript{$\IfBlankF{#3}{\IfBlankF{#2}{\!\!}#3}$}}
\NewDocumentCommand\isOfType{
  m 
}{\ensuremath{\textsf{is-of-type}_{#1}}}

\newcommand\STAR{{\scalebox{.3}{\tikz{\node[draw,star,star point height=.7em,minimum size=1em]{};} }}}

\newcommand{\myline}[1]{Line~#1}
\newcommand{\mylines}[2]{Lines~#1--#2}

\renewenvironment{proof}{\emph{Proof.}~}{\hfill $\Box$}

\EnableBpAbbreviations
\newcommand{\UICm}[1]{\UIC{$#1$}}
\newcommand{\AXCm}[1]{\AXC{$#1$}}

\newcommand{\BICm}[1]{\BIC{$#1$}}

\newcommand{\QICm}[1]{\QIC{$#1$}}
\newcommand{\RLm}[1]{\RightLabel{$#1$}}

\newcommand{\nat}{\mathbb{N}}

\newcommand{\derivedR}{\mathrel{\hookrightarrow_{\mathcal{R}}}}

\def\land{\wedge}

\def\lor{\vee}

\newcommand{\extendedby}{\sqsubseteq}
\newcommand{\strictlyextendedby}{\sqsubset}

\newcommand{\image}[1]{\operatorname{img}(#1)}
\newcommand{\multiplicity}[2]{\operatorname{mult}_{#1}(#2)}

\newcommand{\MapPrec}{<_{Map}}

\newcommand{\openbranches}[2]{\operatorname{open}_{#1}(#2)}

\newcommand{\hlm}[1]{\text{\hl{$#1$}}}
\newcommand{\hlsubst}[1]{\text{\setlength{\fboxsep}{1pt}\colorbox{hlcolor}{$#1$}}}

\newcommand{\ie}{i.e.,\xspace}
\newcommand{\eg}{e.g.,\xspace}
\newcommand{\wrt}{w.r.t.\xspace}

\newcommand{\local}{\emph{local}}

\DeclareMathOperator{\send}{\boldsymbol{!}}
\DeclareMathOperator{\rcv}{\boldsymbol{?}}
\SetKw{Send}{!}
\SetKw{Rcv}{?}
\SetKw{Start}{start}
\SetKw{Kill}{kill}

\DeclareMathOperator{\proofsearch}{\mathtt{proofSearch}}
\DeclareMathOperator{\waitparent}{\mathtt{waitForParent}}
\DeclareMathOperator{\waitchildren}{\mathtt{waitForChildren}}

\newcommand{\parent}{\pi_\text{parent}}

\DeclareMathOperator{\closingsubs}{\Theta}
\DeclareMathOperator{\sent}{\Theta_\text{sent}}
\DeclareMathOperator{\forbidden}{\Theta_\text{forbidden}}
\DeclareMathOperator{\closingrules}{\mathtt{applyClosingRule}}
\DeclareMathOperator{\applyrule}{\mathtt{applyRule}}
\DeclareMathOperator{\applybetarule}{\mathtt{applyBetaRule}}
\DeclareMathOperator{\islocal}{\mathtt{isLocal}}
\DeclareMathOperator{\prune}{\mathtt{prune}}
\newcommand{\cands}{\mathtt{cand}}
\DeclareMathOperator{\hasParent}{\mathtt{hasParent}}
\DeclareMathOperator{\nextApplicableRule}{\mathtt{nextApplicableRule}}
\DeclareMathOperator{\sleep}{\mathtt{sleep}}
\DeclareMathOperator{\sleeping}{\mathtt{sleeping}}
\DeclareMathOperator{\choice}{\mathtt{choice}}
\SetKwProg{Fn}{Function}{}{}
\DeclareMathOperator{\tryon}{\mathtt{try}}
\DeclareMathOperator{\release}{\mathtt{release}}
\DeclareMathOperator{\reply}{\mathtt{reply}}
\DeclareMathOperator{\fail}{\mathtt{fail}}
\DeclareMathOperator{\pop}{\mathtt{pop}}
\DeclareMathOperator{\awaited}{\mathtt{awaited}}
\newcommand{\layers}{\Lambda}
\DeclareMathOperator{\push}{\mathtt{push}}
\DeclareMathOperator{\start}{\mathtt{start}}
\newcommand{\fld}[2]{\mathtt{#1.#2}}
\newcommand{\lay}[4]{\langle #1,#2,#3,#4\rangle}
\DeclareMathOperator{\connect}{\mathtt{connect}}
\DeclareMathOperator{\killchildren}{\mathtt{killChildren}}

\newcommand{\setof}[1]{\left\{#1\right\}}

\newcommand{\open}{\mathtt{open}}
\DeclareMathOperator{\close}{\mathtt{close}}
\DeclareMathOperator{\candidate}{\mathtt{candidate}}
\DeclareMathOperator{\forbid}{\mathtt{forbid}}

\newcommand{\globalsubst}{\emph{global}}

\newcommand{\fv}{\text{FV}}

\alwaysRootAtTop
  {\gdef\scalefactor{#1}\begin{center}\proofSkipAmount \leavevmode}%
  {\scalebox{\scalefactor}{\DisplayProof}\proofSkipAmount \end{center} }

\newcommand{\goeland}{\textsf{Goéland}\xspace}
\newcommand{\goelandplus}{\textsf{Goéland+}}

\newcommand{\zenon}{\textsf{Zenon}}
\newcommand{\zenonmodulo}{\textsf{Zenon Modulo}}

\newcommand{\iprovermodulo}{\textsf{iProver Modulo}}

\newcommand{\dedukti}{\textsf{Dedukti}}
\newcommand{\lambdapi}{\textsf{Lambdapi}}
\newcommand{\coq}{\textsf{Rocq}}
\newcommand{\go}{\textsf{Go}}
\newcommand{\princess}{\textsf{Princess}}

\newcommand{\eprover}{\textsf{E}}
\newcommand{\vampire}{\textsf{Vampire}}
\newcommand{\sctptp}{\textsf{SC-TPTP}}
\newcommand{\DMT}{\textsf{DMT}}
\newcommand{\gs}{\textsf{GS3}}

\newcommand{\rewrites}{\longrightarrow}

\newcommand{\rewritespos}{\rewrites_{+}}
\newcommand{\rewritesneg}{\rewrites_{-}}

\usepackage{thmtools, thm-restate}

\makeatletter
\let\origsubsection\subsection
\renewcommand\subsection{\@ifstar{\starsubsec}{\nostarsubsec}}
\newcommand\nostarsubsec[1]{\origsubsection{#1}\subsecpostlude}
\newcommand\starsubsec[1]{\origsubsection*{#1}\subsecpostlude}
\newcommand\subsecpostlude{%
  \vspace{.5\baselineskip}
}
\makeatother

\begin{document}

\let\WriteBookmarks\relax
\def\floatpagepagefraction{1}
\def\textpagefraction{.001}

\shorttitle{\goeland{}: A Concurrent, Certifying, and Complete Tableau-Based First-Order Theorem Prover}    

\shortauthors{J. Cailler, D. Delahaye, O. Hermant, S. Robillard, and J. Rosain}

\title[mode = title]{\goeland : A
Concurrent, Certifying, and Complete Tableau-Based First-Order Theorem Prover}
\let\goelandMainPrelimsTitle\casprelimstitle
\hypersetup{pdftitle={Goéland: A Concurrent, Certifying, and Complete Tableau-Based First-Order Theorem Prover}}

\author[1]{Julie Cailler}[orcid=0000-0002-6665-8089]
\cormark[1]
\ead{julie.cailler@loria.fr}
\ead[url]{https://jcailler.github.io/}

\author[2]{David Delahaye}[orcid=0000-0003-4779-1359]
\ead{david.delahaye@lirmm.fr}
\ead[url]{https://delahayd.github.io/homepage/}

\author[3]{Olivier Hermant}[orcid=0000-0001-6233-1903]
\ead{olivier.hermant@minesparis.psl.eu}
\ead[url]{https://www.minesparis.psl.eu/annuaire-de-la-recherche/chercheur/olivier-hermant/}

\author[2]{Simon Robillard}[orcid=0000-0003-4751-380X]
\ead{simon.robillard@lirmm.fr}
\ead[url]{https://simon-robillard.net/}

\author[4]{Johann Rosain}[orcid=0000-0003-1719-2654]
\ead{johann.rosain@inria.fr}
\ead[url]{https://jrosain.gitlabpages.inria.fr/www/}

\affiliation[1]{organization={University of Lorraine, CNRS, Inria, LORIA},
            city={Nancy},
            country={France}}

\affiliation[2]{organization={LIRMM, Univ Montpellier, CNRS},
            city={Montpellier},
            country={France}}

\affiliation[3]{organization={CRI, Mines Paris, PSL University},
            city={Paris},
            country={France}}

\affiliation[4]{organization={Nantes Université, École Centrale Nantes, CNRS, INRIA, LS2N, UMR 6004},
            city={Nantes},
            country={France}}

\cortext[1]{Corresponding author}



\begin{abstract}
Free-variable tableaux provide a natural framework for automated reasoning on
first-order formulas, but eager branch closure raises a fundamental
completeness issue: instantiating variables shared by several branches may
prevent the remaining branches from closing. We present \goeland{}, a
concurrent, certifying first-order theorem prover based on a destructive
tableau proof-search procedure. Branches are explored independently and
exchange candidate closing substitutions through an agreement mechanism.
Nested agreement layers reconcile these substitutions, while backtracking and
the recording of unsuccessful candidates allow proof search to recover from
incompatible instantiations. We prove the completeness of this non-monotonic
procedure using iterative deepening on quantifier-rule applications and a
well-founded ordering on mappings into a reference closed tableau. This
argument addresses eager closure directly, without relying on a separate
global-closure procedure. We describe the implementation in Go, where
lightweight concurrent processes communicate through channels, together with
extensions for deduction modulo theory, equality reasoning, and rank-1
polymorphism. Finally, proof reconstruction and deskolemization translate
free-variable tableau proofs into sequent-calculus proofs, from which
\goeland{} produces certificates for \coq{}, \lambdapi{}, and \sctptp{}.
The resulting architecture combines concurrent proof search with a complete
search strategy and independently checkable proof output.
\end{abstract}


\begin{highlights}
\item We present a concurrent procedure addressing fairness issues in tableau proof search.
\item We prove completeness of destructive tableau proof search with eager closure.
\item We extend the procedure to deduction modulo theory and rank-1 polymorphism.
\item We describe a deskolemization strategy for producing checkable proof certificates.
\item We implement and evaluate these techniques in the Goéland theorem prover.
\end{highlights}


\maketitle



\section{Introduction}
\label{sec:introduction}

Clausal proof techniques have been successful in automated theorem proving, but some
applications benefit from reasoning directly on non-clausal formulas or require proofs in
a sequent calculus~\citep{otten2016nanocop}.
Tableau-based provers~\citep{reinhold1999tableaux},
based on the method introduced by~\citet{beth1962tableaux,hintikka1955tableaux}, support
these needs by retaining the logical structure of formulas during proof search. The main
difference of the calculi implemented by these tools w.r.t. the sequent calculus is in the
treatment of universal formulas. In these formulas, instead of directly replacing
quantified variables with ground terms, \emph{free variables}\footnote{Also called
  \emph{rigid variables} or \emph{meta variables} in the literature.} are introduced to
act like ``holes'' awaiting an instantiation until an \emph{informed} decision can be
made. This is the role of \emph{closure} rules, which substitute only the \emph{required}
free variables to close a branch of the proof tree. This step is said \emph{destructive}
as it affects other branches that share the instantiated free variables. The main
difficulty arises from \emph{eager closure}, the strategy of closing a branch as soon as
possible: a closing substitution may prevent other branches from closing, while closing
the branch also prevents further expansion from revealing alternative substitutions. Even
changing the order in which branches are explored may therefore be insufficient to ensure
fair and complete proof search.


Concurrency helps implement fair exploration by allowing branches to progress
independently and exchange candidate closing substitutions. These substitutions
can be compared to detect agreements or conflicts early, helping the search
recover from incompatible choices. Concurrency alone, however, does not resolve
the completeness issues caused by eager closure. Completeness relies on a more
elaborate mechanism combining bounded search with iterative deepening and
restarts, nested agreement layers, backtracking, and the recording of previously
explored unsuccessful candidates. Together, these mechanisms allow the search
to revisit closure choices and resume expansion when needed.

This paper builds upon the doctoral thesis of~\citet{cailler2023designing},
which described a concurrent proof-search procedure for first-order analytic
tableaux and its implementation in a tool called
\goeland{}.\footnote{\url{https://github.com/GoelandProver/Goeland}}
We refine the proof-search procedure and its completeness proof, establish
soundness and completeness results for rank-1 polymorphism, improve
deskolemization, extend the available proof formats, and improve the
performance of \goeland{}.
The main contributions of this paper are the following:
\begin{itemize}
\item Our central contribution is a completeness proof for a destructive
free-variable tableau proof-search procedure with eager closure. Explicit
completeness arguments for this search strategy remain comparatively
underdeveloped in the literature, as discussed below. The proof accounts for
backtracking and the prohibition of unsuccessful closing substitutions, rather
than replacing eager closure with global closure. Although developed for
\goeland{}, this approach may also provide a basis for completeness arguments
for other tableau-oriented proof-search methods with destructive instantiation
and eager closure.
\item We present the concurrent procedure and its implementation, extending the agreement
  mechanism of~\citet{cailler2022goeland} with nested layers that reconcile candidate
  substitutions. We also describe the completeness-preserving extensions of the
  procedure to rank-1 polymorphism and equality reasoning, as well as its extension for
  deduction modulo theory.
\item We describe proof reconstruction and deskolemization into a sequent calculus with
  freshness conditions, required by the management of existential quantifiers in a
  free-variable tableau method, which parameterizes Skolem symbols using a subset of the
  free variables of a branch in order to retain soundness. This proof extraction supports
  the production of independently checkable certificates for \coq{}, \lambdapi{}, and
  \sctptp{}, and we evaluate the implementation on first-order benchmarks.
\end{itemize}

Among these extensions, deduction modulo theory deserves particular emphasis.
Initiated more than twenty years ago by~\citet{dowek2003theoremprovingmodulo}, it
incorporates computation into deduction by expressing part of a theory through
rewrite rules on terms and propositions. This idea has had an important impact
on interoperability between logical systems: its extension to the
$\lambda\Pi$-calculus modulo theory underlies
\dedukti{}~\citep{assaf2016dedukti} and
\lambdapi{}~\citep{hondet2020rewriting,blanqui2023modular}, which provide a common
framework for representing and checking proofs from different logics and proof
systems.

Deduction modulo theory also has a substantial role in automated theorem
proving. The seminal paper by~\citet{dowek2003theoremprovingmodulo} already
proposes its integration into resolution through \emph{Extended Narrowing and
Resolution}, also called \emph{resolution modulo}. An earlier study involving
some of the present authors, published in the
\emph{Journal of Automated Reasoning}~\citep{burel2020DMT}, demonstrates the
practical benefits of deduction modulo theory in automated provers. The
implementation presented here provides further evidence of these benefits in a
concurrent tableau setting: enabling deduction modulo theory in \goeland{} improves its proof-search performance on the TPTP library~\citep{stucliffe2017TPTP}, both in number of theorems proved and in time, with the largest gains on the domains whose axioms are well suited to rewriting.

The remainder of this introduction reviews related work.
Section~\ref{sec:context} introduces the tableau calculus and the fairness
challenges. Sections~\ref{sec:procedure} and~\ref{sec:completeness} present the
proof-search procedure and its completeness proof, respectively.
Sections~\ref{sec:polymorphism} and~\ref{sec:dmt} discuss the extensions to rank-1
polymorphism and deduction modulo theory. Section~\ref{sec:certif} examines
proof certification under different Skolemization strategies, using shallow
and deep embeddings. Section~\ref{sec:implementation} describes the concurrent
implementation in \goeland{}, including proof extraction and export.
Section~\ref{sec:experiments} presents the experimental evaluation, and
Section~\ref{sec:conclusion} concludes.

\paragraph{Related Work.}
Completeness of a tableau calculus and completeness of a particular
proof-search procedure are distinct results. In particular, an MGU closure
rule specifies how a branch may be closed, but does not by itself require
closure as soon as possible. Fitting treats free-variable tableau rules and
their implementation separately~\citep[Sections~7.4--7.5]{DBLP:books/daglib/0082098}.
\citet[Definitions~3.16--3.17 and the subsequent discussion]{reiner2001tableaux}
explicitly explains why fair expansion alone does not ensure completeness in
the presence of destructive closure, and discusses both global closure and
iterative deepening with backtracking over closure choices.

A particularly relevant implementation is leanTAP, which combines depth-first
search, eager closure, a bound on free variables, and Prolog
backtracking~\citep[Section~2]{beckert1995leantap}. Its completeness argument is
not restricted to a global-closure variant:
\citet[Section~7.3, Theorem~9 and the subsequent proof sketch]{beckert1995leantap}
first consider a variant without early closure, then explain how to transform
its expansion sequence into a successful execution of the original program,
including backtracking over closing substitutions. This argument establishes
an important precedent for reasoning about eager closure. The procedure
studied here has a different control structure: candidate substitutions are
reconciled through nested agreement layers, with twins and scoped forbidden
candidates. Our completeness proof addresses the interaction of these
mechanisms with eager closure directly.

Other approaches retain closing alternatives without committing to destructive
instantiations during expansion. Incremental closure~\citep[Sections~2--3]{giese2001incremental}
computes and combines sets of closing instantiations; completeness follows from
fair expansion and the detection of a substitution closing all branches.
Princess~\citep{rummer2008constraint} follows a related constraint-based approach,
combining first-order reasoning with linear integer arithmetic. Its stated
completeness results concern function-free first-order logic and specified
fragments of the combined theory; they should be distinguished from completeness
for unrestricted first-order tableaux. Zenon takes a different non-destructive
approach~\citep[Sections~2.1--2.2]{delahaye2007zenon}, using free variables to guide
the generation of quantified instances and pruning. The closure mechanisms and
their search implications are discussed further in
\cref{sec:sequential_approaches}.

Backtracking can also be avoided by changing the search discipline or the
calculus. For free-variable clausal tableaux,
\citet[Section~5, Theorem~5.1]{beckert2003depth} gives a complete depth-first
procedure based on tableau subsumption, weight orderings, and reconstruction
steps that recover information affected by destructive instantiation. The
disconnection method~\citep{billon1996disconnection} and the confluent connection
calculus~\citep{baumgartner1999confluent} instead develop proof-confluent
alternatives to conventional unification-based search. These results address
related fairness problems under different calculi or control regimes; the
present work retains destructive instantiation and eager closure in the layered
agreement procedure implemented by \goeland{}.

Finally, regarding concurrent theorem proving, the survey
by~\citet{bonacina2018parallel} distinguishes between \emph{multi-search},
in which processes follow different search plans, and \emph{distributed search},
in which they divide the search space among themselves.
Following this classification, \goeland{} performs a distributed search,
assigning different branches of the same tableau to concurrent
processes.



\section{Context}
\label{sec:context}

This section introduces preliminary definitions and the main challenges that a
tableau proof-search procedure must address when combining destructive
instantiation with eager closure.

\subsection{Preliminary Definitions}

In this section, we present some basic notions concerning tableaux and
derivations, which will be needed throughout the rest of the
paper.

We assume a standard (refutationally complete) set of first-order inference rules (see
\cref{fig:rulesTableau}) composed of $\alpha$-rules (unary propositional inferences),
$\beta$-rules (binary propositional inferences), $\gamma$-rules (reapplicable quantifier rules
introducing free variables), $\delta$-rules (quantifier rules introducing Skolem symbols), and
$\odot$-rules (closure rules). We restrict closure by unification to atomic formulas.

A \emph{tableau} $(T, \sigma)$ for a formula $F$ is a pair consisting of a tree
$T$, whose nodes are decorated with sets of formulas, and a finite substitution
$\sigma$ for free variables. The tree records formula labels without applying
the accumulated substitution; its current interpretation is $\sigma(T)$,
obtained by applying $\sigma$ to every label. Substitutions act on terms and
formulas in the usual capture-avoiding way and leave bound variables unchanged.

A branch in a tableau $(T, \sigma)$ is said to be \emph{closed} if it contains
$\bot$, $\neg\top$, or two literals $P$ and $\neg Q$, where $P$ and $Q$ are
atomic formulas such that $\sigma(P) = \sigma(Q)$. Otherwise, the branch is
\emph{open}. The set of open branches of $(T, \sigma)$ is denoted
$\openbranches{\sigma}{T}$. The tableau is closed if all its branches are closed,
\ie $\openbranches{\sigma}{T} = \emptyset$.

We compose substitutions in application order: for any term or formula $E$,
$(\sigma\circ\theta)(E)=\theta(\sigma(E))$. For example, if $\sigma=\setof{X\mapsto f(Y)}$ and
$\theta=\setof{Y\mapsto a}$, then $\sigma\circ\theta$ maps $X$ to $f(a)$ and $Y$
to $a$. Thus a new substitution refines the current instantiation rather than
replacing an earlier assignment independently.

For each inference rule $\mathcal{R}$, we define a binary relation
$\derivedR$ on tableaux. Rule applicability and side conditions are evaluated
in the current tableau $\sigma(T)$. To retain the uninstantiated labels in $T$,
expansion at an occurrence $P$ appends a conclusion $C$ such that $\sigma(C)$
is the corresponding conclusion of the rule applied to $\sigma(P)$.
Specifically, $(T,\sigma)\derivedR(T',\sigma')$ if and only if one of the
following cases holds:
\begin{itemize}
\item $\mathcal{R}$ is a unary ($\alpha$, $\gamma$, or $\delta$) rule applied
  to an occurrence $P$ on an open branch. The tree $T'$ is obtained by adding
  its conclusion $C$ at the leaf of that branch, and $\sigma'=\sigma$.
\item $\mathcal{R}$ is a binary ($\beta$) rule applied to an occurrence $P$
  on an open branch. The tree $T'$ is obtained by extending that branch with
  two child nodes decorated with the respective conclusions $C_1$ and $C_2$,
  and $\sigma'=\sigma$.
\item $\mathcal{R}$ is a closure rule for literals $P,\neg Q$ on a branch,
  where $P,Q$ are atomic. An idempotent most general unifier $\theta$ of
  $\sigma(P)$ and $\sigma(Q)$ is computed with the occurs check, using only
  variables of this pair. Then $T'=T$ and $\sigma'=\sigma\circ\theta$.
  Closure by $\bot$ or $\neg\top$ requires no instantiation and leaves both
  $T$ and $\sigma$ unchanged.
\end{itemize}
A new closing substitution acts on all branches through $\sigma'$. Since it is
applied after $\sigma$, it preserves every complementary pair already made
identical by $\sigma$, and hence preserves previous closures within a derivation.

The $\gamma$-rule introduces a free variable fresh for the entire derivation.  For the basic
$\delta$-rule shown in \cref{fig:rulesTableau}, the Skolem symbol is also fresh for the entire
derivation, and its arguments are all free variables of the current branch in $T$. This
rule is further discussed in \cref{sec:certif}, which introduces liberalized Skolemization
strategies with their own free-variable dependency and symbol-reuse conditions.

\begin{figure*}
    \begin{center}
        \framebox[\textwidth]{
            \parbox{\textwidth}{
                \begin{subfigure}{\textwidth}
                    \begin{minipage}{.33\textwidth}
                        \begin{prooftree}
                            \rootAtTop
                            \AXCm{\odot}
                            \RLm{\odot_\bot}
                            \UICm{\bot}
                        \end{prooftree}
                    \end{minipage}\hfill
                    \begin{minipage}{.33\textwidth}
                        \begin{prooftree}
                            \rootAtTop
                            \AXCm{\odot}
                            \RLm{\odot_{\neg\top}}
                            \UICm{\neg\top}
                        \end{prooftree}
                    \end{minipage}\hfill
                    \begin{minipage}{.33\textwidth}
                        \begin{prooftree}
                            \rootAtTop
                            \AXCm{\sigma}
                            \RLm{\odot_\sigma, P\sigma = Q\sigma}
                            \UICm{P, \neg Q}
                        \end{prooftree}
                    \end{minipage}
                    \caption{$\odot$--rules}
                \end{subfigure}
                \vspace{.2cm}

                \begin{subfigure}{\textwidth}
                    \begin{minipage}{.2\textwidth}
                        \begin{prooftree}
                            \rootAtTop
                            \AXCm{P}
                            \RLm{\alpha_{\neg\neg}}
                            \UICm{\neg\neg P}
                        \end{prooftree}
                    \end{minipage}\hfill
                    \begin{minipage}{.2\textwidth}
                        \begin{prooftree}
                            \rootAtTop
                            \AXCm{P_1, P_2, \cdots, P_n}
                            \RLm{\alpha_{\land}}
                            \UICm{P_1 \land P_2 \land \cdots \land P_n}
                        \end{prooftree}
                    \end{minipage}\hfill
                    \begin{minipage}{.2\textwidth}
                        \begin{prooftree}
                            \rootAtTop
                            \AXCm{\neg P_1, \neg P_2, \cdots, \neg P_n}
                            \RLm{\alpha_{\neg\lor}}
                            \UICm{\neg(P_1 \lor P_2 \lor \cdots \lor P_n)}
                        \end{prooftree}
                    \end{minipage}\hfill
                    \begin{minipage}{.22\textwidth}
                        \begin{prooftree}
                            \rootAtTop
                            \AXCm{P, \neg Q}
                            \RLm{\alpha_{\neg\Rightarrow}}
                            \UICm{\neg(P \Rightarrow Q)}
                        \end{prooftree}
                    \end{minipage}\hfill
                    \caption{$\alpha$--rules}
                \end{subfigure}

                \vspace{.2cm}

                \begin{subfigure}{\textwidth}
                    \begin{minipage}{.33\textwidth}
                        \begin{prooftree}
                            \rootAtTop
                            \AXCm{P_1}
                            \AXCm{P_2}
                            \AXCm{\cdots}
                            \AXCm{P_n}
                            \RLm{\beta_{\lor}}
                            \QICm{P_1 \lor P_2 \lor \cdots \lor P_n}
                        \end{prooftree}
                    \end{minipage}
                    \begin{minipage}{.33\textwidth}
                        \begin{prooftree}
                            \rootAtTop
                            \AXCm{\neg P}
                            \AXCm{Q}
                            \RLm{\beta_{\Rightarrow}}
                            \BICm{P \Rightarrow Q}
                        \end{prooftree}
                    \end{minipage}
                    \begin{minipage}{.33\textwidth}
                        \begin{prooftree}
                            \rootAtTop
                            \AXCm{\neg P_1}
                            \AXCm{\neg P_2}
                            \AXCm{\cdots}
                            \AXCm{\neg P_n}
                            \RLm{\beta_{\neg\land}}
                            \QICm{\neg(P_1 \land P_2 \land \cdots \land P_n)}
                        \end{prooftree}
                    \end{minipage}

                    \hfill
                    \begin{minipage}{.4\textwidth}
                        \begin{prooftree}
                            \rootAtTop
                            \AXCm{\neg P, \neg Q}
                            \AXCm{P, Q}
                            \RLm{\beta_\Leftrightarrow}
                            \BICm{P \Leftrightarrow Q}
                        \end{prooftree}
                    \end{minipage}
                    \begin{minipage}{.5\textwidth}
                        \begin{prooftree}
                            \rootAtTop
                            \AXCm{P, \neg Q}
                            \AXCm{\neg P, Q}
                            \RLm{\beta_{\neg\Leftrightarrow}}
                            \BICm{\neg(P \Leftrightarrow Q)}
                        \end{prooftree}
                    \end{minipage}
                    \caption{$\beta$--rules}
                \end{subfigure}

                \vspace{.2cm}

                \begin{subfigure}{\textwidth}
                    \begin{minipage}{.45\textwidth}
                        \begin{prooftree}
                            \rootAtTop
                            \AXCm{P[x \mapsto \mathit{sko}(X_1, \dots, X_n)]}
                            \RLm{\delta_{\exists}}
                            \UICm{\exists x.\,P}
                        \end{prooftree}
                    \end{minipage}\hfill
                    \begin{minipage}{.45\textwidth}
                        \begin{prooftree}
                            \rootAtTop
                            \AXCm{\neg P[x \mapsto \mathit{sko}(X_1, \dots, X_n)]}
                            \RLm{\delta_{\neg\forall}}
                            \UICm{\neg\forall x.\,P}
                        \end{prooftree}
                    \end{minipage}
                    \begin{center}
                    With $X_i$ being the free variables of the branch and $\mathit{sko}$ a fresh Skolem symbol.
                    \end{center}
                    \caption{$\delta$--rules}
                \end{subfigure}

                \vspace{.2cm}

                \begin{subfigure}{\textwidth}
                    \begin{minipage}{.45\textwidth}
                        \begin{prooftree}
                            \rootAtTop
                            \AXCm{P[x \mapsto X]}
                            \RLm{\gamma_{\forall}}
                            \UICm{\forall x.\,P}
                        \end{prooftree}
                    \end{minipage}\hfill
                    \begin{minipage}{.45\textwidth}
                        \begin{prooftree}
                            \rootAtTop
                            \AXCm{\neg P[x \mapsto X]}
                            \RLm{\gamma_{\neg\exists}}
                            \UICm{\neg\exists x.\,P}
                        \end{prooftree}
                    \end{minipage}
                    \begin{center}
                    With $X$ being a fresh free variable that does not already appear in the context. 
                    \end{center}

                    \caption{$\gamma$--rules}
                \end{subfigure}
        }}
    \end{center}
    \caption{Rules of the free-variable tableaux calculus.}\label{fig:rulesTableau}
  \end{figure*}

We say that a tableau $(T, \sigma)$ is derived from a formula $F$ if
there exists a finite derivation chain $(T_0, \sigma_0) \derivedR (T_1,
\sigma_1) \derivedR \dots \derivedR (T, \sigma)$, where $T_0$ is the
single-node tree that only contains $F$, and $\sigma_0$ is the empty
substitution.


%

%
The process of applying rules on a tableau $T$ rooted in a formula $F$ to close
its branches is called a \emph{proof search} for $F$. The specification of the
rules used, the order in which they are applied, and other parameters define
the \emph{proof-search procedure}. A closed tableau rooted in $F$ is a
\emph{refutation} of $F$: it establishes that $F$ is unsatisfiable and,
equivalently, that $\neg F$ is valid. To prove the validity of a conjecture $G$,
one therefore constructs a closed tableau rooted in $\neg G$. In the presence
of axioms $A_1,\ldots,A_n$, one instead refutes
$A_1\land\cdots\land A_n\land\neg G$, establishing that the axioms entail $G$.
Throughout this paper, a \emph{proof for $F$} means a refutation of the input
formula $F$, represented by a closed tableau rooted in $F$.

We give a notion of \emph{locality} to free variables in a tableau $(T, \sigma)$, relative to a
node $n$. Let $T_n$ be the subtree rooted in $n$. A free variable $X$ is said to be
\emph{local to $n$} if (i) it is introduced by a $\gamma$-rule in $T_n$ and (ii) for every
$Y \in \mathrm{dom}(\sigma)$ s.t. $Y$ is introduced by a $\gamma$-rule outside $T_n$, $X$ is not in
the subterms of $\sigma(Y)$.

A substitution is said \emph{local} to a node $n$ iff all the variables of its
\emph{domain} are local to $n$. Its images may contain non-local variables: assigning a
local variable $Z$ to $f(U)$ does not itself instantiate $U$. Subsequent substitutions may
instantiate $U$, but preserve a complementary pair already made identical by the local
substitution. Consequently, a branch closed by a substitution local to its node imposes no
new constraint on the non-local substitution, and its closure remains valid under
subsequent compatible instantiations.


An \emph{initial segment} of a rooted tree $T$ is the path from the root to one of its
nodes, represented by its ordered sequence of formulas labeling the nodes along the
path.\footnote{We do not call this a \emph{path} on purpose: two different paths can be
  collapsed by this notion, which is the expected behavior.}  A \emph{branch} (usually
denoted $B$) is an initial segment ending at a leaf.

For two initial segments $S$ and $S'$ in the same tree, we call $S'$ an \emph{extension}
of $S$, and write $S \extendedby S'$, if the multiset of formulas labeling $S$, denoted
$\mathcal{F}(S)$, is included in the one of $S'$, \ie{}
$\mathcal{F}(S) \subseteq \mathcal{F}(S')$. We write $S \strictlyextendedby S'$ if this inclusion is strict. Thus
$\extendedby$ is a partial order on these paths, and $\strictlyextendedby$ is its strict
part. The maximal initial segments of a fixed tree are exactly its branches. These
notions are illustrated in \cref{fig:segment_extension}.


\begin{figure}
    \centering
    \begin{tikzpicture}
        \coordinate (t1_n1) at (0, 0); 
        \coordinate (t1_n2) at (2.5, 0); 
        \coordinate (t1_n3) at (1.25, 1.5); 

        \coordinate (t1_b1_n1) at (0.8, 0.75);
        \coordinate (t1_b1_n2) at (1, 0.25); 
        \coordinate (t1_b1_n3) at (0.4, 0); 

        \coordinate (t1_b2_n1) at (1.5, 0.75);
        \coordinate (t1_b2_n2) at (2, 0.25); 
        \coordinate (t1_b2_n3) at (2.3, 0); 

        \coordinate (t1_b3_n1) at (1.6, 0.25); 
        \coordinate (t1_b3_n2) at (1.4, 0); 

        \draw (t1_n1) -- (t1_n2);
        \draw (t1_n1) -- (t1_n3);
        \draw (t1_n2) -- (t1_n3);
        
        \draw[dashed] (t1_n3) to[out=270, in=45] (t1_b1_n1);
        \draw[dashed] (t1_b1_n1) to[out=225, in=45] (t1_b1_n2);
        \draw[dotted] (t1_b1_n2) to[out=225, in=45] (t1_b1_n3);

        \draw (t1_n3) to[out=270, in=45] (t1_b2_n1);
        \draw (t1_b2_n1) to[out=225, in=45] (t1_b2_n2);
        \draw (t1_b2_n2) to[out=225, in=45] (t1_b2_n3);

        \draw (t1_b2_n1) to[out=225, in=45] (t1_b3_n1);
        \draw (t1_b3_n1) to[out=225, in=45] (t1_b3_n2);  

        \matrix[
            matrix of nodes, 
            draw,
            column sep=0.1cm,
            node/.style={font=tiny},
            column 1/.style={anchor=base west},
            ] at (-2.5, 0.8) {
            $S$  & \coordinate (legend_s1_p1); & \hspace*{1cm} & \coordinate (legend_s1_p2);\\
            $S'$   & \coordinate (legend_s2_p1); & \hspace*{1cm} & \coordinate (legend_s2_p2);\\};

        \coordinate (legend_s2_mid) at ($(legend_s2_p1)!0.66!(legend_s2_p2)$);
        
        \draw[transform canvas={yshift=3pt}] (legend_s1_p1) edge[dashed] (legend_s1_p2);
        \draw[transform canvas={yshift=3pt}] (legend_s2_p1) edge[dashed] (legend_s2_mid);
        \draw[transform canvas={yshift=3pt}] (legend_s2_mid) edge[dotted] (legend_s2_p2);
    \end{tikzpicture}
    \caption{$S$ is an initial segment, $S'$ is a branch, and $S \extendedby S'$}
    \label{fig:segment_extension}
\end{figure}

\subsection{Fairness Challenges}

The fairness challenges encountered in first-order tableaux stem from the existence of
multiple choices at each stage of the proof-search process. Four main sources of
unfairness have been introduced in the literature~\citep{beckert1998analytic,
  reiner2001tableaux}, which can result in an unfair and consequently incomplete
proof-search procedure: (i) the selection of a branch $B$ (\emph{select branch}), (ii)
determining whether $B$ should be closed or expanded (\emph{select mode}), (iii) if $B$ is
to be closed, the choice of a pair of complementary literals and thus a closing
substitution (\emph{select pair}), and (iv) if $B$ is to be expanded, the selection of a
formula to which an expansion rule is applied (\emph{select formula}). Needless to say,
these phenomena can also interact in intricate ways.

\paragraph{Select Branch and Select Formula.}
Two of these cases are easily avoided.
The \emph{select branch} case is pathological: it only occurs if a procedure is clearly unfair, \ie{} one that can abandon an open branch with pending work, for example by working on one branch indefinitely while another one could be closed immediately.
The problem disappears as long as the procedure gives every open branch opportunities to progress.

The \emph{select formula} case is similar. Formula selection must ensure that no rule
application on an open branch is postponed indefinitely. For instance, repeatedly
instantiating $\forall x.\, Q(x)$ while never decomposing $P(a) \land \neg P(a)$ prevents discovery
of the contradiction. This problem can be handled by processing all the formulas, with a
particular care on formulas that introduce free variables to prevent looping on
them.

These two cases only require a fair scheduling, and they mostly matter when combined with the other fairness challenges, \eg{} when a substitution found on one branch prevents the closure of another, which then has to be revisited. The closure and substitution choices discussed next require additional mechanisms.

\paragraph{Select Pair.}
The last two cases are less straightforward. The \textit{select pair} case takes place when two complementary literals, \ie $P$ and $\neg Q$, have been unified by a substitution $\sigma$ such that $\sigma(P) = \sigma(Q)$. In this situation, the closure rule replaces the free variables during the proof search. Therefore, the \emph{select pair} problem can occur when the same closing pair of literals is constantly chosen, forbidding other pairs to be tried. This can lead to conflicts as different possibilities to close a branch may be mutually exclusive: making the ``wrong'' choice, \ie choosing a substitution which does not allow a \globalsubst{} closure, and applying the incorrect substitution to the tableau can make it impossible to immediately perform the next branch closure.

This incompleteness case is illustrated in \cref{fig:select_pair_ok} and \cref{fig:select_pair_ko}. In this example, exploring the left branch produces a substitution that prevents direct closure of the right branch. Reintroducing the original quantified formula with a different free variable is not sufficient to close the right branch, because an applicable (standard) $\delta$-rule creates a new Skolem symbol that will result in a different but equally problematic substitution every time a left branch is explored. Thus, systematically exploring the left branch before the right leads to choosing a closure between $P(X)$ and $\neg P(b)$, and thus to a non-termination of the search. Conversely, exploring the right branch first produces a substitution (which instantiates the free variable $X$ with $a$ rather than $b$) that closes both branches. 

\begin{figure}
    \framebox[\textwidth]{
        \parbox{\textwidth}{
            \begin{subfigure}{\textwidth}
                \input{proofs/select_pair_ok.tex}
                \caption{Proof of $P(a), \neg{}P(b), \forall{}x .\; P(x)\Leftrightarrow\forall{}y \; P(y)$.}
                \label{fig:select_pair_ok}
            \end{subfigure}

            \bigskip

            \begin{subfigure}{\textwidth}
                \input{proofs/select_pair_ko.tex}
                \caption{Incompleteness caused by an unfair \emph{select pair}.}
                \label{fig:select_pair_ko}
            \end{subfigure}
        }
    }
    \caption{Proof and proof search illustrating the \emph{select pair} problem.}
    \label{fig:select_pair}
\end{figure}

\paragraph{Select Mode.}

Finally, deciding whether or not a branch should be closed is a common problem when
designing a proof-search procedure. Typically, two approaches are considered: searching
for a \globalsubst{} closure that closes all branches simultaneously~\citep[\S
7.5]{giese2001incremental,DBLP:books/daglib/0082098}, or allowing a \local{} closure that finds a
substitution for only a specific subtree.

The \emph{select mode} incompleteness case appears when branches are closed as soon as possible, preventing a \globalsubst{} closure. As illustrated in \cref{fig:select_mode_ok}, \cref{fig:select_mode_ko_step_1} and \cref{fig:select_mode_ko_step_2}, $X$ is substituted by $a$ or $b$ whereas the desired substitution (\ie the one able to close the whole tree) is $c$. However, this substitution can only be reached if $\forall z.\, R(X, z)$ was applied. Independently of which branch is closed first, the variable $X$ gets ``used up'' by a substitution that blocks the closure of the other branch. Although it is possible to create a second instance of the outer $\gamma$-formula with a free variable, the same issue arises at the next level and continues repetitively. This example highlights one  of the main problems of proof search in destructive free-variable tableaux.

This case of incompleteness is intrinsically linked to the \emph{eager} closure, \ie{} the strategy consisting of  closing a branch as early as possible. Delaying the closure rule allows us to overcome these issues, since this scenario cannot happen, but is also not usable in practice.

\begin{figure}
    \framebox[\textwidth]{
        \parbox{\textwidth}{
            \centering
            \begin{subfigure}{\textwidth}
                \input{proofs/select_mode_ok.tex}
                \caption{Proof of $\neg P(a), \neg Q(b), \neg R(c,d), \forall x.\,((P(x) \lor Q(x)) \land \forall z.\,R(x,z))$.}
                \label{fig:select_mode_ok}
            \end{subfigure}

            \begin{subfigure}{\textwidth}
                \input{proofs/select_mode_ko_step_1.tex}
                \caption{Incompleteness caused by an unfair \emph{select mode}---step 1.}
                \label{fig:select_mode_ko_step_1}
            \end{subfigure}

            \begin{subfigure}{\textwidth}
                \input{proofs/select_mode_ko_step_2.tex}
                \caption{Incompleteness caused by an unfair \emph{select mode}---step 2.}
                \label{fig:select_mode_ko_step_2}
            \end{subfigure}
        }
    }
    \caption{Proof and proof search illustrating the \emph{select mode} problem.}
    \label{fig:select_mode}
\end{figure}

\subsection{Sequential Approaches and Existing Solutions}
\label{sec:sequential_approaches}

Dealing with fairness issues is possible in a sequential way. This section completes the
prior related work of the introduction; and focuses on sequential provers, in order to
describe the mechanisms commonly used to manage fairness issues---namely, the closure style
and the bounded search.

\paragraph{Closure.}

For a fixed free-variable tableau, global closure requires a compatible
choice of closing instantiations for all branches, and checking this condition from
scratch after every expansion repeats work. Incremental
closure~\citep[Section~3]{giese2001incremental} instead retains representations
of the instantiations that close subtableaux and combines them as the tableau
grows. The variables in the tableau remain uninstantiated during expansion;
provided expansion is fair, finding a common closing instantiation yields a
complete procedure without backtracking over destructive substitutions.

Eager destructive closure makes a different trade-off: it commits immediately
to an instantiation, whose effects on other branches may require the choice to
be undone. A bounded search with backtracking must therefore preserve the
alternatives needed to recover from an unsuccessful choice. Non-destructive
instance generation offers another possibility: in Zenon, free variables guide
the addition of instances of quantified formulas, while pruning removes parts
of the search tree that are not needed for the resulting
proof~\citep[Sections~2.1--2.2]{delahaye2007zenon}.

\paragraph{Breadth-First Search and Iterative Deepening.}

In order to design an efficient proof-search procedure for a formula $F$, all the
generative proof trees for $F$ have to be explored in a reasonable way. Unrestricted
depth-first search is excluded because of the fairness issues discussed above, \ie the
perpetual application of a rule on a $\gamma$-formula as presented on the \emph{select
  formula} case or the never-chosen branch of the \emph{select branch} one. Thus it
remains the breadth-first search (BFS) and the iterative deepening depth-first search
(IDDFS).

A fundamental advantage of IDDFS over BFS is that it can be implemented efficiently using
a $\gamma$-rule application limit and backtracking as by~\citet{beckert1995leantap}. Moreover,
in practice, IDDFS leads to better performance in tableau-based automated theorem
provers~\citep{korf1985IDFS}, while having the same asymptotic complexity as
BFS. However, it should be stressed that an IDDFS search is only a compromise as a
complete selection strategy for destructive free-variable tableaux without backtracking
with local closure is not yet available~\citep{beckert1998analytic}.


\section{A Non-Monotonic Proof-Search Procedure}
\label{sec:procedure}

This section presents a concurrent proof-search procedure that naturally helps to solve
the fairness issues caused by \emph{pair selection}. However, as the procedure performs
eager closure, simple concurrency cannot help with problems caused by \emph{mode
  selection}. The procedure is \emph{non-monotonic} in an operational sense: some
transitions undo earlier search commitments rather than merely extend the current state.
In particular, backtracking can withdraw previously applied substitutions and reopen the
branches they had closed, whereas in the calculus presented above, closing substitutions
are only composed. This non-monotonicity concerns the evolution of the search state;
the underlying consequence relation remains that of classical logic.
We begin by outlining the procedure's overall behavior, then highlight
the key aspects that complicate the completeness proof. This deliberately abstract
presentation will enable the reader to grasp the essential aspects of the procedure, which
is then fully detailed in \cref{subsec:goeland}. This abstract presentation also serves to
show that the concurrent aspects of the proof-search procedure are, in fact, orthogonal to
the completeness issues, and that the true difficulty in the proof of completeness given
in \cref{sec:completeness} lies in the use of eager closure.

\subsection{Overview of the Proof-Search Procedure}

The proof-search procedure follows the rules of the free-variable tableau calculus, with
one main characteristic: the branches created by $\beta$-rules are explored simultaneously.
Each branch thus looks for its own closing substitutions, which may be incompatible with
those of its siblings (for instance, if both associate the same free variable to
different values).  To ensure that the procedure remains complete despite this, branches
take part in an \emph{agreement mechanism}: they send their substitutions to their parent,
which tries them out on the other branches through a system of \emph{layers}.

Finally, the procedure relies on \emph{eager closure}: a branch is closed by applying a
substitution as soon as possible, without waiting for the rest of the tableau to be built.
This procedure is summarized in \cref{fig:interactions_abstract_procedure_rules},
illustrated on an example in \cref{sec:example_goeland}, and implemented in the
\goeland{}~\citep{cailler2022goeland} theorem prover, whose implementation details are
given in \cref{sec:implementation}.

\usetikzlibrary{intersections}
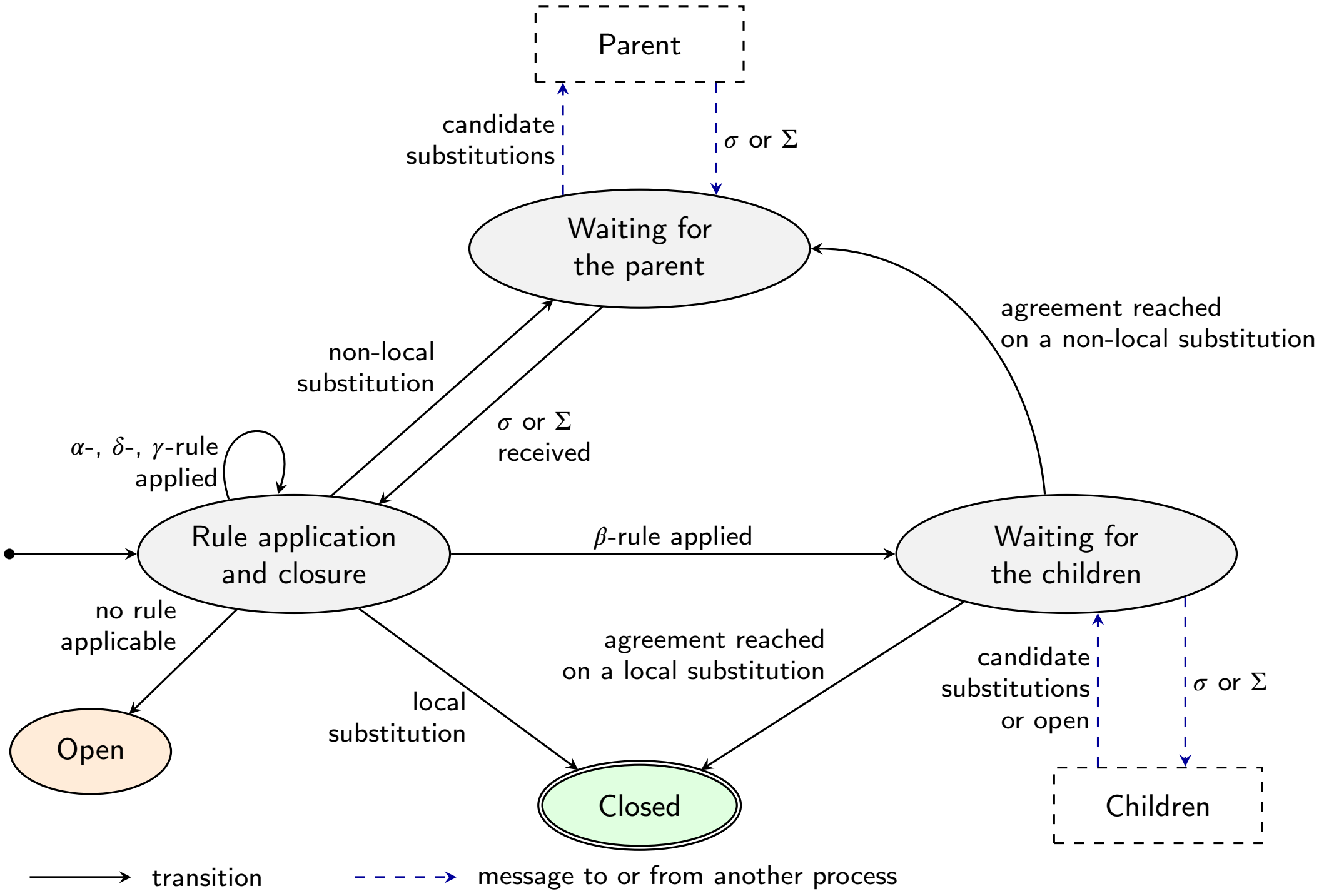
\begin{figure}
  \centering
  \begin{tikzpicture}[>=stealth, semithick, x=0.0215cm, y=-0.019cm,
      state/.style={ellipse, draw, fill=gray!10, align=center, inner sep=1pt, font=\small},
      neighbor/.style={rectangle, dashed, draw, align=center, minimum width=2.2cm, minimum height=0.8cm, font=\small},
      msg/.style={->, dashed, draw=blue!60!black},
      lab/.style={font=\footnotesize, inner sep=1pt, text=black}]

    \node[neighbor] (parent)   at (340, 46)  {Parent};
    \node[neighbor] (children) at (595, 470) {Children};

    \node[state, name path=wpb, minimum width=3.6cm,  minimum height=1.25cm] (wp) at (340, 160) {Waiting for\\the parent};
    \node[state, name path=psb, minimum width=3.3cm,  minimum height=1.25cm] (ps) at (170, 330) {Rule application\\and closure};
    \node[state, minimum width=3.6cm,  minimum height=1.25cm] (wc) at (550, 330) {Waiting for\\the children};
    \node[state, accepting, fill=green!12, minimum width=2.1cm, minimum height=0.9cm] (closed) at (340, 470) {Closed};
    \node[state, name path=openb, fill=orange!15, minimum width=1.7cm, minimum height=0.9cm] (open) at (70, 440) {Open};

    \fill (30, 330) circle (1.6pt);
    \draw[->] (30, 330) -- (ps.west);

    \draw[->] (ps.140) .. controls +(-14, -48) and +(14, -48) .. (ps.105);
    \node[lab, anchor=south east, align=right] at ($(ps.140)+(-3, -2)$) {$\alpha$-, $\delta$-, $\gamma$-rule\\applied};
    \draw[->] (ps.east) -- (wc.west)
      node[lab, midway, above] {$\beta$-rule applied};
    \draw[->] (ps.-40) -- (closed.150)
      node[lab, midway, below left=-1pt, align=right] {local\\substitution};

    \draw[->] (wc.110) to[out=95, in=0] node[lab, pos=0.5, right=7pt, align=left] {agreement reached\\on a non-local substitution} (wp.east);
    \draw[->] (wc.-155) -- (closed.30)
      node[lab, pos=0.5, above left=1pt, align=right] {agreement reached\\on a local substitution};

    \path[name path=lineA1] ($(ps.center)+(-0.132cm, 0.149cm)$) -- ($(wp.center)+(-0.132cm, 0.149cm)$);
    \path[name path=lineB1] ($(ps.center)+(0.132cm, -0.149cm)$) -- ($(wp.center)+(0.132cm, -0.149cm)$);
    \path[name intersections={of=lineA1 and psb, by=a1s}, name intersections={of=lineA1 and wpb, by=a1e},
          name intersections={of=lineB1 and psb, by=b1e}, name intersections={of=lineB1 and wpb, by=b1s}];
    \draw[->] (a1s) -- (a1e)
      node[lab, midway, above left=1pt, align=right] {non-local\\substitution};
    \draw[->] (b1s) -- (b1e)
      node[lab, midway, below right=1pt, align=left] {$\sigma$ or $\Sigma$\\received};

    \path[name path=lineA2] (ps.center) -- (open.center);
    \path[name intersections={of=lineA2 and psb, by=a2s}, name intersections={of=lineA2 and openb, by=a2e}];
    \draw[->] (a2s) -- (a2e)
      node[lab, midway, above left=1pt, align=right] {no rule\\applicable};

    \draw[msg] let \p1=(wp.145), \p2=(parent.south) in (\x1, \y1) -- (\x1, \y2)
      node[lab, midway, left=1pt, align=right] {candidate\\substitutions};
    \draw[msg] let \p1=(wp.35), \p2=(parent.south) in (\x1, \y2) -- (\x1, \y1)
      node[lab, midway, right=1pt] {$\sigma$ or $\Sigma$};

    \draw[msg] let \p1=(wc.-62), \p2=(children.north) in (\x1, \y2) -- (\x1, \y1)
      node[lab, midway, left=1pt, align=right] {candidate\\substitutions\\or open};
    \draw[msg] let \p1=(wc.-20), \p2=(children.north) in (\x1, \y1) -- (\x1, \y2)
      node[lab, midway, right=1pt] {$\sigma$ or $\Sigma$};

    \draw[->] (40, 510) -- (90, 510);
    \node[lab, anchor=west] at (98, 510) {transition};
    \draw[msg] (200, 510) -- (250, 510);
    \node[lab, anchor=west] at (258, 510) {message to or from another process};
  \end{tikzpicture}
  \caption{Overview of the proof-search procedure, from the point of view of a single process.}
  \label{fig:interactions_abstract_procedure_rules}
\end{figure}

\paragraph{Expansion.} Rules are applied with the priority order
$\alpha \prec \delta \prec \beta \prec \gamma$. The $\alpha$- and $\delta$-rules extend the branch, whereas
$\beta$-rules split it: the branch becomes the parent of $n$ newly generated ones and waits for
the answers of the new branches. The $\gamma$-rules are the only ones that can be applied
indefinitely often, as each application reintroduces the universal formula and produces a
new instance of it.
On each branch, the number of times each $\gamma$-formula can be instantiated is bounded by a limit.
A branch on which no rule can be applied within this limit
is open. If no proof is found, the procedure restarts with an increased limit so that the
search space grows incrementally, in an iterative deepening fashion.

\paragraph{Closure.} At each closure rule application, the procedure computes the substitutions that make the branch contradictory.
If a candidate closing substitution is \emph{local}, then it is directly selected as the
closing substitution of the branch, as it closes the branch without changing the value of
non-local free variables, and subsequent compatible instantiations preserve that
closure. However, if no candidate substitution is local, \ie{} they are all non-local;
since applying a non-local substitution may prevent other branches from being closed, the
branch does not commit to it and reports its candidate substitutions to its parent
instead, waiting for it to pick one. The procedure ultimately looks for a \globalsubst{}
substitution, closing all the branches.
Note that, in order to ensure completeness, some substitutions might be forbidden by the parent so that branch exploration goes deeper.

\paragraph{Coordination.} The coordination between branches follows a backtracking
strategy. Once all the children of a $\beta$-rule have answered, the parent can be in one of
three situations. If a substitution is common to all of them, the parent chooses it and
closes the whole subtree.  Otherwise, if some candidates remain untried, the parent picks
one among them, and sends it to its children. In turn, the children apply this new
substitution, resume their search and may in turn suggest complementary
substitutions. Finally, when all candidates have been tried without success, the parent
sends the set $\Sigma$ of failed substitutions, which are subsequently marked forbidden, and
the children resume their search looking for new closures. If they find none, the failure
goes back to the ancestor, so that the choices made higher up are reconsidered. The
details of this back-and-forth, which we call \emph{agreement mechanism}, are given in the
next section.

\subsection{Agreement Mechanism}
\label{sec:agreement_mechanism}

The core of the procedure relies on an \emph{agreement mechanism}, in which
children autonomously search for a common solution, and
attempt to reconcile their (potentially conflicting) answers in a subsequent
step, called \emph{agreement phase}. This mechanism incrementally builds a
substitution that satisfies all the children. This behavior relies on a specific
type of children, called \emph{twins}, which represent ``alternative versions''
of the nodes, as well as the notion of \emph{agreement layers}.

A layer can be seen as a set of children that try to agree on a substitution.  The first
layer contains all the children of a node.  Children that are already closed under the
substitution applied at the current layer are \emph{sleeping}.  The other children are
\emph{active}.  If the active children return closing substitutions but have none in
common, the parent stores their candidates at the current layer and picks one of them.  It
creates a new layer nested within the current one to try this candidate on the active
children, leaving the alternative candidates at the layer where they were proposed.


\ifthenelse{1=1}{
\begin{figure}
    \centering
    \begin{tikzpicture}[>=stealth]

        \tikzstyle{every state}=[draw, ellipse]

        \node[shape=rectangle split, rectangle split parts=2, draw,
          align=center] (current_node) at (3.5, 2.75)
             {\texttt{$\mathit{n}$}\nodepart{two} \texttt{$X \mapsto
                 a$}};
             
        \node[shape=rectangle,fill=black!20,draw, thick, text width=6cm,text height=1.30cm,
          below=0.25cm of current_node] {L1};
        
        \node[shape=rectangle split, rectangle split parts=2,
          fill=white, draw, align=center] (child_left) [below
          left=0.5cm and 0.5cm of current_node]
             {\texttt{$\mathit{c}_1$}\nodepart{two} \texttt{$X \mapsto
                 a$}};
             
        \node[shape=rectangle split, rectangle split parts=2, draw, fill=white,
          align=center] (child_right) [below right=0.5cm and 1cm of
          current_node] {\texttt{$\mathit{c}_2$}\nodepart{two}
          \texttt{$X \mapsto b$}}; 

        \node[shape=rectangle,fill=red!20,draw, thick, text width=6cm,text height=1.30cm,
          below right=1.7cm and -1.5cm of current_node] (L2) {L2};

        \node[shape=rectangle split, rectangle split parts=2,
          fill=white, draw, align=center] (twin) [below right=0.5cm and
          0.3cm of
          child_right] {\texttt{$c'_2$}\nodepart{two} \texttt{$X
            \mapsto a$}};


        \coordinate (arrow_tmp) at (7.05, 2.75);

        \draw   (current_node) edge[<-] (child_left);
        \draw   (current_node) edge[<-] (child_right);
        \draw   (child_right) edge[bend left, ->, >=stealth, dashed] (twin);
        \draw   (current_node.east) edge[dashed] (arrow_tmp);
        \draw   (arrow_tmp) edge[->, >=stealth, dashed]
                node[right] {$X \mapsto a$} (twin.north);

    \end{tikzpicture} \caption{A node $n$ with children $c_1$ and
    $c_2$ in layer L1, that return two incompatible substitutions to
    $n$. The agreement phase for L1 chooses $X \mapsto a$ and creates
    a second layer, that contains only $c'_2$, an active twin of
    $c_2$, while $c_1$ is sleeping.
    The parent keeps $X \mapsto b$ in L1 in case the attempt with $X \mapsto a$ fails.}
    \label{fig:twin}
\end{figure}
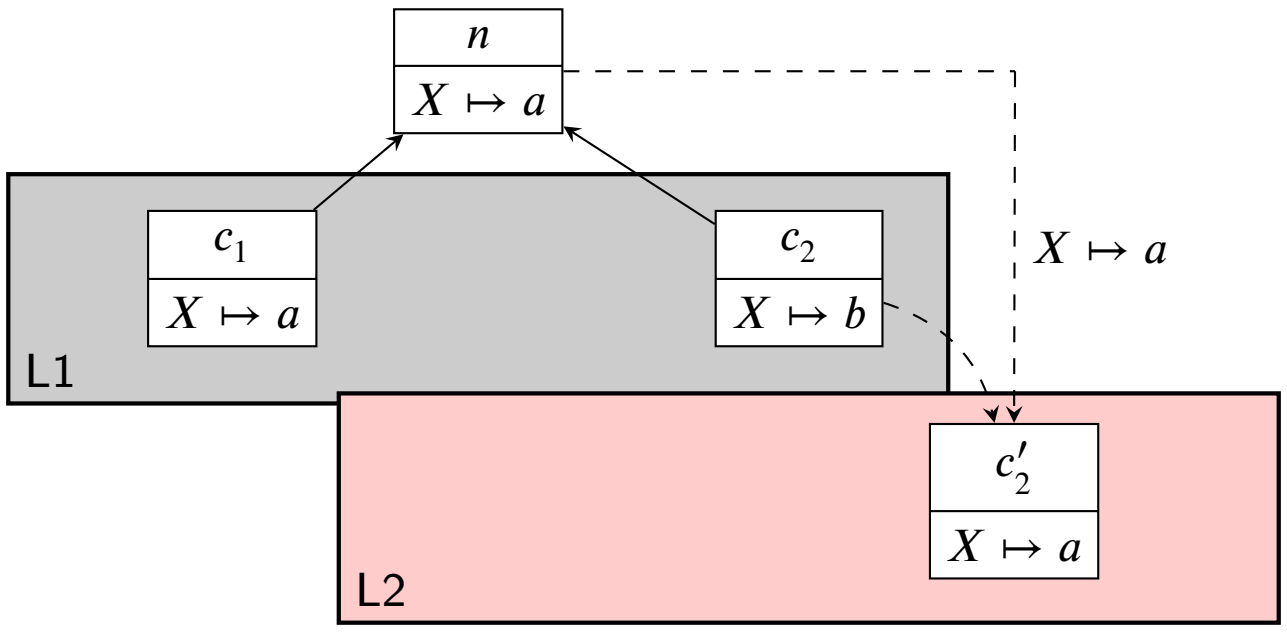
}{
\begin{figure}
    \centering
    \begin{tikzpicture}[>=stealth]

        \tikzstyle{every state}=[draw, ellipse]

        \node[shape=rectangle split, rectangle split parts=2, draw, align=center] (current_node) at (3.5, 2.75) {\texttt{$\mathit{n}$}\nodepart{two} \texttt{$X \mapsto a$}};
        \node[shape=rectangle split, rectangle split parts=2, draw, align=center] (child_left) [below left=0cm and 0.5cm of current_node] {\texttt{$\mathit{c}_1$}\nodepart{two} \texttt{$X \mapsto a$}};
        \node[shape=rectangle split, rectangle split parts=2, draw, align=center] (child_right) [below right=0cm and 0.5cm of current_node] {\texttt{$\mathit{c}_2$}\nodepart{two} \texttt{$X \mapsto b$}};
        \node[shape=rectangle split, rectangle split parts=2, draw, align=center] (twin) [right=1.1cm of child_right] {\texttt{$c'_2$}\nodepart{two} \texttt{$X \mapsto a$}};


        \draw   (current_node) edge (child_left);
        \draw   (current_node) edge (child_right);
        \draw   (child_right) edge[bend left, ->, >=stealth, dashed] (twin);

    \end{tikzpicture}
    \caption{A Node $n$ with Two Children $c_1$ and $c_2$, and $c'_2$ a Twin of $c_2$.}
    \label{fig:twin_old}
\end{figure}
}

Each child that proposed the chosen candidate confirms it and goes to sleep.  For each
other child, a \emph{twin} resumes the search under the chosen substitution.  If a child
cannot close its branch under the chosen substitution, it answers $\open$.  The parent
then discards the new layer and returns to the previous layer $L$, where it records the
failed candidate.  If any untried candidates remain in $L$, the parent picks one and
creates a new layer nested within $L$ to try it.  Otherwise, the parent wakes up the
children involved in the failed attempt and forbids all the substitutions tried so far in
$L$.  The children then look for new closing substitutions under the constraint already
imposed by $L$.  The agreement mechanism thus unfolds layer by layer until the children
reach an agreement or a child answers $\open$ at the first layer, meaning that no agreement could be found. \cref{fig:twin} illustrates this mechanism, and we
also provide an example of the workflow below. As mentioned earlier, this combination of
backtracking and non-determinism in the choice of the substitution makes the procedure
non-monotonic.

\begin{example}
In \cref{fig:layer}, three substitutions $\sigma_1$, $\sigma_2$ and
$\sigma_3$ are respectively found by $c_1$, $c_2$, and $c_3$ during the initial
agreement phase, \ie the first layer (\cref{fig:layer_1}). Then,
$\sigma_1$ is chosen, putting $c_1$ to sleep and creating two twins: $c_2'$ and
$c_3'$.
The first layer retains $\sigma_2$ and $\sigma_3$ as alternatives.
The only active children at the second layer are $c_2'$ and $c_3'$, both of which answer $\open$ (\cref{fig:layer_2}).
Upon receiving the first such answer, the parent removes the second layer and records the failure of $\sigma_1$ at the first layer.
It chooses $\sigma_2$ and creates a new second layer with two active twins, $c_1'$ and $c_3'$ (\cref{fig:layer_3}).
These twin nodes produce two new
solutions, complementary to $\sigma_2$: $\sigma_2 \circ \sigma_1'$ and
$\sigma_2 \circ \sigma_3'$.
The parent tries the former at a third layer and keeps the latter at the second layer.
The only active child at the third layer, $c_3''$, closes under $\sigma_2 \circ \sigma_1' \circ \sigma_3''$ (\cref{fig:layer_4}).
The resulting substitution is a refinement of those
selected by the previous layers, the sleeping nodes necessarily agree, and
thus the whole subtree is closed.
\end{example}


\begin{figure}
    \centering
    
    \begin{subfigure}{0.49\textwidth}
        \center
        \begin{tikzpicture}[>=stealth]
            \tikzstyle{every state}=[draw, ellipse]

            \node [matrix, draw=black, column sep=0.25cm, ampersand replacement=\&] (matrix) at (3,7)
            {
              \node[shape=circle split, draw, align=center] {$n$\nodepart{lower}$\sigma$}; \& \node[align=center]{Sleeping node $n$\\ closed by $\sigma$}; \\[.2cm]
              \node[shape=rectangle split, rectangle split parts=3, draw, align=center] {$n$ \nodepart{two} $\sigma$ \nodepart{three} $\sigma'$}; \& \node[align=center]{Active node $n$ with\\applied substitution $\sigma$\\and closed by $\sigma'$}; \\
              \node (n1) at (-0.85cm, 0) {}; 
              \node (n2) [right=1.5cm of n1] {}; 
              \draw (n1) edge (n2); \& \node{Link to a node of the layer}; \\
              \node (n1) at (-0.85cm, 0) {}; 
              \node (n2) [right=1.5cm of n1] {}; 
              \draw (n1) edge[dotted] (n2); \& \node[align=center]{Link to a node of\\a previous layer}; \\
              \node (n1) at (-0.85cm, 0) {}; 
              \node (n2) [right=1.5cm of n1] {}; 
              \draw (n1) edge[dashed] (n2); \& \node{Generation of a twin}; \\
            };

            \node[shape=rectangle split, rectangle split parts=3, draw, align=center] (current_node) at (3.5, 2.75) {$n$};
            \node[shape=rectangle split, rectangle split parts=3, draw, align=center] (child_left) [below left=0.5cm and 0.8cm of current_node] {$c_1$ \nodepart{three} $\sigma_1$};
            \node[shape=rectangle split, rectangle split parts=3, draw, align=center] (child_center) [below=0.4cm of current_node] {$c_2$ \nodepart{three} $\sigma_2$};
            \node[shape=rectangle split, rectangle split parts=3, draw, align=center] (child_right) [below right=0.5cm and 0.8cm of current_node] {$c_3$ \nodepart{three} $\sigma_3$};

            \draw   (current_node) edge (child_left);
            \draw   (current_node) edge (child_center);
            \draw   (current_node) edge (child_right);
        \end{tikzpicture}
        \caption{First layer of agreement --- solution found by the children.}
        \label{fig:layer_1}
    \end{subfigure}\hfill
    \begin{subfigure}{0.49\textwidth}
        \center
        \begin{tikzpicture}[>=stealth]
            \tikzstyle{every state}=[draw, ellipse]
            \node[shape=rectangle split, rectangle split parts=3, draw, align=center] (current_node) at (3.5, 2.75) {$n$ \nodepart{two} $\sigma_1$};
            \node[shape=circle split, draw, align=center] (child_left) [below left=0.5cm and 0.9cm of current_node] {$c_1$ \nodepart{lower} $\sigma_1$};
            \node[shape=circle split, draw, align=center] (child_center) [below=0.4cm of current_node] {$c_2$\nodepart{lower}$\sigma_2$};
            \node[shape=rectangle split, rectangle split parts=3, draw, align=center] (child_center_twin_1) [below=0.4cm of child_center] {$c_2'$ \nodepart{two} $\sigma_1$ \nodepart{three} $\open$};
            \node[shape=circle split, draw, align=center] (child_right) [below right=0.5cm and 0.9cm of current_node] { $c_3$ \nodepart{lower} $\sigma_3$};
            \node[shape=rectangle split, rectangle split parts=3, draw, align=center] (child_right_twin_1) [below=0.4cm of child_right] {$c_3'$ \nodepart{two} $ \sigma_1$ \nodepart{three} $\open$};

            \draw   (current_node) edge[dotted] (child_left);
            \draw   (current_node) edge (child_center);
            \draw   (current_node) edge (child_right);
            \draw   (child_center) edge[dashed] (child_center_twin_1);
            \draw   (child_right) edge[dashed] (child_right_twin_1);
        \end{tikzpicture}
        \caption{Second layer of agreement --- instantiation by $\sigma_1$ --- no solution found.}
        \label{fig:layer_2}
    \end{subfigure}


    \begin{subfigure}{0.49\textwidth}
        \center
        \begin{tikzpicture}[>=stealth]
            \tikzstyle{every state}=[draw, ellipse]
            \node[shape=rectangle split, rectangle split parts=3, draw, align=center] (current_node) at (3.5, 2.75) {$n$ \nodepart{two} $\sigma_2$};
            \node[shape=circle split, draw, align=center] (child_left) [below left=0.5cm and 0.9cm of current_node] {$c_1$\nodepart{lower} $\sigma_1$};
            \node[shape=rectangle split, rectangle split parts=3, draw, align=center] (child_left_twin_1) [below=0.4cm of child_left] {$c_1'$\nodepart{two} $\sigma_2$ \nodepart{three} $\sigma_2 \circ \sigma_1'$};
            \node[shape=circle split, draw, align=center] (child_center) [below=0.4cm of current_node] {$c_2$ \nodepart{lower} $\sigma_2$};
            \node[shape=circle split, draw, align=center] (child_right) [below right=0.5cm and 0.9cm of current_node] {$c_3$ \nodepart{lower} $\sigma_3$};
            \node[shape=rectangle split, rectangle split parts=3, draw, align=center] (child_right_twin_1) [below=0.4cm of child_right] {$c_3'$\nodepart{two} $\sigma_2$ \nodepart{three} $\sigma_2 \circ \sigma_3'$};

            \draw   (current_node) edge (child_left);
            \draw   (current_node) edge[dotted] (child_center);
            \draw   (current_node) edge (child_right);
            \draw   (child_left) edge[dashed] (child_left_twin_1);
            \draw   (child_right) edge[dashed] (child_right_twin_1);
        \end{tikzpicture}
        \caption{Second layer of agreement --- instantiation by $\sigma_2$ --- compatible solutions found by the active children.}
        \label{fig:layer_3}
    \end{subfigure}\hfill
    \begin{subfigure}{0.49\textwidth}
        \center
        \begin{tikzpicture}[>=stealth]
            \tikzstyle{every state}=[draw, ellipse]
            \node[shape=rectangle split, rectangle split parts=3, draw, align=center] (current_node) at (3.5, 2.75) {$n$ \nodepart{two} $\sigma_2 \circ \sigma_1'$ \nodepart{three} $\sigma_2 \circ \sigma_1' \circ \sigma_3''$};
            \node[shape=circle split, draw, align=center] (child_left) [below left=0.5cm and 0.9cm of current_node] {$c_1$ \nodepart{lower} $\sigma_1$};
            \node[shape=circle split, draw, align=center] (child_left_twin_1) [below=0.4cm of child_left] {$c_1'$ \nodepart{lower} $\sigma_2 \circ \sigma_1'$};
            \node[shape=circle split, draw, align=center] (child_center) [below=0.4cm of current_node] {$c_2$ \nodepart{lower} $\sigma_2$};
            \node[shape=circle split, draw, align=center] (child_right) [below right=0.5cm and 0.9cm of current_node] {$c_3$ \nodepart{lower} $\sigma_3$};
            \node[shape=circle split, draw, align=center] (child_right_twin_1) [below=0.4cm of child_right] {$c_3'$ \nodepart{lower} $\sigma_2 \circ \sigma_3'$};
            \node[shape=rectangle split, rectangle split parts=3, draw, align=center] (child_right_twin_2) [below=0.4cm of child_right_twin_1] {$c_3''$ \nodepart{two} $\sigma_2 \circ \sigma_1'$ \nodepart{three} $\sigma_2 \circ \sigma_1' \circ \sigma_3''$};

            \draw   (current_node) edge[dotted] (child_left);
            \draw   (current_node) edge[dotted] (child_center);
            \draw   (current_node) edge (child_right);
            \draw   (child_left) edge[dashed] (child_left_twin_1);
            \draw   (child_right) edge[dashed] (child_right_twin_1);
            \draw   (child_right_twin_1) edge[dashed] (child_right_twin_2);
        \end{tikzpicture}
        \caption{Third layer of agreement --- instantiation by $\sigma_2 \circ \sigma_1'$ --- agreement found among all the children.}
        \label{fig:layer_4}
    \end{subfigure}
    \caption{Agreement layer mechanism.}
    \label{fig:layer}
\end{figure}


\subsection{Illustration of the Proof-Search Procedure}
\label{sec:example_goeland}

\begin{figure}
    \centering
    \setlength{\fboxsep}{2pt}

    \begin{tikzpicture}[overlay, remember picture]
        \path (pic cs:b1left) -- (pic cs:b1right) coordinate[pos=0.4] (anchorForB2);

        \path (pic cs:b1left) -- (pic cs:b1right) coordinate[pos=0.27] (anchorForB4R);
        \path (pic cs:b1left) -- (pic cs:b1right) coordinate[pos=0.15] (anchorForB4S);

        \path (pic cs:b1left) -- (pic cs:b1right) coordinate[pos=0.02] (anchorForB6R);
        \path (pic cs:b1left) -- (pic cs:b1right) coordinate[pos=-0.11] (anchorForB6S);

        \path (pic cs:b1left) -- (pic cs:b1right) coordinate[pos=-0.24] (anchorForB8R);
        \path (pic cs:b1left) -- (pic cs:b1right) coordinate[pos=-0.37] (anchorForB8S);

        \path (pic cs:b1left) -- (pic cs:b1right) coordinate[pos=0.6] (anchorForB3);

        \path (pic cs:b1left) -- (pic cs:b1right) coordinate[pos=0.73] (anchorForB5R);
        \path (pic cs:b1left) -- (pic cs:b1right) coordinate[pos=0.86] (anchorForB5S);

        \path (pic cs:b1left) -- (pic cs:b1right) coordinate[pos=0.99] (anchorForB7R);
        \path (pic cs:b1left) -- (pic cs:b1right) coordinate[pos=1.12] (anchorForB7S);

        \path (pic cs:b1left) -- (pic cs:b1right) coordinate[pos=1.25] (anchorForB9R);
        \path (pic cs:b1left) -- (pic cs:b1right) coordinate[pos=1.38] (anchorForB9S);

        \coordinate[below of=anchorForB2,node distance=0.8cm] (b2);

        \coordinate[below of=anchorForB4R,node distance=1.75cm, xshift=0cm] (b4R);
        \coordinate[below of=anchorForB4S,node distance=2cm, xshift=0cm] (b4S);

        \coordinate[below of=anchorForB6R,node distance=2.85cm, xshift=0.3cm] (b6R);
        \coordinate[below of=anchorForB6S,node distance=3.6cm, xshift=1.1cm] (b6S);

        \coordinate[below of=anchorForB8R,node distance=4.4cm, xshift=0.5cm] (b8R);
        \coordinate[below of=anchorForB8S,node distance=5.4cm, xshift=1.2cm] (b8S);

        \coordinate[below of=anchorForB3,node distance=0.8cm] (b3);

        \coordinate[below of=anchorForB5R,node distance=1.45cm, xshift=0cm] (b5R);
        \coordinate[below of=anchorForB5S,node distance=2.2cm, xshift=-0.5cm] (b5S);

        \coordinate[below of=anchorForB7R,node distance=3.2cm,  xshift=-0.4cm] (b7R);
        \coordinate[below of=anchorForB7S,node distance=3.5cm, xshift=-0.5cm] (b7S);

        \coordinate[below of=anchorForB9R,node distance=4.4cm,  xshift=-0.4cm] (b9R);
        \coordinate[below of=anchorForB9S,node distance=5.15cm, xshift=-0.8cm] (b9S);

        \draw [->] ({b2}) to ({anchorForB2});
        \draw [->] ({b3}) to ({anchorForB3});

        \draw [<-, bend left] ({b4R}) to ({anchorForB4R});
        \draw [->, bend left] ({b4S}) to ({anchorForB4S});

        \draw [<-, bend left] ({b6R}) to ({anchorForB6R});
        \draw [->, bend left] ({b6S}) to ({anchorForB6S});

        \draw [<-, bend left] ({b8R}) to ({anchorForB8R});
        \draw [->, bend left] ({b8S}) to ({anchorForB8S});

        \draw [<-, bend right] ({b5R}) to ({anchorForB5R});
        \draw [->, bend right] ({b5S}) to ({anchorForB5S});

        \draw [<-, bend right] ({b7R}) to ({anchorForB7R});
        \draw [->, bend right] ({b7S}) to ({anchorForB7S});

        \draw [<-, bend right] ({b9R}) to ({anchorForB9R});
        \draw [->, bend right] ({b9S}) to ({anchorForB9S});

        \node[above=-0.1cm of anchorForB2] () {\tiny{(1)}};
        \node[above=-0.1cm of anchorForB3] () {\tiny{(1)}};

        \node[above=-0.1cm of anchorForB4R] () {\tiny{(2)}};
        \node[above=-0.1cm of anchorForB5R] () {\tiny{(2)}};

        \node[above=-0.1cm of anchorForB4S] () {\tiny{(3)}};
        \node[above=-0.1cm of anchorForB5S] () {\tiny{(3)}};

        \node[above=-0.1cm of anchorForB6R] () {\tiny{(4)}};
        \node[above=-0.1cm of anchorForB7R] () {\tiny{(4)}};

        \node[above=-0.1cm of anchorForB6S] () {\tiny{(5)}};
        \node[above=-0.1cm of anchorForB7S] () {\tiny{(5)}};

        \node[above=-0.1cm of anchorForB8R] () {\tiny{(6)}};
        \node[above=-0.1cm of anchorForB9R] () {\tiny{(6)}};

        \node[above=-0.1cm of anchorForB8S] () {\tiny{(7)}};
        \node[above=-0.1cm of anchorForB9S] () {\tiny{(7)}};
    \end{tikzpicture}

    \setlength{\tabcolsep}{3pt}
    \begin{tabular}{|cr|lc|}
        \hline
        \multicolumn{4}{|c|}{
            \rule{0ex}{12ex}
            \centering
            {
                {
                        \AXC{$ $}
                        \AXC{$ $}
                        \RL{$ \beta_{\lor} $}
                        \BIC{$P(X) \lor Q(X), \forall z.\,R(X,z)$}
                        \RL{$ \alpha_{\land}$}
                        \UIC{$(P(X) \lor Q(X)) \land \forall z.\,R(X,z)$}
                        \RL{$ \gamma_{\forall}$}
                        \UIC{\shortstack{\hl{$\neg P(a)$} \\ \hl{$\neg Q(b)$} \\ \hl{$\neg R(c,d)$} \\$\forall x.\,((P(x) \lor Q(x)) \land \forall z.\,R(x,z)) $}}
                        \DisplayProof
                    }
            }
        }                                                                                   \\
         \rule{0pt}{3.5ex}
         & \multicolumn{1}{c}{\tikzmark{b1left}} & \multicolumn{1}{c}{\tikzmark{b1right}} & \\ \hline
        {
            \rule{0ex}{5ex}
            \AXC{$\sigma=\{X\mapsto{}a\}$}
            \RL{$\odot_{\sigma}$}
            \UIC{\hl{$P(X)$}$,\forall z.\,R(X,z)$}
            \DisplayProof
            \rule[-3ex]{0pt}{0pt}
        }

         &
        \hspace*{0.5cm}
        \fcolorbox{black}{white}{$X \mapsto a$}

        &

        \fcolorbox{black}{white}{$X \mapsto b$}
        \hspace*{0.5cm}

         &

        {
                \AXC{$\sigma=\{X\mapsto{}b\}$}
                \RL{$\odot_{\sigma}$}
                \RL{$\odot_{\sigma}$}
                \UIC{\hl{$Q(X)$}$, \forall z.\,R(X,z)$}
                \DisplayProof
            }

        \\ \hdashline

        {
            \rule{0ex}{6ex}
            \AXC{$\odot$}
            \RL{$\odot_{\sigma}$}
            \UIC{\hl{$P(a)$}$, \forall z.\,R(a,z)$}
            \DisplayProof
            \rule[-4ex]{0pt}{0pt}
        }

         &
        \hspace*{0.5cm}
        \fcolorbox{black}{white}{$X \mapsto a$}

         &

        \makecell[l]{
        \fcolorbox{black}{white}{$X \mapsto a$}
        \hspace*{0.5cm}\\
        \vspace{-5pt} \\
        \fcolorbox{black}{white}{$\open$}
        \hspace*{0.5cm} 
        }
        
         &

        {
                \AXC{$R(a,Z_2)$}
                \RL{$\gamma_{\forall}$}
                \UIC{$Q(a), \forall z.\,R(a,z)$}
                \DisplayProof
            }

        \\ \hdashline

        {
            \rule{0ex}{6ex}
            \AXC{$R(b,Z_1)$}
            \RL{$\gamma_{\forall}$}
            \UIC{$P(b), \forall z.\,R(b,z)$}
            \DisplayProof
            \rule[-4ex]{0pt}{0pt}
        }

         &

         \makecell[r]{
            \hspace*{0.5cm}
            \fcolorbox{black}{white}{$X \mapsto b$}\\
            \vspace{-5pt}\\
            \hspace*{0.5cm}
            \fcolorbox{black}{white}{$\open$}
            }

         &

        \fcolorbox{black}{white}{$X \mapsto b$}
        \hspace*{0.5cm}
         &

        {
                \AXC{$\odot$}
                \RL{$\odot$}
                \UIC{\hl{$Q(b)$}$, \forall z.\,R(b,z)$}
                \DisplayProof
            }

        \\ \hdashline

        {
            \rule{0ex}{7ex}
            \AXC{$\{X \mapsto c, Z_1 \mapsto d\}$}
            \RL{$\odot$}
            \UIC{\hl{$R(X,Z_1)$}}
            \RL{$\gamma_{\forall}$}
            \UIC{$P(X), \forall z.\,R(X,z)$}
            \DisplayProof
            \rule[-5ex]{0pt}{0pt}
        }

         &

        \makecell[r]{
        \hspace*{0.5cm}
        \fcolorbox{black}{white}{$X \not \in \setof{a, b}$} \\
        \vspace{-5pt}                                              \\
        \hspace*{0.5cm}
            \fcolorbox{black}{white}{$X \mapsto c$}
        }

         &

         \makecell[l]{
            \fcolorbox{black}{white}{$X \not \in \setof{a, b}$} 
            \hspace*{0.5cm}                                            \\
            \vspace{-5pt}                                                                       \\
                \fcolorbox{black}{white}{
                                                 $X \mapsto c$
                }
                \hspace*{0.5cm}
         }

         &

        {
            \rule{0ex}{7ex}
            \AXC{$\{X \mapsto c, Z_2 \mapsto d\}$}
            \RL{$\odot$}
            \UIC{\hl{$R(X,Z_2)$}}
            \RL{$\gamma_{\forall}$}
            \UIC{$Q(X), \forall z.\,R(X,z)$}
            \DisplayProof
            \rule[-5ex]{0pt}{0pt}
        }

        \\ \hline
        \multicolumn{4}{|c|}{}
        \\[-1em] \hline

        \multicolumn{4}{|c|}{
            \rule{0ex}{12ex}
            \centering
            {
                {
                        \AXC{$\{X \mapsto c, Z_1 \mapsto d\}$}
                        \RL{$\odot$}
                        \UIC{\hl{$R(X,Z_1)$}}
                        \RL{$\gamma_{\forall}$}
                        \UIC{$P(X)$}
                        \AXC{$\{X \mapsto c, Z_2 \mapsto d\}$}
                        \RL{$\odot$}
                        \UIC{\hl{$R(X,Z_2)$}}
                        \RL{$\gamma_{\forall}$}
                        \UIC{$Q(X)$}
                        \RL{$ \beta_{\lor} $}
                        \BIC{$P(X) \lor Q(X), \forall z.\,R(X,z)$}
                        \RL{$ \alpha_{\land}$}
                        \UIC{$(P(X) \lor Q(X)) \land \forall z.\,R(X,z)$}
                        \RL{$ \gamma_{\forall}$}
                        \UIC{\shortstack{$\neg P(a)$ \\ $\neg Q(b)$ \\ \hl{$\neg R(c,d)$} \\$\forall x.\,((P(x) \lor Q(x)) \land \forall z.\,R(x,z)) $}}
                        \DisplayProof
                    }
            }
        }\\

        \multicolumn{4}{|c|}{}  \\
        \hline
    \end{tabular}
    \caption{Proof search and resulting proof of  $\neg P(a), \neg Q(b), \neg R(c,d), \forall x.\,((P(x) \lor Q(x)) \land \forall z.\,R(x,z))$.}
    \label{fig:select_mode_concurrency}
\end{figure}
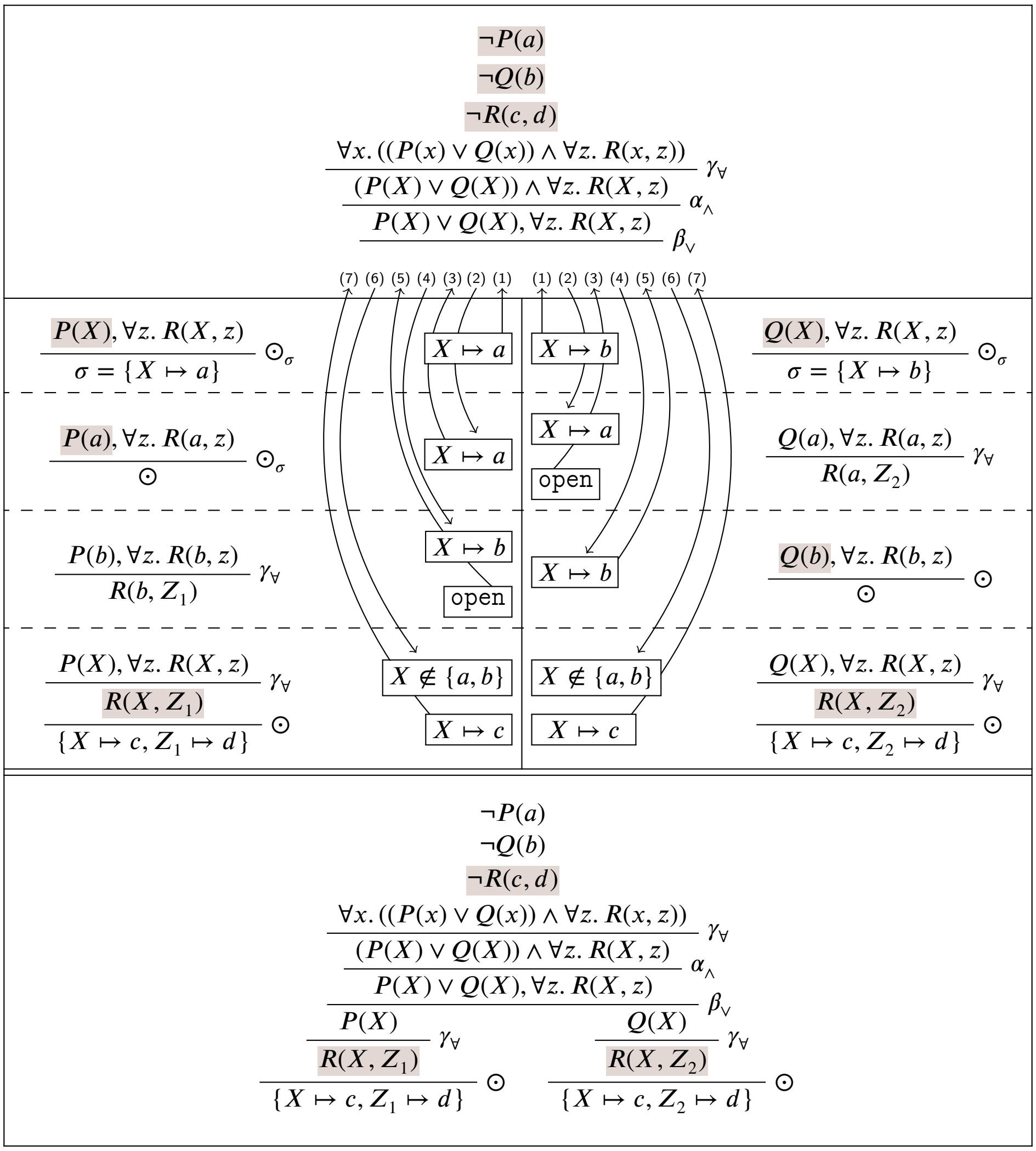

\cref{fig:select_mode_concurrency} provides a full example of the application of the proof-search procedure. We set $l_0 = 1$, allowing one application of the $\gamma$-rule per formula occurrence on each branch. Recall that we use the notation $\open$ to indicate that a branch has found no solution. In this example, by applying an eager closure strategy, $X$ is substituted by $a$ or $b$ whereas the desired substitution (\ie{} the one able to close the whole tree) is $c$. However, this substitution can only be reached if $\forall z.\, R(X, z)$ was applied. Independently of which branch is closed first, the variable $X$ gets ``used up'' by a substitution that blocks the closure of the other branch.

The procedure starts by applying unary inference, and then creates two children. Those children perform their proof search independently, and return candidate substitutions (1), $\setof{X \mapsto a}$ for the left one, $\setof{X \mapsto b}$ for the right one.

After both children have returned a substitution, the parent arbitrarily chooses one of them, starting with $\setof{X \mapsto a}$, and sends it to the children (2). Since this substitution prevents closure in the right branch (3), the parent later backtracks and sends the other substitution $\setof{X \mapsto b}$ (4), which cannot close the children either (5). Ultimately, the two previously tried substitutions $\setof{X \mapsto a}$ and $\setof{X \mapsto b}$ are forbidden (6), and the proof search resumes with $X$ as, again, a free variable. Thus, $\forall z. \, R(X, z)$ can be developed, generating $R(X, Z)$, and a contradiction can be found with $R(c, d)$, leading to the closing substitution $\setof{X \mapsto c}$ (7).

\alwaysRootAtTop

\subsection{Detailed Proof-Search Procedure}
\label{subsec:goeland}

The entry point of the procedure is $\proofsearch$ (\cref{alg:proof_search_destructive}),
first called with a one-node branch $B_0$, an empty substitution and set of forbidden
substitutions and an initial application limit $l_0$. When applying tableau rules, it can
then be in two different states: (i) a closure has been found or no more rules are
applicable, and it waits for the parent's message with $\waitparent$
(\cref{alg:wait_parent}) or (ii) it becomes a parent itself when a $\beta$-rule splits the
branch, coordinating the search for an agreement among its children with $\waitchildren$
(\cref{alg:wait_children}). The three procedures share the local state of the
process---detailed in the next paragraph---so $\waitparent$ and $\waitchildren$ take no
arguments.

\paragraph{Semantics for Concurrency.}\label{par:state}

In order to present this procedure, we use a simple \textsc{While} language augmented with
instructions for concurrency, in the style of CSP~\citep{hoare1978communicating}. Each
process has its own local state, made of its branch $B$ and its limit $l$ (together with
$B_0$ and $l_0$, the branch and the limit it was started with), its starting substitution
$\sigma_0$ (empty, except for a twin created for $\sigma'$, and thus for which
$\sigma_0 = \sigma'$; and likewise for a descendant of a twin), the set $\forbidden$ of
substitutions forbidden by its ancestors, the set $\sent$ of substitutions it has reported
to its parent, and a stack $\layers$ of agreement layers.  The stack initially contains a
single layer, involving the children of the node. In the procedures, $L$ always denotes
its top layer, \ie{} the one currently in use, and the operations on layers always act on
the top layer. A layer is a record with the following fields:
\begin{itemize}
  \item $\fld{L}{applied}$: the substitution applied to the children of the layer (initially $\sigma_0$);
  \item $\fld{L}{children}$: the identifiers of the children involved in the agreement at this layer (at the first layer, all the children of the process);
  \item $\fld{L}{backtrack}$: the untried candidates proposed by the active children of $L$ (initially empty);
  \item $\fld{L}{forbidden}$: the substitutions for which the search has failed at this layer or at one of its ancestor layers (initially empty).
\end{itemize}
The identifier of the process's parent is denoted $\parent$. Given a process
identifier $\pi$ and an expression $e$, the command $\pi \send e$ is used to
send an asynchronous message with the value $e$ to the process identified by
$\pi$. Conversely, the command $\pi \rcv x$ blocks the execution until the
process identified by $\pi$ sends a message, which is stored in the variable
$x$. Lastly, $\start(F)$ creates a new process that executes
a function $F$ with some given arguments and returns its identifier, and $\sleep()$ puts the process to sleep.

\paragraph{Communication.}
Processes communicate between parent and child node, in both directions.  A child answers
its parent with two possible messages. First, $\close(\Sigma)$, indicating that the branch of
the process can be closed with any of the substitutions of the set $\Sigma$.
Second, $\open$ means that the process found no way to close its
branch.
The predicate $\hasParent()$ holds for every process except the root.
Whenever it holds, $\reply$ sends the message to the parent and, for a message $\close(\Sigma)$, adds the substitutions in $\Sigma$ to $\sent$.
If the current process is the root, it ends the procedure when it would send $\close(\Sigma)$.

When a process can no longer make progress, it calls $\fail()$, which first terminates its children, if any.
If the process has a parent, it replies $\open$ and waits for the parent's next message (\cref{alg:proof_search_destructive}, \mylines{\ref{alg:failure_children_begin}}{\ref{alg:failure_children_end}}).
Otherwise, the root updates $l_0\leftarrow l_0+1$ and restarts the search from $B_0$ with the updated limit (\myline{\ref{alg:ps_restart_proof}}).

On the other side, a parent sends its children one of two messages. $\candidate(\sigma')$ indicates that $\sigma'$ is a substitution that closes at least one of the children and needs to be tried by its siblings. $\forbid(\Phi)$ indicates that $\Phi$ is a set of forbidden substitutions, which an ancestor has already tried without reaching a closure, and which are thus prohibited for the receiving process and its descendants for the rest of their search.
A child that has answered then kills its own children, if any, and waits for such a message from its parent.

\paragraph{Substitution Management.}
For a closing substitution $\sigma$, the predicate $\islocal(\sigma)$ holds if $\sigma$ binds only \local{} variables.
The function $\prune(\sigma)$ removes the bindings of local variables from $\sigma$.

A twin created for $\sigma'$ works on the instantiated branch $\sigma'(B)$, and starts with
$\sigma_0 = \sigma'$. A closing substitution $\sigma$ that it finds is a most general unifier of $\sigma'(B)$. As $\sigma'$ is idempotent, the variables it binds
no longer occur in $\sigma'(B)$, so $\sigma$ does not rebind them, and $\sigma' \circ \sigma$ is an idempotent
substitution that refines $\sigma'$. A twin therefore answers
$\sigma_0 \circ \prune(\sigma)$, \ie{} the substitution under which it was started, composed with the
non-local part of its closing substitution. In particular, it answers $\sigma_0$ itself when
its branch closes without any further binding. The children of a twin are started with the
same $\sigma_0$, and any substitution they return is of the same form. For its parent, a twin
is thus indistinguishable from the node it replaces.

The sets of forbidden substitutions are implicitly closed under refinement. For instance, forbidding $\setof{X \mapsto a}$ also forbids $\setof{X \mapsto a, Y \mapsto b}$, but the opposite does not hold.
Both pruning and composition extend pointwise to a set $\closingsubs$ of closing substitutions.
In particular, $
  \sigma_0 \circ \prune(\closingsubs)
  = \setof{\sigma_0 \circ \prune(\sigma) \mid \sigma \in \closingsubs}.
$

\paragraph{Tableau Rules.}
The function $\closingrules(B,\forbidden)$ returns the set $\closingsubs$ of closing substitutions $\sigma$ of $B$ such that $\sigma_0 \circ \sigma \notin \forbidden$.
If $\closingsubs$ is empty, $\nextApplicableRule(B,l)$ selects a rule and a formula $f$ or reports that no rule applies.
To ensure fair selection among $\gamma$-formulas, $\nextApplicableRule$ always selects an occurrence $f$ with the fewest instantiations on the current branch whenever a $\gamma$-rule is to be applied.
Only occurrences instantiated fewer than $l$ times are eligible, and $\applyrule$ increments the counter of $f$.
On the $i$-th instantiation of $f$ on a branch, $\applyrule$ introduces a fresh free variable whose name is determined by the branch, the occurrence $f$, and $i$.
Thus, a twin or a child recreated after backtracking reuses the same name for the same instantiation, whereas distinct children of a $\beta$-rule introduce distinct variables.
For an $\alpha$-, $\delta$- or $\gamma$-rule, $\applyrule$ returns the extended branch.
For a $\beta$-rule, $\applybetarule$ returns the set of branches resulting from the split.
When a process creates a twin, it copies the branch with its counters and its uninstantiated formulas (\cref{sec:context}).

\paragraph{Active and Sleeping Children.}
When a child creates a twin $\pi'$, it calls $\connect(\parent,\pi')$ to establish a channel through which the twin answers the parent on behalf of the child.
The child goes to sleep and its identifier now designates the twin.
When the parent removes the layer that created the twin, the identifier again designates the process it replaced, which may itself be a twin.

The predicate $\sleeping(\pi)$ refers to the process currently designated by $\pi$.
It holds when this process has confirmed a candidate it had proposed (\cref{alg:wait_parent}, \mylines{\ref{alg:send_sigma_back}}{\ref{alg:wp_sleeping_sigma_back}}) or has closed its branch under its starting substitution (\cref{alg:proof_search_destructive}, \mylines{\ref{alg:local_reply}}{\ref{alg:local_sleep}}, and \cref{alg:wait_children}, \mylines{\ref{alg:agreement_send}}{\ref{alg:agreement_sleep}}).
For the sake of presentation, we assume that there is no race between the child going to sleep and the parent testing $\sleeping(\pi)$ (\cref{alg:wait_children}, \myline{\ref{alg:new_layer}}).
In both cases, $\sleeping(\pi)$ already holds when the parent receives the child's answer.

\paragraph{Operations on Agreement Layers.}
At the top layer $L$, sleeping children already agree with any refinement of $\fld{L}{applied}$.
The parent therefore only needs to find a common substitution for the active children, whose identifiers form a set $A$.
If they return closing substitutions but have none in common, the parent stores their candidates in $\fld{L}{backtrack}$.
It uses $\choice$ to pick an arbitrary candidate $\theta$ from this set and tries it in a nested layer.
Keeping the alternatives at $L$ allows the parent to try another candidate on the same children if the attempt fails. This mechanism makes use of several functions:
\begin{itemize}
  \item $\push(\theta,A)$ creates a nested layer with the currently active children $A$ and applied substitution $\theta$.
  This layer inherits the forbidden substitutions of $L$.
  \item $\tryon(\theta,A)$ removes $\theta$ from $\fld{L}{backtrack}$, calls $\push(\theta,A)$ and sends $\candidate(\theta)$ to each child in $A$ (\cref{alg:wait_children}, \mylines{\ref{alg:remove_candidate}}{\ref{alg:try_send}}).
  \item $\pop()$ saves $\theta = \fld{L}{applied}$ and $A = \fld{L}{children}$ before removing the top layer.
  It kills the twins created for this attempt and restores the children in $A$ as they were before the attempt.
  It adds $\theta$ to the forbidden substitutions of the newly exposed layer and returns $A$.
  \item $\release(A)$ sends $\forbid(\forbidden \cup~\fld{L}{forbidden})$ to each child in $A$.
  These children resume their search under $\fld{L}{applied}$, which remains unchanged.
  Children outside $A$ remain asleep.
  \item $\killchildren()$ terminates all the children of the process, twins included, and resets the stack to a single empty layer: no children, the applied substitution $\sigma_0$, no candidate, and an empty $\fld{L}{forbidden}$.
  The process retains the substitutions forbidden by its ancestors in $\forbidden$.
\end{itemize}

Before restoring the children, $\pop$ interrupts any pending work for the failed attempt and discards its unread messages.
The restored children wait in $\waitparent$ with their original branches and their sets of reported substitutions.
A process that waits for its parent thus never has children.

The function $\awaited(L)$ returns the identifiers of the children whose answers are still pending.
After $\tryon(\theta,A)$ or $\release(A)$, the parent waits only for the children in $A$.
The procedure $\waitchildren$ handles their answers in the order in which they arrive.

\begin{algorithm}
  \SetEndCharOfAlgoLine{}
  \SetAlgorithmName{Procedure}{}{}
  \caption{$\proofsearch$}
  \label{alg:proof_search_destructive}
  \KwData{
    a branch $B$, a starting substitution $\sigma_0$,
    a set $\forbidden$ of forbidden substitutions, 
    a limit $l \in \nat$ on the number of $\gamma$-rule applications per formula occurrence.
  }
  \setcounter{AlgoLine}{0}
  \Begin{
    $\sent \leftarrow \emptyset$ \label{alg:ps_init}\\
    $\layers \leftarrow [\lay{\sigma_0}{\emptyset}{\emptyset}{\emptyset}]$

    \textbf{var} $\closingsubs \leftarrow \closingrules(B, \forbidden)$ \label{alg:closure}

    \For{$\theta \in \closingsubs$}{
      \If{$\islocal(\theta)$ }{ \label{alg:local_closure_begin}
        $\reply(\close(\setof{\sigma_0}))$ \label{alg:local_reply}\\
        $\sleep()$ \label{alg:local_sleep}\\
        $\waitparent()$ \label{alg:local_closure_end}
      }
    }
    \eIf{$\closingsubs \neq \emptyset$}{ \label{alg:global_closure_begin}
      $\reply(\close(\sigma_0 \circ{}\prune(\closingsubs)))$ \\
      $\waitparent()$  \label{alg:global_closure_end}
    }{

      \textbf{var} $\mathtt{rule}, f \leftarrow \nextApplicableRule(B, l)$ \label{alg:next_rule}

      \Switch{$\mathtt{rule}$}{
        \lCase{No rule applicable}{$\fail()$ \label{alg:nomorerules}}

        \Case{$\alpha, \delta, \gamma$}{ \label{alg:unary_begin}
          $\proofsearch(\applyrule(\mathtt{rule}, f, B), \sigma_0, \forbidden, l)$ \label{alg:unary_apply}
        }

        \Case{$\beta$}{ \label{alg:beta_begin}
          \For{$B' \in \applybetarule(\mathtt{rule}, f, B)$}{
            $\fld{L}{children} \leftarrow \fld{L}{children} \cup \setof{\start(\proofsearch(B', \sigma_0, \forbidden, l))}$ \label{alg:beta_end}
          }
          $\waitchildren()$ \label{alg:beta_wait}
        }

      }
    }
  }
  \medskip
  \Fn{$\fail()$}{
    $\killchildren()$\\
    \eIf{$\hasParent()$}{
      $\reply(\open)$ \label{alg:failure_children_begin}\\
      $\waitparent()$ \label{alg:failure_children_end}
    }{
      $\proofsearch(B_0, \emptyset, \emptyset, l_0 + 1)$ \label{alg:ps_restart_proof} \label{alg:wc_restart_proof}
    }
  }
\end{algorithm}

\paragraph{Proof-Search Procedure.}
The $\proofsearch$ procedure initiates the proof search for a branch. 
It first calls $\closingrules(B,\forbidden)$ to compute the set $\closingsubs$ of admissible closing substitutions (\myline{\ref{alg:closure}}).
If one of the closing substitutions is local to the node corresponding to that process, the process answers $\close(\setof{\sigma_0})$, puts itself to sleep, and waits for its parent (\mylines{\ref{alg:local_closure_begin}}{\ref{alg:local_closure_end}}). 
A child that closed in this way is \emph{sleeping}: it is closed under its starting substitution $\sigma_0$ (hence under any substitution if $\sigma_0$ is empty, and under all those of its layer otherwise, as they refine $\sigma_0$), so it agrees with every candidate and is left aside by its parent, which can still wake it up with its next message.
If only non-local closing substitutions are found, they are reported with $\close$, composed with $\sigma_0$ (in order for the node to send relevant free variables to its parent, which are currently erased by the application of $\sigma_0$) and pruned of the \local{} variables, and the process executes $\waitparent$ (\mylines{\ref{alg:global_closure_begin}}{\ref{alg:global_closure_end}}). 
If $\closingsubs$ is empty, the procedure applies tableau expansion rules according to the priority order $\alpha \prec \delta \prec \beta \prec \gamma$.
If a $\beta$-rule is applied, new processes are started and recorded as the children of the first layer of $\layers$, each of them executing $\proofsearch$ on the newly created branch, while the current process executes $\waitchildren$ (\mylines{\ref{alg:beta_begin}}{\ref{alg:beta_wait}}). Note that the current process broadcasts its forbidden substitutions to its children when splitting. 
When no rule applies, the process calls $\fail()$ (\myline{\ref{alg:nomorerules}}).

\begin{algorithm}
  \SetEndCharOfAlgoLine{}
  \SetAlgorithmName{Procedure}{}{}
  \caption{$\waitparent$}
  \label{alg:wait_parent}
  \setcounter{AlgoLine}{0}
  \Begin{
    $\parent$ \Rcv $m$ \label{alg:wait_parent_message}

    \Switch{$m$}{
      \Case{$\candidate(\sigma')$}{

        \eIf{$\sigma' \in \sent$}{
          $\reply(\close(\setof{\sigma'}))$ \label{alg:send_sigma_back}\\
          $\sleep()$ \label{alg:wp_sleeping_sigma_back}\\
          $\waitparent()$
        }{
          $B' \leftarrow \sigma'(B)$ \label{alg:proof_search_copy_P_begin}\\
          $\pi' \leftarrow \start(\proofsearch(B', \sigma', \forbidden, l))$ \label{alg:wp_twin_start}\\
          $\connect(\parent, \pi')$ \label{alg:wp_connect_children}\\
          $\sleep()$\\
          $\waitparent()$ \label{alg:proof_search_copy_P_end}
        }
      }

      \Case{$\forbid(\Phi)$}{ \label{alg:wp_forbidden_begin}
        $\forbidden \leftarrow \forbidden \cup~\Phi$ \label{alg:wp_merge_forbidden}\\
        $\sent \leftarrow \sent \setminus~\Phi$ \label{alg:wp_update_send}

        \eIf{$\sent \neq \emptyset$}{
          $\reply(\close(\sent))$ \label{alg:send_sent_back}\\
          $\waitparent()$
        }{
          $\proofsearch(B, \sigma_0, \forbidden, l)$ \label{alg:resume_with_forbidden}
        }
      }
    }
  }
\end{algorithm}

\paragraph{Child's Procedure.}
A process $\pi$ executes $\waitparent$ when it has no applicable rule, has generated a twin,
or has found at least one local or non-local closing substitution.  Since non-local
substitutions may prevent closure in other branches, the parent gathers substitutions from
all children (of the current layer), and decides either to broadcast a candidate
substitution or to prohibit some set of substitutions.  $\waitparent$ waits until this
information is received (\myline{\ref{alg:wait_parent_message}}).  If
$\candidate(\sigma')$ is received, the process may directly agree if $\sigma'$ was sent by
$\pi$ itself, meaning that the parent actually has decided to try $\sigma'$ on $\pi$'s siblings.
Thus, $\sigma'$ is sent back and the process switches to a \emph{sleeping} state, waiting for
further information from its parent (\myline{\ref{alg:send_sigma_back}}).  Otherwise, the
substitution is applied to a copy of the process itself in order to keep the backtracking
point unaltered. We call this copy a \emph{twin} process, which executes the proof search
on $\sigma'(B)$ with $\sigma'$ as starting substitution and with the substitutions forbidden by the
ancestors of $\pi$. $\pi$ connects the newly created twin to its parent
(\myline{\ref{alg:wp_connect_children}}), and puts itself to sleep, waiting for its parent
to wake it up
(\mylines{\ref{alg:proof_search_copy_P_begin}}{\ref{alg:proof_search_copy_P_end}}).

The other case happens when $\forbid(\Phi)$ is received, where $\Phi$ is a set of prohibited substitutions. $\pi$ starts by adding them to the substitutions forbidden by its ancestors (\myline{\ref{alg:wp_merge_forbidden}}), and by removing them from $\sent$ (\myline{\ref{alg:wp_update_send}}).
Thus, if some of the substitutions it has sent are not forbidden, they are returned (\myline{\ref{alg:send_sent_back}}). 
Otherwise, the process resumes proof search from its branch, with the new forbidden substitutions, to find new closures (\myline{\ref{alg:resume_with_forbidden}}). It is important to note that in this case, the proof search resumes on the process itself, not in a twin, so the original child goes further in the search, making the backtracking point progress.

The process may also be interrupted or terminated by its parent through the layer operations; for instance, when a sibling cannot be closed. 
In that case, either another substitution is tried, or the process is killed. An interrupted process kills its children and waits for the next message of its parent. This scheme can repeat upwards until reaching the root.

\begin{algorithm}
  \SetEndCharOfAlgoLine{}
  \SetAlgorithmName{Procedure}{}{}
  \caption{$\waitchildren$}
  \label{alg:wait_children}
  \setcounter{AlgoLine}{0}
  \Begin{
    \textbf{var} $R \leftarrow \emptyset$ \label{alg:subst} \tcp*[f]{Closing substitutions received, as pairs $(\pi_c, \Sigma_c)$}

    \While{$\exists~\pi_c \in \awaited(L)$}{ \label{alg:wc_while}
      $\pi_c \rcv m$ \label{alg:rec_subst}

      \eIf{$m = \open$ \label{alg:failure}}{
        \eIf{$|\layers| = 1$}{
          $\fail()$ \label{alg:wc_hasparent}
        }{
          \textbf{var} $A \leftarrow \pop()$ \label{alg:pop_failed} \tcp*[f]{Restore the children and record the failed candidate}\\
          \eIf{$\fld{L}{backtrack} \neq \emptyset$}{
            $\theta \leftarrow \choice(\fld{L}{backtrack})$ \label{alg:retry_choice}\\
            $\tryon(\theta, A)$ \label{alg:retry}
          }{
            $\release(A)$ \label{alg:apply_forbidden}
          }
          $\waitchildren()$ \label{alg:resume_layer}
        }
      }{
        $R \leftarrow R \cup \setof{(\pi_c, \Sigma_c)}$ \label{alg:subst2} \tcp*[f]{Here, $m = \close(\Sigma_c)$}
      }
    }

    \textbf{var} $A \leftarrow \setof{\pi_c \in \fld{L}{children} \mid \neg\sleeping(\pi_c)}$ \label{alg:new_layer}

    \textbf{var} $\cands \leftarrow \bigcup \setof{\Sigma_c \mid (\pi_c, \Sigma_c) \in R,~\pi_c \in A}$ \label{alg:cand}

    \eIf(\tcp*[f]{Agreement on $\theta$}){$\exists~\theta \in \cands \cup \setof{\fld{L}{applied}}.~\forall~(\pi_c, \Sigma_c) \in R.~\pi_c \in A \Rightarrow \theta \in \Sigma_c$\label{alg:success}}{
      $\reply(\close(\setof{\prune(\theta)}))$ \label{alg:agreement_send}\\
      $\killchildren()$ \label{alg:agreement_kill}\\
      \lIf{$\prune(\theta) = \sigma_0$}{$\sleep()$\label{alg:agreement_sleep}}
      $\waitparent()$ \label{alg:backtrack_send}
    }
    {
      $\fld{L}{backtrack} \leftarrow \cands$ \label{alg:subst_for_later_2}\\
      $\sigma' \leftarrow \choice(\fld{L}{backtrack})$ \label{alg:choice}\\
      $\tryon(\sigma', A)$ \label{alg:send_subst_children}\\
      $\waitchildren()$ \label{alg:latter_case_end}
    }
  }
  \medskip
  \Fn{$\tryon(\theta, A)$}{
    $\fld{L}{backtrack} \leftarrow \fld{L}{backtrack} \setminus \{\theta\}$ \label{alg:remove_candidate}\\
    $\push(\theta, A)$ \label{alg:forbidden_next_layer}\\
    \lFor{$\pi_c \in A$}{$\pi_c$ \Send $\candidate(\theta)$} \label{alg:try_send}
  }
\end{algorithm}

\paragraph{Parent's Procedure.}
The parent $\pi$ executes $\waitchildren$ after creating the children of a $\beta$-rule.
It initializes $R$ to the empty set and waits for replies while $\awaited(L)$ is nonempty (\mylines{\ref{alg:subst}}{\ref{alg:wc_while}}).
Whenever a child $\pi_c$ answers $\close(\Sigma_c)$, the parent records the pair $(\pi_c,\Sigma_c)$ in $R$ (\myline{\ref{alg:subst2}}).

If $\pi_c$ answers $\open$ at the first layer, $\pi$ calls $\fail$ (\myline{\ref{alg:wc_hasparent}}).
If $\pi_c$ answers $\open$ at a nested layer, the candidate $\fld{L}{applied}$ has failed.
The call to $\pop$ backtracks to the previous layer, restores the children involved in this attempt and returns their identifiers in $A$ (\myline{\ref{alg:pop_failed}}), while adding the failed substitution to $\fld{L}{forbidden}$.
The layer that proposed the failed candidate is now on top of the stack.
If it still has untried candidates, $\pi$ chooses one and calls $\tryon$ on the same children (\mylines{\ref{alg:retry_choice}}{\ref{alg:retry}}).
Otherwise, $\pi$ calls $\release(A)$ to have them look for new closures under $\fld{L}{applied}$, taking into account both the substitutions forbidden by the ancestors of $\pi$ and those forbidden at the current layer (\myline{\ref{alg:apply_forbidden}}).
In either case, $\pi$ waits for their answers (\myline{\ref{alg:resume_layer}}).

Once all the awaited children have returned closing substitutions, $\pi$ collects the identifiers of the active children in $A$ and their candidates in $\cands$ (\mylines{\ref{alg:new_layer}}{\ref{alg:cand}}).
If $A$ is empty, the children agree on $\theta = \fld{L}{applied}$.
Otherwise, an agreement requires a substitution $\theta$ such that $\theta\in\Sigma_c$ for every pair $(\pi_c,\Sigma_c)\in R$ with $\pi_c\in A$ (\myline{\ref{alg:success}}).
If an agreement is found, $\pi$ sends $\prune(\theta)$ to its parent (\myline{\ref{alg:agreement_send}}).
$\pi$ then kills its children, which are no longer needed (\myline{\ref{alg:agreement_kill}}). If the pruned substitution is $\sigma_0$, it means that $\pi$ is closed under a local substitution, and it falls asleep after its answer (\myline{\ref{alg:agreement_sleep}}), and waits for its parent. If the latter forbids $\prune(\theta)$, $\pi$ restarts its search ($\waitparent$, \myline{\ref{alg:resume_with_forbidden}}).

If there is no common candidate, $\pi$ stores $\cands$ in $\fld{L}{backtrack}$ and arbitrarily chooses a substitution $\sigma'$ from this set (\mylines{\ref{alg:subst_for_later_2}}{\ref{alg:choice}}).
It calls $\tryon(\sigma',A)$ and waits for the answers at the new layer (\mylines{\ref{alg:send_subst_children}}{\ref{alg:latter_case_end}}).
Thus, the remaining candidates are still available at the previous layer if the attempt fails.


\section{Completeness}
\label{sec:completeness}

This section proves the completeness of the proof-search procedure of
\cref{sec:procedure}. Although destructive instantiation is harmless for the usual tableau
calculi, as it preserves proof confluence (if $T$ can be closed, so can $\sigma(T)$), proving
the completeness of a procedure that combines it with eager closure remains difficult.
The main obstacle is the non-monotonicity induced by backtracking: standard completeness
proofs for tableau construction procedures (\eg{} \citet{DBLP:books/daglib/0082098}) consider the
infinite tableau that the procedure would build if it did not terminate on an
unsatisfiable formula, yielding a counter-model and thus a refutation.  With backtracking,
it is not obvious how to construct this infinite derivation, and the notion of
\emph{fairness} on which it relies is cumbersome to define.

Throughout this section, we fix $(T, \sigma)$ as a reference proof of a formula $F$ and use the
${\delta^{+}}^+$-rule of~\citet{beckert1993delta++} in both tableaux (\cref{sec:certif}).
Corresponding uninstantiated formulas therefore yield the same Skolem symbol with
corresponding arguments.

The first part of this section introduces the notions needed to compare the proof state of the procedure with the reference proof: $k$-completeness, mappings and their ordering, which measure the progress of the procedure, and canonical substitutions.
The proof itself, and in particular the treatment of the agreement mechanism and of its layers, is the object of \cref{sec:completeness-itself}.

\subsection{$k$-Completeness, Mappings, and Canonicity}

We start with the notion of $k$-completeness, which bounds the number of applications of $\gamma$-rules.

\begin{definition}[$k$-Complete Branch]
For a given $k \in \nat$, a branch $B$ is \emph{$k$-complete} if every applicable rule on formulas occurring in $B$ has been applied, with $k$ applications of the $\gamma$-rule per $\gamma$-formula.
\end{definition}

It is insightful to think of $k$-completeness as a finite
approximation of completeness: the directed union, for $k \in \nat$ of
$k$-complete branches extending one another does actually form a
complete branch in the usual sense.
%

Each step of the proof search can be identified with a tableau $(T, \sigma)$, where $T$ is the
tree formed by the union of the branches manipulated by the different processes and
$\sigma$ is the composition of all the substitutions used to close some branch.

We also endow each branch with a state,
that is determined by its closing status: it is either open, closed
using a local substitution, or closed using a non-local
substitution. Unlike non-local substitutions, a local one is
necessarily compatible with the rest of the tree, as it only
substitutes variables that are specific to the branch it closes.\\

\begin{figure}
    \centering
    \begin{tikzpicture}


        \coordinate (t1_n1) at (0, 0); 
        \coordinate (t1_n2) at (2.5, 0); 
        \coordinate (t1_n3) at (1.25, 1.5); 
        
        \coordinate (m_b_north) at (0.25, 1.5); 
        \coordinate (m_b_south) at (0.25, 0.25); 

        \node (T) [above=0cm of t1_n3] {$T$};



        \coordinate (t1_b1_n1) at (0.9, 0.75);
        \coordinate (t1_b1_n2) at (1, 0.25); 
        \coordinate (t1_b1_n3) at (0.5, 0); 

        \coordinate (t1_b2_n1) at (1.5, 0.75);
        \coordinate (t1_b2_n2) at (2, 0.25); 
        \coordinate (t1_b2_n3) at (2.2, 0); 

        \coordinate (t1_b3_n1) at (1.6, 0.25); 
        \coordinate (t1_b3_n2) at (1.4, 0); 

        \draw (t1_n1) -- (t1_n2);
        \draw (t1_n1) -- (t1_n3);
        \draw (t1_n2) -- (t1_n3);
        
        \draw[dashed] (t1_n3) to[out=270, in=45] (t1_b1_n1);
        \draw[dashed] (t1_b1_n1) to[out=225, in=45] (t1_b1_n2);
        \draw (t1_b1_n2) to[out=225, in=45] (t1_b1_n3);

        \draw (t1_n3) to[out=270, in=45] (t1_b2_n1);
        \draw (t1_b2_n1) to[out=225, in=45] (t1_b2_n2);
        \draw (t1_b2_n2) to[out=225, in=45] (t1_b2_n3);

        \draw (t1_b2_n1) to[out=225, in=45] (t1_b3_n1);
        \draw (t1_b3_n1) to[out=225, in=45] (t1_b3_n2);    


        \coordinate (t2_n1) at (5.25, 0); 
        \coordinate (t2_n2) at (7.75, 0); 
        \coordinate (t2_n3) at (6.5, 1.5); 

        \node (T') [above=0cm of t2_n3] {$T'$};


        \coordinate (t2_b1_n1) at (6.1, 0.75);
        \coordinate (t2_b1_n2) at (6, 0.25); 
        \coordinate (t2_b1_n3) at (5.5, 0);

        \coordinate (t2_b2_n1) at (6.8, 0.75);
        \coordinate (t2_b2_n2) at (7, 0.25); 
        \coordinate (t2_b2_n3) at (7.5, 0);
        \node[align=center] (t2_b2_closed) [below=0cm of t2_b2_n3] {$B'$};

        \coordinate (t2_b3_n1) at (6.4, 0.5); 
        \coordinate (t2_b3_n2) at (6.6, 0.25); 
        \coordinate (t2_b3_n3) at (6.4, 0); 

        \draw (t2_n1) -- (t2_n2);
        \draw (t2_n1) -- (t2_n3);
        \draw (t2_n2) -- (t2_n3);

        \draw (t2_n3) to[out=270, in=45] (t2_b1_n1);
        \draw (t2_b1_n1) to[out=225, in=45] (t2_b1_n2);
        \draw (t2_b1_n2) to[out=225, in=45] (t2_b1_n3);

        \draw[dashed] (t2_n3) to[out=270, in=45] (t2_b2_n1);
        \draw[dashed] (t2_b2_n1) to[out=225, in=45] (t2_b2_n2);
        \draw[dashed] (t2_b2_n2) to[out=225, in=45] (t2_b2_n3);

        \draw (t2_n3) to[out=270, in=45] (t2_b3_n1);
        \draw (t2_b3_n1) to[out=225, in=45] (t2_b3_n2);
        \draw (t2_b3_n2) to[out=225, in=45] (t2_b3_n3);


        \coordinate (m1) at (3, 0.6); 
        \coordinate (m2) at (4.75, 0.6); 
        \draw (m2) edge[->, bend right] node[below=2pt, pos=0.5] {$m$} node[above=0pt, pos=0.5] {$m(B') \extendedby B'$}  (m1);
    \end{tikzpicture}
    \caption{The branch $B'$ is mapped to the initial segment $m(B')$, which means $B'$ contains at least all the formulas of $m(B')$.}
    \label{fig:mapping}
\end{figure}
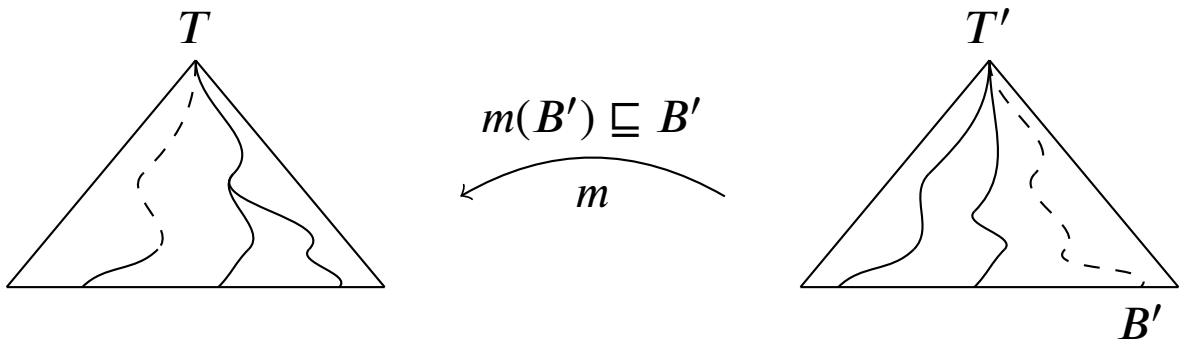

We now introduce \emph{mappings}, a tool that relates a tableau-proof
state to a reference proof, by identifying branches between both proof
trees, as depicted in \cref{fig:mapping}. This comes with an
order relation over mappings. These notions will measure the progress
made by the procedure on its proof state, by ensuring that the rules
applied in the reference tableau are eventually mirrored.

In more detail, consider, in the procedure's proof state, a branch
that is mapped to an initial segment of some branch in the reference
proof. Take the next rule applied to this initial segment. The
mapping mechanism allows us to track the development of the procedure's
branch relative to its reference counterpart, by pointing out the
reference rule that eventually needs to be applied by the
procedure. This requirement is however overridden in case an
alternative way of closing the branch is found, which is, obviously,
the best possible outcome. Hence, mappings should ignore closed
branches.

\begin{definition}[Mapping (\cref{fig:mapping})]
\label{def:mapping}
Let $(T, \sigma)$ and $(T', \sigma')$ be two tableaux derived from $F$.  A
mapping $m$ from $T'$ to $T$ is a function that associates all
$B' \in \openbranches{\sigma'}{T'}$ to an initial segment in $T$ such that
$\mathcal{F}(m(B')) \subseteq \mathcal{F}(B')$ (up to renaming of free variables).
\end{definition}

We denote by $\image{m}$ the multiset image of a mapping $m$, and by
$\multiplicity{m}{B}$ the number of occurrences of an initial segment $B$ within that
image. Multiset ordering combined with the initial segment relation
yields an order over mappings.

\begin{definition}[Mappings Ordering (\cref{fig:mapping_order})]
\label{def:mapping_order}
Let $(T, \sigma)$ be a tableau. Let $T_1$ and $T_2$ be two tableaux
and let $m_1, m_2$ be mappings from $T_1$ to $T$ and from $T_2$ to $T$
respectively. $m_2 \MapPrec m_1$ if and only if:
\begin{itemize}
\item $\image{m_2} \not = \image{m_1}$
\item for any $B \in T$ such that
$\multiplicity{m_2}{B} > \multiplicity{m_1}{B}$, there exists $B' \in T$ such
that $B' \strictlyextendedby B$ and
$\multiplicity{m_2}{B'} < \multiplicity{m_1}{B'}$.
\end{itemize}
\end{definition}

The order $\MapPrec$ compares the images of mappings
according to the multiset extension of \citet{dershowitz1979multisetorder} to the relation
$\strictlyextendedby^{-1}$ over branches. As such, $\MapPrec$ is a
strict partial order. Furthermore, because elements of the images
belong to the finite set of initial segments of $T$,
$\strictlyextendedby^{-1}$ is well-founded, and so is
$\MapPrec$.

In simpler words, $m_2$ is smaller than $m_1$ if, for each branch
$B_2 \in T_2$, $m_2(B_2)$ is an extension of some $m_1(B_1)$ with
$B_1 \in T_1$ ; if at least one of these extensions is strict (the
images must differ) ; coupled with multiplicity conditions because
several branches can be mapped to the same initial segment.

\begin{figure}
    \vspace*{-10px}
    \centering
    \begin{tikzpicture}


        \coordinate (t1_n1) at (-1.25, 0); 
        \coordinate (t1_n2) at (1.25, 0); 
        \coordinate (t1_n3) at (0, 1.5); 


        \node (T) [above=0cm of t1_n3] {$T$};

        \coordinate (t1_b1_n1) at (-0.4, 0.75);
        \coordinate (t1_b1_n2) at (-0.5, 0.25); 
        \coordinate (t1_b1_n3) at (-1, 0); 

        \coordinate (t1_b2_n1) at (0.3, 0.75);
        \coordinate (t1_b2_n2) at (0.5, 0.25); 
        \coordinate (t1_b2_n3) at (1, 0); 

        \coordinate (t1_b3_n1) at (0.1, 0.25); 
        \coordinate (t1_b3_n2) at (-0.1, 0); 

        \draw (t1_n1) -- (t1_n2);
        \draw (t1_n1) -- (t1_n3);
        \draw (t1_n2) -- (t1_n3);
        
        \draw (t1_n3) to[out=270, in=45] (t1_b1_n1);
        \draw (t1_b1_n1) to[out=225, in=45] (t1_b1_n2);
        \draw (t1_b1_n2) to[out=225, in=45] (t1_b1_n3);

        \draw[dashed] (t1_n3) to[out=270, in=45] (t1_b2_n1);
        \draw (t1_b2_n1) to[out=225, in=45] (t1_b2_n2);
        \draw (t1_b2_n2) to[out=225, in=45] (t1_b2_n3);

        \draw (t1_b2_n1)[dotted] to[out=225, in=45] (t1_b3_n1);
        \draw (t1_b3_n1) to[out=225, in=45] (t1_b3_n2);    


        \coordinate (t2_n1) at (2.25, 0); 
        \coordinate (t2_n2) at (4.75, 0); 
        \coordinate (t2_n3) at (3.5, 1.5); 


        \node (T') [above=0cm of t2_n3] {$T_1$};

        \coordinate (t2_b1_n1) at (3.1, 0.75);
        \coordinate (t2_b1_n2) at (3, 0.25); 
        \coordinate (t2_b1_n3) at (2.5, 0); 

        \coordinate (t2_b2_n1) at (3.8, 0.75);
        \coordinate (t2_b2_n2) at (4, 0.25); 
        \coordinate (t2_b2_n3) at (4.5, 0); 

        \coordinate (t2_b3_n1) at (3.4, 0.5); 
        \coordinate (t2_b3_n2) at (3.6, 0.25); 
        \coordinate (t2_b3_n3) at (3.4, 0); 

        \draw (t2_n1) -- (t2_n2);
        \draw (t2_n1) -- (t2_n3);
        \draw (t2_n2) -- (t2_n3);

        \draw (t2_n3) to[out=270, in=45] (t2_b1_n1);
        \draw (t2_b1_n1) to[out=225, in=45] (t2_b1_n2);
        \draw (t2_b1_n2) to[out=225, in=45] (t2_b1_n3);

        \draw[dashed] (t2_n3) to[out=270, in=45] (t2_b2_n1);
        \draw[dashed] (t2_b2_n1) to[out=225, in=45] (t2_b2_n2);
        \draw[dashed] (t2_b2_n2) to[out=225, in=45] (t2_b2_n3);

        \draw (t2_n3) to[out=270, in=45] (t2_b3_n1);
        \draw (t2_b3_n1) to[out=225, in=45] (t2_b3_n2);
        \draw (t2_b3_n2) to[out=225, in=45] (t2_b3_n3);


        \coordinate (t3_n1) at (-2.25, 0); 
        \coordinate (t3_n2) at (-4.75, 0); 
        \coordinate (t3_n3) at (-3.5, 1.5); 

        \node (T'') [above=0cm of t3_n3] {$T_2$};

       \coordinate (t3_b1_n1) at (-3.2, 0.75);
       \coordinate (t3_b1_n2) at (-3, 0.25); 
       \coordinate (t3_b1_n3) at (-2.5, 0); 

       \coordinate (t3_b2_n1) at (-3.8, 0.75);
       \coordinate (t3_b2_n2) at (-4, 0.25); 
       \coordinate (t3_b2_n3) at (-4.5, 0); 

       \coordinate (t3_b3_n1) at (-3.4, 0.5); 
       \coordinate (t3_b3_n2) at (-3.6, 0.25); 
       \coordinate (t3_b3_n3) at (-3.4, 0); 

       \draw (t3_n1) -- (t3_n2);
       \draw (t3_n1) -- (t3_n3);
       \draw (t3_n2) -- (t3_n3);

       \draw (t3_n3) to[out=270, in=45] (t3_b1_n1);
       \draw (t3_b1_n1) to[out=225, in=45] (t3_b1_n2);
       \draw (t3_b1_n2) to[out=225, in=45] (t3_b1_n3);

       \draw[dotted] (t3_n3) to[out=270, in=45] (t3_b2_n1);
       \draw[dotted] (t3_b2_n1) to[out=225, in=45] (t3_b2_n2);
       \draw[dotted] (t3_b2_n2) to[out=225, in=45] (t3_b2_n3);

       \draw (t3_n3) to[out=270, in=45] (t3_b3_n1);
       \draw (t3_b3_n1) to[out=225, in=45] (t3_b3_n2);
       \draw (t3_b3_n2) to[out=225, in=45] (t3_b3_n3);


        \coordinate (m1) at (1.25, 0.9); 
        \coordinate (m2) at (2.25, 0.9); 
        \draw (m2) edge[->, bend right] node[above, pos=0.5] {$m_1$} (m1);

        \coordinate (m3) at (-1.25, 0.9); 
        \coordinate (m4) at (-2.25, 0.9); 
        \draw (m4) edge[->, bend left] node[above, pos=0.5] {$m_2$} (m3);

    \end{tikzpicture}
    \caption{$m_2 \MapPrec m_1$}
    \label{fig:mapping_order}
    \vspace*{-20px}
\end{figure}

\begin{example}
Let $T$, $T_1$ and $T_2$ be three tableaux with two mappings $m_1: T_1 \to T$
and $m_2: T_2 \to T$, and initial segments $A, B, A', B' \in T$. Assume that
$A',B'$ are respective strict extensions of $A,B$, i.e.,
$A \strictlyextendedby A'$ and  $B \strictlyextendedby B'$. 
Given mappings $m_1$ with $\image{m_1}=\setof{ A, A, B }$ and $m_2$ with
$\image{m_2}=\setof{ A', A', A, B' }$, we have $m_2 \MapPrec m_1$. Two mappings
with images $\setof{ A }$ and $\setof{ B }$ are incomparable.
\end{example}

The target tableau $T$ of mappings compared by $\MapPrec$ has
to be unique. Consequently, it is possible to
compare either two different derivations extending the same original tableau,
or two different mappings from a single tableau. In
particular, it allows the identification of \emph{minimal} mappings,
that is, mappings where the initial segments of the image are maximally
extended.

\begin{definition}[\label{def:mapped_tableau}Mapped Tableau]
Consider $(T, \sigma)$ and $(T', \sigma')$ two tableaux. 
Let $m$ be one of the minimal mappings from $T'$ to $T$.
A pair composed of the tableau $(T', \sigma')$ and $m$ is
called a \emph{mapped tableau}.
\end{definition}

This definition considers only the ``most extended'' mapping, and
discards irrelevant ones --- for instance, trivial mappings that match all
branches to the root node. Note that only open branches of $T'$ are
mapped, in particular, if $T$ is a closed tableau and $m: T' \to T$ a
minimal mapping, $\image{m}$ contains the remaining formulas needed to
close $T'$. Note, as well, that mappings do not consider the
substitutions $\sigma$ and $\sigma'$, which is why they are often
implicit: substitutions are constrained by \emph{canonicity} (\cref{def:canonical}).

\begin{definition}[Fully Mapped Branches and Subtrees]
Let $(T', m)$ be a mapped tableau with mapping $m$ from $T'$ to $T$. A branch
$B' \in T'$ is said to be \emph{fully mapped} if $m(B')$ is minimal, that is to
say $m(B')$ is a branch of $T$. A subtree of $T'$ is fully mapped if each of its
branches is fully mapped.
\end{definition}

\begin{lemma}[$l$-Complete Branches are Fully Mapped]
\label{lem:complete-fully-mapped}
Let $l\in\nat$ and let $T'$ be a mapped tableau with mapping $m$ to $T$.
If each $\gamma$-formula is instantiated at most $l$ times on each branch of $T$, then every $l$-complete open branch of $T'$ is fully mapped.
\end{lemma}
\begin{proof}
Let $B'$ be an $l$-complete open branch of $T'$ and let $S=m(B')$.
Suppose that $S$ does not end at a leaf of $T$.
The next rule in $T$ applies to a formula of $S$, which also occurs on $B'$ up to renaming.
Since $B'$ is $l$-complete and the rule is applied within the limit $l$ in $T$, its conclusion on at least one child of $S$ already occurs on $B'$.
Thus, for some immediate extension $S'$ of $S$, we have $\mathcal{F}(S')\subseteq\mathcal{F}(B')$ up to renaming.
Replacing $S$ by $S'$ gives a mapping $m\{B'\mapsto S'\}\MapPrec m$, contradicting the minimality of $m$ (\cref{def:mapped_tableau}).
Hence $S$ ends at a leaf of $T$ and $B'$ is fully mapped.
\end{proof}

By definition, if $(T, \sigma)$ is closed, all its branches are closed by $\sigma$. However, a
tableau $(T_1, \sigma_1)$ fully mapped on $(T, \sigma)$ is not necessarily closed. This is because
the substitutions $\sigma_1$ on $B'$ and $\sigma$ on $m(B')$ may disagree: substitutions are not
taken into account by mappings.

We now relate the substitutions found on individual branches to a single substitution closing the whole tableau.

\begin{definition}[Canonical Branches and Substitutions]
\label{def:canonical}
Let $\sigma$ be a global unifier of a tableau $T$ and $B$ a branch of $T$.
A substitution $\sigma'$ for $B$ is \emph{canonical} with respect to $\sigma$ if $\sigma$ refines $\sigma'$ when restricted to the free variables of $T$ (up to the renaming), \ie{} if $\sigma=(\sigma'\circ\sigma'')_{\upharpoonright FV(T)}$ for some substitution $\sigma''$.
We then say that $B$ is \emph{canonically instantiated} by $\sigma'$.
\end{definition}

In order to prove the termination of the procedure for a given root and a finite
$\gamma$-rule application limit, we also rely subsequently, in several places, on the existence
of a fixed upper bound on the number of applicable rules (and therefore branches), and for
any branch, on the number of (local or non-local) closing substitutions. We do not detail
in this paper the combinatorial calculations of this well-understood result.

\subsection{Completeness of the Proof-Search Procedure}
\label{sec:completeness-itself}

We consider tableaux rooted in $F$ and mapped to the reference tableau $T$ along \cref{def:mapping}.
Among the possible
mappings from a tableau to $(T, \sigma)$, we will consider the minimal ones, and
thus the resulting tableau is a mapped tableau
(\cref{def:mapped_tableau}).

Building on the previous definitions and results, we now study the agreement
mechanism and its layers, which is the last missing piece to show completeness.
By extension, we will sometimes use the term \emph{layer} to talk about the
parent node of a layer.

\begin{lemma}[Finite Nesting of Agreement Layers]
\label{lem:finit_nested_agreement_layer}
There is a finite number of nested agreement layers.
\end{lemma}

\begin{proof}
  Let us consider a node or a layer that has $n$ children. To create a nested agreement
  layer, all the children must have answered a substitution ($\waitchildren$,
  \myline{\ref{alg:wc_while}}). Then, a substitution $\sigma$ is picked among the answers and
  sent to the children ($\waitchildren$,
  \mylines{\ref{alg:choice}}{\ref{alg:send_subst_children}}). Those which have not answered $\sigma$ then create a twin, instantiated by $\sigma$. This creates at most $n-1$
  twins in the new agreement layer. As a result, for a node with $n$ children, the
  agreement layer at depth $k$ contains at most $n-k$ active children, and the maximal nesting
  depth cannot exceed $n$.
\end{proof}

\begin{lemma}[Inheritance of Forbidden Substitutions]
\label{lem:forbidden_subsequent_agreement_layers}
Let $L$ be an agreement layer and $\sigma$ a substitution forbidden by $L$.
As long as $L$ remains on the layer stack, every layer subsequently nested within $L$ inherits this prohibition.
\end{lemma}

\begin{proof}
By \cref{lem:finit_nested_agreement_layer}, the nesting depth of agreement layers is bounded.
We proceed by induction on the depth $\ell$ relative to $L$.

For $\ell=0$, we consider $L$ itself.
When $\sigma$ is first forbidden by $L$, the claim holds by assumption.
Whenever the search returns to $L$ after a failed attempt, the set of forbidden substitutions can only grow ($\pop$, $\waitchildren$, \myline{\ref{alg:pop_failed}}).
In particular, $\sigma$ remains forbidden by $L$.

Consider now a layer at depth $\ell+1$.
It inherits the substitutions forbidden by the layer at depth $\ell$ in which it was created ($\push$, $\waitchildren$, \myline{\ref{alg:forbidden_next_layer}}).
By the induction hypothesis, these include $\sigma$.
As in the base case, returning to this layer preserves the prohibition.

Once the prohibition is communicated to the children, they add it to their own forbidden substitutions ($\release$, $\waitchildren$, \myline{\ref{alg:apply_forbidden}}, and $\waitparent$, \myline{\ref{alg:wp_merge_forbidden}}).
Each child retains these substitutions under $\alpha$-, $\delta$- and $\gamma$-rule applications and passes them on to its children upon applying a $\beta$-rule ($\proofsearch$, \mylines{\ref{alg:unary_begin}}{\ref{alg:beta_wait}}), as well as to any twin it creates ($\waitparent$, \myline{\ref{alg:wp_twin_start}}).

When a child fails ($\fail$), it resets its own layer stack ($\killchildren$) and retains the prohibitions received from its parent while awaiting further instructions ($\waitparent$).
The child's failure leaves the parent's set $\forbidden$ unchanged, and thus $\sigma$ remains in the substitutions forbidden by $L$.
\end{proof}

An \emph{iteration} starts when the root calls $\proofsearch$ on $B_0$ with an initial limit $k$.
It ends when the root finds a proof or calls $\fail()$.
In the latter case, the recursive call in $\fail()$ starts the next iteration with limit $k+1$ ($\proofsearch$, \myline{\ref{alg:ps_restart_proof}}).

\begin{lemma}[Termination of an Iteration]
\label{lem:termination}
For any initial $\gamma$-rule application limit $k$, the root either finds a proof or calls $\fail()$ in finite time.
\end{lemma}

\begin{proof}
For a given root and limit, there is only a fixed finite number of rules that
can be applied and a finite number of available substitutions that can unify at
least one branch ($\proofsearch$, \myline{\ref{alg:closure}}).

In particular, the depth of the proof tree is bounded.
Suppose, for a contradiction, that an iteration does not terminate.
Over the whole iteration, consider a deepest node at which the search continues indefinitely without finding a closure or reporting failure.
At this node, choose a deepest agreement layer $L_\bot$ that neither reaches an agreement nor fails (\cref{lem:finit_nested_agreement_layer}).
Each awaited child answers in finite time, and every layer subsequently nested within $L_\bot$ either reaches an agreement or fails in finite time.
If a child answers $\open$ at $L_\bot$, the parent calls $\fail()$ at the first layer or $\pop()$ at a nested layer ($\waitchildren$, \mylines{\ref{alg:failure}}{\ref{alg:pop_failed}}).
In either case $L_\bot$ fails, contradicting our choice of this layer.

We find a contradiction by induction on the number of possible substitutions,
that is to say, the number of substitutions that have not yet been forbidden by
the layer $L_\bot$. If all substitutions are forbidden, the children answer $\open$ in finite time and $L_\bot$ fails, a contradiction.
Otherwise, the parent node of the layer
picks one candidate substitution from its children's replies ($\waitchildren$, \myline{\ref{alg:choice}}), and three cases can happen:
\begin{itemize}
\item The children unanimously accept the substitution ($\waitchildren$, \mylines{\ref{alg:success}}{\ref{alg:backtrack_send}}).
The parent thus finds an agreement, contradicting our choice of $L_\bot$.

\item The children accept the substitution, but some of them generate complementary
  substitutions ($\waitchildren$, \myline{\ref{alg:choice}}). This creates another deeper
  agreement layer, made of the active children ($\waitchildren$,
  \myline{\ref{alg:new_layer}}), and to which the candidate is sent ($\waitchildren$,
  \mylines{\ref{alg:send_subst_children}}{\ref{alg:latter_case_end}}).
  By the choice of $L_\bot$, this new layer either reaches an agreement or fails in finite time.
  If the children reach an agreement, the parent reports the corresponding substitution after pruning ($\waitchildren$, \myline{\ref{alg:agreement_send}}).
  Alternatively, a child may answer $\open$, in which case the parent backtracks as in the next case.

\item A child answers $\open$ in the nested layer.
The parent calls $\pop()$ to restore the previous layer and record the failed candidate ($\waitchildren$, \myline{\ref{alg:pop_failed}}).
It then tries another candidate or, if none remains, calls $\release(A)$ (\mylines{\ref{alg:retry_choice}}{\ref{alg:apply_forbidden}}).
\end{itemize}

All cases lead either to a contradiction or the rejection of the chosen complementary
substitution. Since there is a finite number of such possible complementary substitutions,
they are all rejected in finite time, the layer has to forbid the candidate substitution
(\cref{lem:forbidden_subsequent_agreement_layers}) and resume proof search among its
children ($\waitchildren$, \myline{\ref{alg:apply_forbidden}}). But since at least one
substitution was forbidden, we can apply the induction hypothesis for a contradiction.
\end{proof}

The number $r$ of rules applicable on a branch counts the remaining expansion steps along a longest path under the given limit.
It takes into account all the formulas of the initial branch and their subformulas, including the instances yet to be generated by $\gamma$-rules.

\begin{lemma}[Canonical Substitutions Extend to Siblings]\label{lem:sufficiently-large-canonical}
  Let $T'$ be a tableau mapped to $T$ and let $\sigma$ be a global unifier of $T$.  Let
  $B'$ be a branch of $T'$.  Assume that $T'$ was generated by the proof-search procedure
  of \cref{sec:procedure} with a sufficiently large $\gamma$-rule application limit. If
  $\sigma'$ is canonical for $B'$ w.r.t. $\sigma$, then $\sigma'$ is canonical for all the siblings of
  $B'$ in $T'$.
\end{lemma}
\begin{proof}
  Let $l$ be the maximum number of instantiations of any one $\gamma$-formula \emph{across all
    branches} of $T$, taking $l=0$ if no $\gamma$-rule is applied.  By \emph{sufficiently
    large}, we mean that the limit $k$ used to generate $T'$ satisfies $k\geq l$.

  Assume that $\sigma'$ is canonical for $B'$ but not for one of its siblings, $B''$. It means
  that there is a conflict on the instantiation of free variables between $B'$ and
  $B''$. We proceed by induction on the number of conflicts. We treat only the case where
  there is at least one conflict, as the base case is impossible. Let $X$ be the
  conflicting free variable. As $T'$ is mapped, it means that the application order
  between the reference proof $T$ and $T'$ for the $\gamma$-formula $q$ introducing $X$ is
  reversed: it happens \emph{after} branching in $T$ and \emph{before} branching in $T'$,
  leading to the conflict.

  Hence, the number of reintroductions \emph{across all the branches} of $q$ in $T$ is
  \emph{at least} 2; and $k \geq 2$ by assumption. Consequently, $q$ can be reapplied in
  $B''$, and after sufficient development, the conflict disappears as at least the branch
  closed by the initial instantiation of $X$ is also closed after reapplication (by the
  fact that $T'$ is mapped). Hence, the induction hypothesis suffices to conclude this
  proof.
\end{proof}

\begin{lemma}[Canonical Branches Find Substitutions]
\label{lem:canonical_branch_finds_substitution}
Let $T'$ be a tableau mapped to $T$ and let $\sigma$ be a global unifier of $T$.
Assume that $T'$ was generated by the proof-search procedure of \cref{sec:procedure} with a sufficiently large $\gamma$-rule application limit.
Let $B'$ be a branch of $T'$ instantiated with a substitution $\sigma'$ canonical with respect to $\sigma$.
If no canonical substitution is
forbidden, then $B'$ generates a substitution that is able to close a (possibly not
strict) extension of $B'$ by the procedure and does not forbid any canonical substitution
by doing so.
\end{lemma}

\begin{proof}
  Let $k$ be the sufficiently large limit as given in
  \cref{lem:sufficiently-large-canonical}. Let $m$ be the minimal mapping from $T'$ to
  $T$ and let $B=m(B')$. Throughout the proof, we work up to a consistent renaming of
  free variables across branches. By definition of $m$, every formula of $B$ occurs in
  $B'$. Since $\sigma'$ is canonical with respect to $\sigma$, $\sigma$ refines $\sigma'$
  (\cref{def:canonical}).

We proceed by induction on the number $r$ of rules applicable in $B'$.
If $r=0$, then $B'$ is $k$-complete and, since $k\geq l$, fully mapped by
\cref{lem:complete-fully-mapped}. Since $\sigma$ closes $B$ and refines $\sigma'$, the complementary
literals closing $B$ remain unifiable after applying $\sigma'$, and the procedure finds a unifier
($\proofsearch$, \mylines{\ref{alg:local_closure_begin}}{\ref{alg:global_closure_end}}), which concludes this case.

If $r > 0$, suppose that an $\alpha$-, $\delta$-, or $\gamma$-rule is applied to $B'$ ($\proofsearch$, \mylines{\ref{alg:unary_begin}}{\ref{alg:unary_apply}}).
Since the substitution and the forbidden substitutions are unchanged, it suffices to show that the resulting tableau is still mapped.
The only child of $B'$ still contains all the formulas of $B=m(B')$ up to renaming.
If no strict extension of $B$ in $T$ is included in this child, we keep $B$ as its image.
Otherwise, we extend $B$ as far as possible in $T$ while preserving this inclusion.
In both cases, the mapping is minimal since the image of the child cannot be extended any further and the other branches are unchanged.
By the outer induction hypothesis on $r$, the child therefore returns a substitution without forbidding any canonical substitution.

If a $\beta$-rule is applied to $B'$, it generates several children $C_i$ ($\proofsearch$, \mylines{\ref{alg:beta_begin}}{\ref{alg:beta_wait}}).
Each $C_i$ contains the formulas of $B$ up to renaming, so the same argument yields a minimal mapping for the resulting tableau.
Each $C_i$ inherits $\sigma'$ and the forbidden substitutions.
By the outer induction hypothesis on $r$, each child returns closing substitutions without forbidding any canonical substitution.

We show that the agreement mechanism launched by $\waitchildren$,
\mylines{\ref{alg:new_layer}}{\ref{alg:latter_case_end}} succeeds without forbidding any
canonical substitution whenever the substitution applied is canonical. We proceed by
induction on the number of active children in the current agreement layer.

If there is only one active child, there is only one candidate substitution, which means
that $\cands$ ($\waitchildren$, \myline{\ref{alg:cand}}) has only one candidate and thus
returns this pruned substitution to the parent without forbidding any substitution (as
$\release$ is not called); which is a success case.


Otherwise, the current agreement layer $L$ has $n > 1$ active children. They all propose
substitutions; and there are two cases. Either all the children agree on a substitution
($\waitchildren$, \myline{\ref{alg:success}}); and it is a success case as no substitution
has been forbidden. Or there is no immediate agreement, and in this case, there is more
than one candidate substitution ($\waitchildren$,
\myline{\ref{alg:subst_for_later_2}}). We proceed by induction on the total number of
candidate substitutions (considering the ones we can also get after forbidding
substitutions). There cannot be only one as otherwise, an agreement would have been found
trivially. Hence, the parent tries a candidate $\sigma_k$ proposed by an active child
($\waitchildren$, \mylines{\ref{alg:choice}}{\ref{alg:send_subst_children}} and $\tryon$,
\myline{\ref{alg:try_send}}).

Then, we cannot directly assume that the deeper agreement layer created with less active
children by $\push$ ($\waitchildren$, \myline{\ref{alg:forbidden_next_layer}}) succeeds as
we do not know whether $\sigma_k$ is canonical for all the children or not. Consequently, we
proceed by cases on whether this deeper agreement layer agrees. If so, this is a success
case as the forbidden substitutions of deeper agreement layers do not affect the ones of
$L$, so no canonical substitution is forbidden by $L$. Otherwise, the children do not
agree on this substitution, and there are two more cases:
\begin{enumerate}
\item If $\sigma_k$ is canonical for the children it originates from, this is a contradiction:
  by \cref{lem:sufficiently-large-canonical}, this substitution is also canonical for all
  the siblings. Hence, the (first inner) induction hypothesis applies, and the deeper
  agreement layer succeeds as it has strictly less active childen; which directly
  contradicts the failure of this deeper layer.
\item If $\sigma_k$ is not canonical, then there are two more cases: either there are more
  candidate substitutions ($\waitchildren$, \myline{\ref{alg:retry_choice}}); and the
  number of candidates decreases ($\waitchildren$, \myline{\ref{alg:retry}}, $\tryon$,
  \myline{\ref{alg:remove_candidate}}). In this case, we can conclude by (second inner)
  induction hypothesis. Otherwise, all the candidate substitutions are forbidden
  ($\waitchildren$, \myline{\ref{alg:apply_forbidden}}); but as this case can only be
  reached if there were no canonical substitutions in the layer at the start, no canonical
  substitution gets forbidden. By the outer induction hypothesis, as no canonical
  substitution is forbidden and a canonical substitution is still applied, the children
  generate new candidate substitutions, and we come back to one of the earlier cases. As
  there is a finite number of candidate substitutions, an agreement will eventually be
  reached.
\end{enumerate}

Hence the children agree at the initial layer, and $B'$ returns a substitution without forbidding any canonical substitution.
\end{proof}

\begin{theorem}[\goeland's Procedure is Complete]\label{thm:completeness}
Assume that there exists a tableau $(T,\sigma)$ that is a proof for a closed formula $F$. The proof-search procedure of
\cref{sec:procedure} generates a proof for $F$.
\end{theorem}

\begin{proof}
  Fix such a proof $(T,\sigma)$.
  By \cref{lem:termination}, each iteration takes finite time.
  Whenever the root calls $\fail()$, the initial limit increases by one ($\proofsearch$, \myline{\ref{alg:ps_restart_proof}}).
  Only finitely many such increments are needed to reach a sufficiently large $\gamma$-rule application limit $k$ as required by \cref{lem:canonical_branch_finds_substitution}.
  Unless a proof is found earlier, the procedure therefore reaches such an iteration in finite time.
  At the start of this iteration, the root branch is canonically instantiated by the empty substitution and no substitution is forbidden.
  By \cref{lem:canonical_branch_finds_substitution}, the procedure finds a proof for $F$.
\end{proof}


\section{Deduction Modulo Theory}
\label{sec:dmt}

In automated theorem proving, reasoning on large theories can be frequent, especially in
problems involving hardware or software proof obligations. However, adding the axioms of
such theories to the hypotheses of a problem is rarely usable in practice. Indeed, they
can contain thousands of axioms, and the resulting increase in the size of the problem
does not allow for efficient reasoning. Deduction modulo theory (\DMT{}), introduced by
Gilles Dowek, Thérèse Hardin and Claude
Kirchner~\citep{dowek2003theoremprovingmodulo,dowek2015deduction}, offers a generic way to
handle them.  The main idea is to turn axioms into computational rules, resulting in a
reduction of the proof-search space.  Its integration into tableaux was first studied by
~\citet{bonichon2004tamed}, and then implemented in
\zenonmodulo{}~\citep{delahaye2013zenonmodulo} and \iprovermodulo{}~\citep{burel2011dmt},
showing an improvement in terms of performance on theories with a large number of
axioms~\citep{bury2015typeDMT,burel2020DMT}.

The advantage of \DMT{} can already be noticed in the small example of
\cref{fig:tableau_proof_of_inclusion} when considering the theorem
$\forall a.\; a \subseteq a$ under the axiom
$\forall a, b.\; a \subseteq b \Leftrightarrow \forall x.\; x \in a \Rightarrow x \in b$.  As the predicate and its definition are
equivalent, the tableau proof needs to explore two branches to manage this axiom. This
kind of axiom is a great bottleneck for the tableau method, as the branching it induces
leads to an explosion of the proof-search space; and can lead to create many agreement
layers in the procedure of \cref{sec:procedure}. If, however, the axiom is picked out of
the proof search and transformed into the rewrite rule
$A \subseteq B \rewrites \forall x.\; x \in A \Rightarrow x \in B$, where $A$ and $B$ are free variables awaiting an
instantiation, the tableau is closed in a few steps, without branching.

\begin{figure}
    \framebox[\textwidth]{
        \parbox{\textwidth}{
            \begin{subfigure}{1\textwidth}
                \begin{prooftree}
                    \rootAtTop

                    \AXCm{\odot}
                    \RLm{\odot}
                    \UICm{c \subseteq c, \forall x.\;x \in c \Rightarrow x \in c}

                    \AXCm{\odot}
                    \RLm{\odot}
                    \UICm{c' \in c, \neg(c' \in c)}
                    \RLm{\alpha_{\neg\Rightarrow}}
                    \UICm{\neg(c' \in c \Rightarrow c' \in c)}
                    \RLm{\delta_{\neg\forall}}
                    \UICm{\neg(c \subseteq c), \neg(\forall x.\; x \in c \Rightarrow x \in c)}
                    \RLm{\beta_\Leftrightarrow}
                    \BICm{c \subseteq c \Leftrightarrow \forall x.\; x \in c \Rightarrow x \in c}
                    \RLm{\gamma_\forall, \gamma_\forall}
                    \UICm{\neg(c \subseteq c)}
                    \RLm{\delta_{\neg\forall}}
                    \UICm{\forall a, b.\; a \subseteq b \Leftrightarrow \forall x.\; x \in a \Rightarrow x \in b, \neg(\forall a.\; a \subseteq a)}
                \end{prooftree}
                \caption{Tableau proof that $a \subseteq a$.}
                \label{fig:tableau_proof_of_inclusion_tableau}
            \end{subfigure}

            \medskip 

            \begin{subfigure}{1\textwidth}
                \begin{prooftree}
                    \rootAtTop
                    \AXCm{\odot}
                    \RLm{\odot}
                    \UICm{c' \in c, \neg(c' \in c)}
                    \RLm{\alpha_{\neg\Rightarrow}}
                    \UICm{\neg(c' \in c \Rightarrow c' \in c)}
                    \RLm{\delta_{\neg\forall}}
                    \UICm{\neg(\forall x.\;x \in c \Rightarrow x \in c)}
                    \RLm{c \subseteq c \rewrites \forall x.\; x \in c \Rightarrow x \in c}
                    \UICm{\neg (c \subseteq c)}
                    \RLm{\delta_{\neg\forall}}
                    \UICm{\neg(\forall a.\; a \subseteq a)}
                \end{prooftree}
                \caption{Tableau proof with deduction modulo theory that $a \subseteq a$.}
                \label{fig:tableau_dmt_proof_of_inclusion}
            \end{subfigure}
        }
    }
    \caption{Comparison between a standard tableau proof and a proof that uses a rewrite system thanks to deduction modulo theory.}
    \label{fig:tableau_proof_of_inclusion}
\end{figure}

\subsection{Building the Rewrite System}

\paragraph{From axioms to rewrite rules.}
As we aim at a general-purpose procedure, axioms are not translated by hand, but with a
heuristic~\citep{burel2020DMT}: an axiom $\forall \vec{x}.\; P \Leftrightarrow A$, where
$P$ is an atom, $A$ is not a literal and $\fv(A) \subseteq \fv(P)$, is removed from the problem
and replaced by the rule $P \rewrites A$.  We thus refrain from transforming, for
instance, an axiom expressing the commutativity of an operation, as it inevitably leads to
an endless sequence of rewrite steps once triggered.  However, such a criterion cannot
guarantee that the generated system terminates, and it is more effective to ensure
termination while searching for a proof: when a literal is generated, we first check for
closure, and only if the branch is not closed do we apply one step of rewriting.  As the
rewriting of a literal does not produce a literal, a literal cannot be rewritten
indefinitely. Nevertheless, this heuristic still does not prevent looping due to rewrite
rules. For instance, adding the rule $P \rewrites P \land P$ to the rewrite system leads
to a trivial divergence in the proof-search procedure.

\paragraph{Polarized \DMT{}.}
By remarking that $P \Leftrightarrow A$ is a shortcut for $(P \Rightarrow A) \land (A \Rightarrow P)$, axioms of the form $\forall \vec{x}.\; P \Rightarrow A$ appear to be promising candidates for rewrite rules.
This is the idea behind polarized \DMT{}~\citep{dowek2002theory,hermant18polarized}: a rule carries the polarity of $P$ in its axiom, and is only applied to occurrences of $P$ with this polarity.
In practice, as tableau rules keep the syntactic integrity of the formulas, it suffices to pick the rules corresponding to the polarity of the literal to rewrite.

\paragraph{Preskolemization.}
In a proof by refutation, existentially quantified formulas are skolemized during the proof search, but the native skolemization yields a \emph{fresh} symbol, even when the same formula is skolemized several times, which can prevent the early closure of a branch.
As polarization tells us the polarity of the rewritten formula, we can \emph{preskolemize} it~\citep{hermant18polarized}, \ie{} skolemize positive occurrences of existential quantifiers (and negative occurrences of universal ones) once and for all when the rule is built.
The axiom of inclusion above thus yields the two rules
\[
  A \subseteq B \rewritespos \forall x.\; x \in A \Rightarrow x \in B
  \qquad\text{and}\qquad
  A \subseteq B \rewritesneg f(A, B) \in A \Rightarrow f(A, B) \in B.
\]

\subsection{Integration into the Proof Search}

Our main contribution is the integration of rewriting into a concurrent tableau proof search, and in particular its interactions with the agreement mechanism.
Rewriting a literal gives a choice between several rules, and between rewriting and keeping the original formula, so it is a backtracking point, of a different nature from the choice of a substitution (\cref{sec:agreement_mechanism}).
\goeland{} thus maintains a history of both kinds of backtracking points, and when a branch is open, it backtracks on the most recent one, whichever it is.
The rewriting itself remains enclosed in the rewrite system: it only interacts with the rest of the search through the closure test and the rewriting step above, and a rule rewriting into $\bot$ is always preferred. Finally, rewriting is only performed on formulas, not terms, and the equality predicate, which has its own reasoning mechanism, is excluded from the rewrite candidates.

\paragraph{Narrowing.} Rules are applied by pattern matching, which leaves the free variables of the tableau untouched. The use of \emph{narrowing}, \ie unification rather than pattern matching, increases the number of candidate rewriting, but it necessarily yields more constraints on the free variables of the proof search, and can be costly.
Besides, \DMT{} does not preserve cut-free completeness in general~\citep{dowek2015deduction,burel2010regaining}, and completeness is not necessarily desirable when it comes to practical performance~\citep{burel2020DMT}.

\subsection{Completeness}

Completeness of tableaux proof-search procedures is known not to hold in the general case in \DMT{}. Indeed, as a tableau proof, or at least the proofs built by procedures, corresponds to a cut-free sequent calculus proof, showing that a given procedure is complete amounts to show a cut-admissibility result. There are counterexamples for both proof normalization \citep{dowek2003proofnormalization} and cut admissibility, the latter property being even undecidable \citep{burel2010regaining}.

However, completeness as it is stated in \cref{thm:completeness} is a weaker statement
than the ones discussed in the paragraph above. Indeed, our theorem refers to completeness
\emph{with respect to provability}, not with respect to universal validity. Of course,
\cref{thm:completeness} is equivalent to a pristine completeness theorem, as soon as the
tableau calculus rules themselves form a complete set of rules, in the original sense. But
the absence of full completeness does not preclude relative completeness to ensure that,
if a tableau proof exists (for a sufficiently restricted tableau calculus), a given
procedure will be able to find it.

Therefore, we can still hope to extend \cref{thm:completeness} to \DMT{} under very
general conditions on the rewrite system, unlike the tight restrictions that can be found
in the works
of~\citet{dowek2003proofnormalization,burel2010regaining,bonichon2006tamed}. We conjecture
that it is indeed the case for all the confluent and terminating rewrite
systems. Confluence seems necessary for being able to eventually reach the reference proof
state and to avoid confusion: modulo a given theory, two equivalent propositions must be
either atomic or have the same main connective. Termination is useful to ensure a form of
progress, in particular to reach in a finite number of step a compound formula.


\section{Handling Typed Problems with Rank-1 Polymorphism}
\label{sec:polymorphism}

\begin{figure}
  \centering
  \fbox{%
    \begin{minipage}{\dimexpr\linewidth-2\fboxsep-2\fboxrule\relax}
      \vspace{-.3cm}
  \begin{align*}
    \sigma \quad &::= \quad A \mid \alpha \mid o \mid T(\sigma_1, \ldots, \sigma_n) & \alpha \in \mathcal{V}, A \in \mathcal{V}' \\
    \tau \quad &::= \quad \sigma \mid \tType \mid \prodT{\alpha_1, \ldots, \alpha_n}{\sigma_1 \times \ldots \times \sigma_k \to \sigma}
  \end{align*}
    \end{minipage}%
  }
  \caption{Syntax of TFF1 types}
  \label{fig:syntax-tf1}
\end{figure}

\begin{figure}
  \centering
  \fbox{%
    \begin{minipage}{\dimexpr\linewidth-2\fboxsep-2\fboxrule\relax}
      \centering
      \resizebox{\linewidth}{!}{%
        $\begin{aligned}
    t \quad &::= \quad x \mid X \mid f(\sigma_1, \cdots, \sigma_k ; t_1, \cdots, t_n) & x \in \mathcal{X}, X \in \mathcal{X'}\\
    P, Q \quad &::= \quad P(\sigma_1, \cdots, \sigma_k ; t_1, \cdots, t_n) \mid \neg P \mid P \star Q \mid \beta (x : \sigma).\ P \mid \forall (\alpha : \tType).\ P & \star \in \setof{\lor, \land, \Rightarrow, \Leftrightarrow}, \beta \in \setof{\forall, \exists}
        \end{aligned}$%
      }
    \end{minipage}%
  }
  \caption{TFF1 syntax of formulas and terms}
  \label{fig:updated-syntax-forms-and-terms}
\end{figure}

In real-world applications, like hardware verification or proof obligations generated in an
interactive environment, giving a type to the terms appearing in a formula becomes
crucial: typing information can be used to detect decidable subsets of the language on
which specific solvers can be launched in background. Prime examples of these cases are
the theory of arrays or Peano's arithmetic. Of course, it is possible to encode this information as first-order data, \eg{} by translating $\forall (x : \mathbb{N}).\ F$ to
$\forall x.\ \mathsf{nat}(x) \Rightarrow F$; but doing so would pollute both the proof-search space as well
as the semantic reasoning. Indeed, it would be possible to have a variable without its
typing information in a branch, thus making it impossible to call a specific background
reasoner for formulas in which this variable appears.

In \cref{sec:syntax-typ-rules}, we present an extension of the first-order language to
rank-1 polymorphism introduced by \cite{blanchette2013tff1} which permits to express usual
datatypes such as polymorphic lists or maps generic w.r.t. their key and value types. Then, in
\cref{sec:typed-fv-tableaux}, we describe the integration of rank-1 polymorphism to the
tableau calculus, and prove that the typed tableau calculus we introduce is sound and
complete. From this, we deduce soundness and completeness of an extension of the
proof-search procedure of \cref{subsec:goeland} to rank-1 polymorphism in
\cref{sec:extended-procedure-complete}.

\subsection{Syntax and Typing Rules}
\label{sec:syntax-typ-rules}

\paragraph{Syntax.} As can be seen in \cref{fig:syntax-tf1}, the syntax
of TPTP TFF rank-1 polymorphic types is divided into two different layers. This
stratification is necessary to allow only first-order types in the syntax, \ie it is a
system where functional types cannot take a function type as parameter. The first layer,
denoted $\sigma$, defines the set of \emph{atomic types} whereas the second, denoted $\tau$, introduces
\emph{type schemes}.

The former features type variables ($\alpha$), defined types such as the type of formulas
($o$) and and $n$-ary constructors $T(\sigma_1, \ldots, \sigma_n)$. For instance, \texttt{list} is an
atomic type that takes one argument, \eg \texttt{list(\$nat)} is an instance of the
\texttt{list} constructor. Note that, in our presentation, TPTP defined types (\eg
\texttt{\$i} the type of individuals or \texttt{\$nat} the type of natural numbers) are
considered 0-ary constructors.

On the other hand, the layer of type schemes is composed $\Pi$-types, the type of
polymorphic functions and predicates; and $\tType$ the type of types. Polymorphism is always prenex, and the arguments of
a function or a predicate can only be atomic types, \ie the typing system only allows
first-order formulas. For instance, the type
$\prodT{\alpha}{\mathtt{list}(\alpha) \to \mathtt{maybe}(\alpha)}$ (where \texttt{maybe} is the type of the
exceptional monad) of the \texttt{head} function of a list can be defined in TFF.

Moreover, the syntax of formulas and terms is updated to make polymorphism \emph{explicit}
by parameterizing functions and predicates by atomic types, as shown in
\cref{fig:updated-syntax-forms-and-terms}. This makes it possible to specify the
instantiation of the type variables in this specific instance. For example,
$\mathtt{nil} : \prodT{\alpha}{\mathtt{list}(\alpha)}$ has to be called with a real instantiation,
\eg{} only something like $\mathtt{nil}(\mathtt{\$nat})$ will appear in the TPTP
syntax. Quantified variables also get their types, but note that type variables (\ie
variables of type $\tType$) can only appear under a prenex $\forall$ quantifier.

In the rest of the document, we may use $f(\tau_1, \cdots, \tau_k; t_1, \cdots, t_n)$ instead of
$f(\sigma_1, \cdots, \sigma_k; t_1, \cdots, t_n)$, as no confusion arises from the syntax.

\begin{figure}
  \centering
  \fbox{%
    \begin{minipage}{\dimexpr\linewidth-2\fboxsep-2\fboxrule\relax}
  \begin{mathpar}
    \galinferrule[Env]{%
      x: \tau \in \Sigma \cup \Gamma \\
      \wfterm{\Sigma}{\Gamma}{\tau}{\tType}
    }{%
      \wfterm{\Sigma}{\Gamma}{x}{\tau}
    }
    \label{rule:env}

    \galinferrule[Type]{%
      \tau: \tType \in \Sigma \cup \Gamma
    }{%
      \wfterm{\Sigma}{\Gamma}{\tau}{\tType}
    }
    \label{rule:type}

    \galinferrule[Constr]{%
      (T : \tType \times \tType \times \ldots \times \tType \to \tType) \in \Sigma \\
      (\wfterm{\Sigma}{\Gamma}{\tau_i}{\tType})_{1 \leq i \leq n}
    }{%
      \wfterm{\Sigma}{\Gamma}{T(\tau_1, \ldots, \tau_n)}{\tType}
    }
    \label{rule:constr}

    \galinferrule[Prod]{%
      \wfterm{\Sigma}{\Gamma}{\tau_1}{\tType} \\
      \wfterm{\Sigma}{\Gamma}{\tau_2}{\tType}
    }{%
      \wfterm{\Sigma}{\Gamma}{\tau_1 \times \tau_2}{\tType}
    }
    \label{rule:prod}

    \galinferrule[Map]{%
      \wfterm{\Sigma}{\Gamma}{\tau_1}{\tType} \\
      \wfterm{\Sigma}{\Gamma}{\tau_2}{\tType}
    }{%
      \wfterm{\Sigma}{\Gamma}{\tau_1 \to \tau_2}{\tType}
    }
    \label{rule:map}

    \galinferrule[Pi]{%
      \wfterm{\Sigma}{\Gamma, \alpha_1 : \tType, \ldots, \alpha_n : \tType}{\tau}{\tType}
    }{%
      \wfterm{\Sigma}{\Gamma}{\prodT{\alpha_1, \ldots, \alpha_n}{\tau}}{\tType}
    }
    \label{rule:pi}

    \galinferrule[Func]{%
      (f : \prodT{\alpha_1, \ldots, \alpha_k}{\tau_1 \times \ldots \times \tau_n \to \tau}) \in \Sigma \\
      (\wfterm{\Sigma}{\Gamma}{\tau'_i}{\tType})_{1 \leq i \leq k} \\
      (\wfterm{\Sigma}{\Gamma}{t_i}{\rho(\tau_i)})_{1 \leq i \leq n} \\
      \wfterm{\Sigma}{\Gamma}{\rho(\tau)}{\tType} \\
      \rho = [\alpha_i \mapsto \tau_i']_{1 \leq i \leq k}
    }{
      \wfterm{\Sigma}{\Gamma}{f(\tau'_1, \ldots, \tau'_k ; t_1, \ldots, t_n)}{\rho(\tau)}
    }
    \label{rule:func}

    \galinferrule[Top]{ }{%
      \wfterm{\Sigma}{\Gamma}{\top}{o}
    }
    \label{rule:top}

    \galinferrule[Bot]{ }{%
      \wfterm{\Sigma}{\Gamma}{\bot}{o}
    }
    \label{rule:bot}

    \galinferrule[Pred]{%
      (P : \prodT{\alpha_1, \ldots, \alpha_k}{\tau_1 \times \ldots \times \tau_n \to o}) \in \Sigma \\
      (\wfterm{\Sigma}{\Gamma}{\tau'_i}{\tType})_{1 \leq i \leq k} \\
      (\wfterm{\Sigma}{\Gamma}{t_i}{\rho(\tau_i)})_{1 \leq i \leq n} \\
      \rho = [\alpha_i \mapsto \tau_i']_{1 \leq i \leq k}
    }{
      \wfterm{\Sigma}{\Gamma}{P(\tau'_1, \ldots, \tau'_k ; t_1, \ldots, t_n)}{o}
    }
    \label{rule:pred}

    \galinferrule[Neg]{%
      \wfterm{\Sigma}{\Gamma}{P}{o}
    }{%
      \wfterm{\Sigma}{\Gamma}{\neg P}{o}
    }
    \label{rule:neg}

    \galinferrule[Bin]{%
      \wfterm{\Sigma}{\Gamma}{P}{o} \\
      \wfterm{\Sigma}{\Gamma}{Q}{o} \\
      \star \in \setof{\lor, \land, \Rightarrow, \Leftrightarrow}
    }{%
      \wfterm{\Sigma}{\Gamma}{P \star Q}{o}
    }
    \label{rule:bin}

    \galinferrule[Quant]{%
      \wfterm{\Sigma}{\Gamma, x : \tau}{P}{o} \\
      x~\text{fresh in}~\Gamma \cup \Sigma \\
      \beta \in \setof{\forall, \exists}
    }{%
      \wfterm{\Sigma}{\Gamma}{\beta (x : \tau).\ P}{o}
    }
    \label{rule:quant}
  \end{mathpar}
    \end{minipage}%
  }
  \caption{Typing rules}
  \label{fig:typing-rules}
\end{figure}

\paragraph{Type system.} In order to be able to reason on typed terms, we define a
judgment $\wfterm{\Sigma}{\Gamma}{t}{\tau}$ stating that, under global environment
$\Sigma$ and local context $\Gamma$, the object $t$ (which can be either a formula, a term or a
type) is of type $\tau$. This judgment of well-typed objects can be found in
\cref{fig:typing-rules}. The global environment features all the declared atomic and functional
types, while the local context records the type variables
appearing under $\Pi$-types. Note that these rules are an \emph{economic}~\citep[\S
9.2]{DBLP:phd/hal/Winterhalter20} version of the ones given by~\citet{bury2015typeDMT} in
their seminal paper on the integration of types in the tableau calculus.

The rule \nameref{rule:env} ensures that a variable or a constant is well typed as long as
it is in the local or global environment and its type is well formed. In turn, an atomic
type is well formed when it is in the environment as witnessed by the rules
\nameref{rule:type} and \nameref{rule:constr}, where in the latter case we also need to
ensure that all the types parameterizing a type constructor are also well-formed
types. The rules \nameref{rule:prod}, \nameref{rule:map} and \nameref{rule:pi} simply
check that the underlying types are well formed, under a context extended with the
quantified variables for the \nameref{rule:pi} rule. The \nameref{rule:func} and
\nameref{rule:pred} rules take a real instance of their type scheme, check that every
given type is well formed, and proceed to check whether every argument is well typed \wrt
the given instantiation. Finally, the rules \nameref{rule:neg}, \nameref{rule:bin} and
\nameref{rule:quant} verify that their underlying formula is a proposition, enriching the
local context with the quantified variable in the latter case.


\begin{figure}
  \centering
  \fbox{%
    \begin{minipage}{\dimexpr\linewidth-2\fboxsep-2\fboxrule\relax}
  \begin{mathpar}
    \inferrule*[right=$\odot_{\rho}$]{P, \neg Q}{P\rho = Q\rho \\ \wfsubst{\Gamma}{\rho}{\Delta} \\\\ \Gamma, \Delta~\text{are the free variables of the branch after} \\\\ \text{(resp. before) substituting with $\rho$.}}

    \inferrule*[right=$\gamma_{\forall_{\tau}}$]{\forall (x : \tau).\ P}{P[x \mapsto X_\tau]}

    \inferrule*[right=$\delta_{\neg\forall_{\tType}}$]{\neg\forall (\alpha : \tType).\ P}{\neg P[\alpha \mapsto sko(A_{1}, \ldots, A_{n})]}

    \inferrule*[right=$\delta_{\neg\forall_{\tau}}$]{\neg\forall (x : \sigma).\ P}{\neg P[x \mapsto sko(A_1, \ldots, A_k;X^{\sigma_1}_{1}, \ldots,
      X^{\sigma_n}_{n})]}
  \end{mathpar}
    \end{minipage}%
  }
  \caption{Updated tableaux rules for typed terms}
  \label{fig:updated-tableaux-rules-with-types}
\end{figure}

\subsection{Typed Free-Variable Tableaux Calculus}
\label{sec:typed-fv-tableaux}

With this new syntax, first-level types---the ones in $\sigma$---can now freely appear as
fully-fledged terms inside formulas. Therefore, the rules of the tableau calculus must be
updated to match this change. By analyzing the syntax, we remark that first-level types
can only appear in (i) a functional construction (\ie{} a function or a predicate) and
(ii) as a $\forall$-quantified type variables. Consequently, we only update (i) the
closure-with-substitution rule, (ii) the $\gamma_{\forall}$- and
$\delta_{\neg\forall}$-rule. In fact, by treating first-level types as first-order logic terms, the
latter rules do not need any special treatment, except for the fact that instantiating a
free variable now annotates it with its type, that Skolemizing a type yields an $n$-ary
constructor parameterized by free type variables (which is a straightforward adaptation of
term Skolemization to types); and that Skolemizing a term includes the free variables
found in the types $\sigma_i$ of the free variables $X_i$. The main change, however, comes from
the closure-with-substitution rule, that needs a new property: the substitution closing
the branch must preserve typing. Indeed, allowing non-type-preserving substitutions would
yield a trivially unsound calculus.

\begin{definition}[Valid Substitution]
  A substitution $\rho$ between $\Gamma$ and $\Delta$ is valid in a global environment
  $\Sigma$, denoted $\Gamma \vdash \rho : \Delta$ if
  $\wfterm{\Sigma}{\Gamma}{C\rho}{\tau\rho}$ whenever $\wfterm{\Sigma}{\Delta}{C}{\tau}$.
\end{definition}

Note that, in this definition, we have extended substitutions to types; which can be done
in a straightforward manner. With this notion of \emph{valid substitution}, the updated
rules can be stated, and are found in \cref{fig:updated-tableaux-rules-with-types}.


We now aim to show that the typed tableau calculus is sound and complete for rank-1
polymorphic formulas. Instead of proving these properties \emph{semantically}, we
introduce a \emph{monomorphization} function $\mono{\cdot}$ and an \emph{erasure} function
$\erasure{\cdot}[][]$ between rank-1 polymorphic formulas and first-order ones and prove the two
following properties:
\begin{enumerate}
\item\label{item:adequacy} If $\wfterm{\Sigma}{\cdot}{\tff{F}}{o}$, then
  \mono{\tff{F}}~\fol{$\models \bot$} implies \tff{F $\models \bot$} and \tff{F
    $\models \bot$} implies \erasure{\tff{F}}[][]~\fol{$\models \bot$}.\footnote{As per the recommendations
    of~\citet{DBLP:journals/corr/abs-2001-11334}, we will use \tff{this font} for rank-1
    polymorphic system and \fol{that font} for the first-order one.}
\item\label{item:logically-equivalent} For every rank-1 polymorphic formula $\tff{F}$, if
  $\wfterm{\Sigma}{\cdot}{\tff{F}}{o}$, then (i) $\mono{\tff{F}}$ has a closed tableau whenever
  $\tff{F}$ has a closed typed tableau, and (ii) $\tff{F}$ has a closed typed tableau if
  $\erasure{\tff{F}}[][]$ has a closed tableau.
\end{enumerate}

This asymmetry comes from the fact that soundness needs a stricter syntax than
completeness: it has to encode all the typing information to be able to build a
first-order model out of a rank-1 polymorphic one. Conversely, as the typing information
of erased rank-1 polymorphic formulas can be inferred from an
Hindley-Milner~\citep{DBLP:journals/tams/Hindley69,DBLP:journals/jcss/Milner78} algorithm,
it is easy to build a rank-1 polymorphic model out of a first-order one.

\paragraph{The Monomorphization Function.} In order to have a finite number of formulas in
a tableau proof, we require a valuation $\Theta$ mapping a bound variable to a set of
types. Moreover, we enlarge our language with a countably infinite number of predicates
$\isOfType{\sigma}$ for every type $\sigma$. Using these notions, we can build the monomorphization
function:
\begin{alignat*}{2}
  \mono{X} &\triangleq X &\qquad \mono{P(\vec{\sigma}; t_1, \cdots, t_n)}[\Theta][\theta] &\triangleq P_{\theta(\vec{\sigma})}(\mono{t_1}[][\theta], \cdots, \mono{t_n}[][\theta]) \\
  \mono{x} &\triangleq x & \mono{\neg P}[\Theta][\theta] &\triangleq \neg \mono{P}[\Theta][\theta] \\
  \mono{f(\vec{\sigma}; t_1, \cdots, t_n)}[][\theta] &\triangleq f_{\theta(\vec{\sigma})}(\mono{t_1}[][\theta], \cdots, \mono{t_n}[][\theta]) & \mono{P \star Q}[\Theta][\theta] &\triangleq \mono{P}[\Theta][\theta] \star \mono{Q}[\Theta][\theta] \quad \star \in \setof{\land, \lor, \Rightarrow, \Leftrightarrow} \\
              && \mono{\forall (x : \sigma).\ P}[\Theta][\theta] &\triangleq \forall x.\ \isOfType{\theta(\sigma)}(x) \Rightarrow \mono{P}[\Theta][\theta] \\
              \mono{\top} &\triangleq \top& \mono{\exists (x : \sigma).\ P}[\Theta][\theta] &\triangleq \exists x.\ \isOfType{\theta(\sigma)}(x) \wedge \mono{P}[\Theta][\theta] \\
              \mono{\bot} &\triangleq \bot& \mono{\forall (\alpha : \tType).\ P}[\Theta][\theta] &\triangleq \bigwedge_{\sigma \in \Theta[\alpha]}\mono{P}[\Theta][\theta[\alpha \mapsto \sigma]]
\end{alignat*}

\paragraph{The Erasure Function.} This function treats types as first-order data and
simply erases typing information. It takes a bound-variable valuation $\theta$ and a
free-variable one $\nu$ as parameters; $\theta$ is populated through erasure of a formula by
giving fresh bound variables, and $\nu$ gives a \emph{fresh} free variable at each call, in
the spirit of dynamic allocation. Moreover, we augment the language $\Sigma$ with each type
constructor, creating a new function symbol $T_f$ for each $T$ type constructor.

\begin{alignat*}{2}
  \erasure{X} &\triangleq X &\qquad \erasure{P(\vec{\sigma}; \vec{t})} &\triangleq P(\erasure{\vec{\sigma}}, \erasure{\vec{t}}) \\
  \erasure{x} &\triangleq x &\qquad \erasure{\neg P} &\triangleq \neg \erasure{P} \\
  \erasure{f(\vec{\sigma}; \vec{t})} &\triangleq f(\erasure{\vec{\sigma}}, \erasure{\vec{t}}) &\qquad \erasure{P \star Q} &\triangleq \erasure{P} \star \erasure{Q} \quad \star \in \setof{\land, \lor, \Rightarrow, \Leftrightarrow} \\
              &&\qquad \erasure{\beta (x : \sigma).\ P} &\triangleq \beta x.\ \erasure{P} \quad \beta \in \setof{\forall, \exists} \\
  \erasure{A}&\triangleq \nu(A)&\qquad \erasure{\forall (\alpha : \tType).\ P} &\triangleq \forall x.\ \erasure{P}[\theta[\alpha \mapsto x]] \\
  \erasure{\alpha}&\triangleq \theta(\alpha)&\qquad\erasure{\top}&\triangleq \top \\
  \erasure{T(\vec{\sigma})}&\triangleq T_f(\erasure{\vec{\sigma}}) &\qquad\erasure{\bot}&\triangleq \bot
\end{alignat*}

\paragraph{Soundness and Completeness.} We start by showing \cref{item:adequacy}:

\begin{restatable}[Adequacy]{theorem}{adequacy}\label{thm:adequacy}
  If $\tff{F}$ is a closed rank-1 polymorphic formula and
  $\wfterm{\Sigma}{\cdot}{\tff{F}}{o}$, then (i) \mono{\tff{F}}~\fol{$\models \bot$} implies \tff{F
    $\models \bot$} and (ii) \tff{F $\models \bot$} implies \erasure{\tff{F}}[][]~\fol{$\models \bot$}.
\end{restatable}
\begin{proof}
  By induction on \tff{F}; point (i) is shown by \emph{monomorphizing} the rank-1
  polymorphic interpretation, and point (ii) is proved by building the ``free'' rank-1
  polymorphic interpretation over a first-order one, for which every type interprets to
  (almost) the same domain. See \cref{sec:proof-of-adequacy} for the full details.
\end{proof}

Then, we get the desired properties by translating a typed tableau proof to a first-order
one, and conversely.
\begin{restatable}{lemma}{translationToMono}\label{thm:translation-to-mono}
  If $\wfterm{\Sigma}{\cdot}{\tff{F}}{o}$ and $\tff{F}$ has a closed typed tableau, then
  $\mono{\tff{F}}$ has a closed first-order tableau.
\end{restatable}
\begin{proof}
  In \cref{sec:additional-proofs-soundness}, we provide a \emph{translation algorithm}
  between a typed tableau for \tff{F} and (a slight extension of) its monomorphization
  $\mono{F}$. This small extension is needed to take care of the slight perturbations
  introduced by $\isOfType{\sigma}(x)$ in the monomorphization of quantified formulas; hence,
  we add the typing information of the free variables inside the context to directly close
  such branches. Otherwise, the translation is straightforward and yields a valid proof
  where each branch can be closed.
\end{proof}

\begin{corollary}[Soundness]\label{thm:soundness}
  If $\wfterm{\Sigma}{\cdot}{\tff{F}}{o}$ and $\tff{F}$ has a closed typed tableau, then
  \tff{F~$\models \bot$}.
\end{corollary}
\begin{proof}
  If $\tff{F}$ has a closed typed tableau, then by \cref{thm:translation-to-mono},
  $\mono{\tff{F}}$ has a closed first-order tableau. By soundness of first-order tableaux,
  it means that $\mono{\tff{F}}$~\fol{$\models \bot$} and, by \nameref{thm:adequacy},
  \tff{F~$\models \bot$}.
\end{proof}

\begin{restatable}{lemma}{translationToTyped}\label{lem:translation-to-typed}
  If $\wfterm{\Sigma}{\cdot}{\tff{F}}{o}$ and $\erasure{\tff{F}}[][]$ has a closed
  tableau, then $\tff{F}$ also has a closed typed tableau.
\end{restatable}
\begin{proof}
  If $\erasure{\tff{F}}[][]$ has a closed tableau, as tableaux rules preserve typing and
  substitutions found by the unification algorithm are valid, it is easy to annotate a
  first-order closed tableau proof into a typed tableau proof. See
  \cref{sec:additional-proofs-completeness} for the full details.
\end{proof}

\begin{corollary}[Completeness]\label{cor:typed_completeness}
  If $\wfterm{\Sigma}{\cdot}{\tff{F}}{o}$ and \tff{F~$\models \bot$}, then$\tff{F}$ has a closed typed
  tableau.
\end{corollary}
\begin{proof}
  If \tff{F~$\models \bot$}, then by \nameref{thm:adequacy},
  $\erasure{\tff{F}}[][]$~\fol{$\models \bot$}. By completeness of first-order tableaux, it means
  that $\erasure{\tff{F}}[][]$ has a closed tableau; and by
  \cref{lem:translation-to-typed}, we can translate this back to a closed typed tableau.
\end{proof}

\subsection{A Sound and Complete Typed Proof-Search Procedure}
\label{sec:extended-procedure-complete}

Extending the proof-search procedure to typed problems can be done by implementing a
\emph{typed} proof-search. We first check that the formula is well-typed. If so, we
implement the rules of the typed tableau calculus. The rule-application order
$\alpha \prec \delta \prec \beta \prec \gamma$ and prenex polymorphism ensures that types get Skolemized first---yielding a
simple type constant without parameters. $\gamma$-rules are treated as they would be in
first-order logic: with a reintroduction limit. Free type variables get unified in the
closure-by-substitution rule. Because we use the same processes as the first-order
procedure, we retain its key properties: soundness and completeness.

\begin{theorem}[Soundness of the Typed Proof Search]
  If the typed proof search terminates successfully for a formula \tff{F}, then \tff{F}
  has a closed typed tableau.
\end{theorem}
\begin{proof}
  If the typed proof search terminates successfully, as it implements the rules of the
  typed tableau calculus, the proof search process returns a closed typed tableau.
\end{proof}

\begin{theorem}[Completeness of the Typed Proof Search]
  If there is a typed tableau proof for a formula \tff{F} under the global environment
  $\Sigma$, then the typed proof search terminates successfully.
\end{theorem}
\begin{proof}
  If there is a typed tableau proof for \tff{F}, it means that \tff{F} is well-typed by
  soundness of the typed tableau calculus (\cref{thm:soundness}). Hence, the type-checking
  that is done by the typed proof-search procedure will succeed. Moreover, the typed
  proof-search procedure does not change the mechanism of agreement layers. Crucially,
  reintroduction of typed variables in $\gamma$-rules are bound by the same limit as
  reintroduction of terms $\gamma$-rules, which means that completeness of the typed proof
  search procedure is a direct consequence of \cref{thm:completeness}.
\end{proof}


\section{Certifying Tableau Proofs with Different Skolemization Strategies}
\label{sec:certif}

Contrarily to techniques like clausal tableaux~\citep{letz1994controlled,dagostino1999handbook} or resolution~\citep{robinson1965resolution}, the calculus presented in this paper
does not allow for syntactic manipulation of the input formula. Consequently, syntactic
optimizations can only appear in proof steps that do not verify the subformula property,
\ie $\gamma$- or $\delta$-rules. Optimizing the latter w.r.t. the former has been widely studied,
and has yielded multiple Skolemization strategies.

\alwaysRootAtTop
\begin{figure}
    \framebox[\textwidth]{\begin{subfigure}[b]{.45\textwidth}
        \begin{prooftree}
            \AXCm{\odot}
            \RLm{\odot}
            \UICm{\hlm{D(f(X))}, \neg\forall y \; D(y)}
            \RLm{\alpha_{\neg\Rightarrow}}
            \UICm{\neg(D(f(X)) \Rightarrow \forall y \; D(y))}
            \RLm{\gamma_{\neg\exists}}
            \UICm{\hlm{\neg D(f(X))}}
            \RLm{\delta_{\neg\forall}}
            \UICm{D(X), \neg (\forall y \; D(y))}
            \RLm{\alpha_{\neg\Rightarrow}}
            \UICm{\neg(D(X) \Rightarrow \forall y \; D(y))}
            \RLm{\gamma_{\neg\exists}}
            \UICm{\neg (\exists x .\; D(x) \Rightarrow \forall y \; D(y))}
        \end{prooftree}
        \caption{Outer Skolemization tableau}\label{fig:drinker_tableau_outer}
    \end{subfigure}\hfill
    \begin{subfigure}[b]{.45\textwidth}
        \begin{prooftree}
            \AXCm{\setof{X \mapsto c}}
            \RLm{\odot_\sigma}
            \UICm{\hlm{\neg D(c)}}
            \RLm{\delta^+_{\neg\forall}}
            \UICm{\hlm{D(X)}, \neg (\forall y \; D(y))}
            \RLm{\alpha_{\neg\Rightarrow}}
            \UICm{\neg(D(X) \Rightarrow \forall y \; D(y))}
            \RLm{\gamma_{\neg\exists}}
            \UICm{\neg (\exists x .\; D(x) \Rightarrow \forall y \; D(y))}
        \end{prooftree}
        \caption{Inner Skolemization tableau}\label{fig:drinker_tableau_inner}
    \end{subfigure}
    }
    \caption{Proof of the drinker paradox in outer and inner Skolemization}\label{fig:drinker_tableau}
\end{figure}

\begin{description}
\item[$\delta$-Rule.] The original $\delta$-rule proposed by \citet[\S 7.4]{DBLP:books/daglib/0082098}---that we
  call \emph{outer Skolemization} and have used throughout the paper---generates a new
  function symbol and parameterizes it by all the free variables appearing in the
  branch. Crucially, free-variable tableaux with outer Skolemization are \emph{equivalent}
  to ground tableaux, \ie there is a one-to-one rule mapping between valid proofs in the
  two versions; hence providing the baseline unoptimized calculus.

\item[$\delta^+$-Rule.] After noticing that the set of free variables taken as parameters to
  the new Skolem symbol contained unnecessary information, \cite{hahnle1994delta+}
  proposed a new version of the rule that only takes the free variables appearing
  \emph{inside} the formula being Skolemized as arguments to the Skolem symbol. They show
  that using the $\delta^+$-rule instead of the original $\delta$-rule can shorten---w.r.t. the number
  of branches---tableau proofs exponentially, while it cannot make one longer.

\item[${\delta^{+}}^+$-Rule.] A further optimization, due to \cite{beckert1993delta++}
  permits the re-use of a Skolem symbol for every formula up to variable renaming
  (including free variables). The authors show \cite[\S 4]{beckert1993delta++} that,
  similarly to the gap between the $\delta$- and $\delta^+$-rule, this new rule (denoted
  ${\delta^+}^+$) may reduce tableau proofs by an exponential number of branches, and cannot
  make them increase.

\item[$\delta^{*}$-Rule.] Afterwards, \cite{baaz1995delta*} observed that the set of
  free variables in a formula that are \emph{relevant} to a particular free variable $x$,
  \ie that affect the valuation of $x$, are only the ones appearing in the subformulas
  where $x$ also occurs. They prove that skolemizing by using relevant free variables and
  quotiented Skolem symbols induces a \emph{non-elementary} speedup between the
  $\delta^{*}$- and ${\delta^{+}}^+$-rule, i.e., that there is a family of formulas
  $(F_n)_{n \in \mathbb{N}}$ such that $\delta^{*}$-tableaux for $F_n$ have at most $e(n)$ branches (for
  some elementary function $e$) and ${\delta^{+}}^+$-tableaux have at least $O(r(n))$ branches,
  with $r(0) = 2$ and $r(n + 1) = 2^{r(n)}$.

\item[${\delta^*}^*$-Rule.] Subsequently, another non-elementary speedup from
  $\delta^{*}$-rules was introduced by \cite{cantone98delta**}, who use a more aggressive
  quotienting of Skolem symbols. This Skolemization assigns the same Skolem symbol to
  formulas that have the same relevant formulas w.r.t. a set of variables, ignoring
  irrelevant formulas.

\item[$\delta^\epsilon$-Rule.] Alternatively, \cite{giese1999deltaepsilon} have explored implementing
  Skolemization as Hilbert's $\epsilon$-Terms. They demonstrate in their initial investigation
  that the $\delta^{\epsilon}$-rule yield tableaux that are exponentially shorter than
  ${\delta^{+}}^+$ rules. They also claim that it can be strengthened to be strictly stronger
  than the $\delta^{*}$-rule, but do not show it in the paper.
\end{description}

To illustrate the differences on a simple example, we give the $\delta$- and
$\delta^+$-tableaux for the drinker's paradox in \cref{fig:drinker_tableau}; which already
induces a speedup on such a small example. But, although these optimized rules are crucial
to shrink proof-search space, they make it harder to trust the proof-tree output by the
procedure. Indeed, it is easy to compromise soundness of the system by forgetting some
constraints during Skolemization, which is difficult to notice---even more so for the most
optimized strategies. There are two ways to counteract that: the first one is via
\emph{translation} between proof systems and is presented in \cref{sec:shallow-embedding},
and the second is by a \emph{deep embedding} of tableaux with different $\delta$-rules into a
stronger logical system; addressed in \cref{sec:deep-embedding}.

\subsection{Shallow Embedding of Tableaux Proofs}
\label{sec:shallow-embedding}

As previously mentioned, there is a one-to-one mapping between $\delta$-tableaux and ground
tableaux; equivalently, it means that $\delta$-tableaux can be translated to the
Gentzen-Schütte calculus (\gs) of \cite{troelstra2000basic} and vice-versa. As a sequent
calculus, \gs{} can then be easily embedded into the logical system of known proof
assistants, \eg \textsf{Rocq}~\citep{rocq}, \textsf{Isabelle}~\citep{nipkow2002isabelle} or \textsf{LambdaPi}~\citep{hondet2020rewriting}, making it possible
to discharge proof-checking to the trusted algorithm implemented by these tools. However,
even though the translation of $\delta^+$-tableaux to $\delta$-tableaux has been studied
extensively---at first in a clausal setting by~\cite{bibel82atp}, then in the paper
introducing the $\delta^+$-rule \citep[\S 5]{hahnle1994delta+}, and more recently by
\citet{hermant2013syntactic} in the hope of introducing a more easily extensible proof---the
other Skolemization strategies did not get much scrutiny besides their initial
\textit{semantic} justification.

\begin{figure}
    \framebox[\textwidth]{
        \parbox{\textwidth}{
            \vspace*{-7px}
            \centering
            \begin{prooftree}
                \rootAtTop
                \AXCm{\setof{X \mapsto c}}
                \RLm{\odot}
                \UICm{P(c)}
                \RLm{\delta_\exists}
                \UICm{\exists z.\  P(z), \neg P(X)}
                \RLm{\alpha_\land}
                \UICm{(\exists z.\  P(z)) \land \neg P(X)}

                \AXCm{\setof{Y \mapsto f(X)}}
                \RLm{\odot}
                \UICm{Q(X, f(X))}
                \RLm{\delta_\exists}
                \UICm{\exists z.\  Q(X, z), \neg Q(X, Y)}
                \RLm{\alpha_\land}
                \UICm{(\exists z.\  Q(X, z)) \land \neg Q(X, Y)}

                \RLm{\beta_\lor}
                \BICm{((\exists z.\  P(z)) \land \neg P(X)) \lor ((\exists z.\ Q(X, z)) \land \neg Q(X, Y))}
                \RLm{\gamma_\forall \times 2}
                \UICm{\forall x, y.\ ((\exists z.\  P(z)) \land \neg P(x)) \lor ((\exists z.\ Q(x, z)) \land \neg Q(x, y))}
            \end{prooftree}
        }
    }
    \caption{Inter-branch dependency of Skolem symbols.}
    \label{fig:inter-branch-dep}
\end{figure}

\begin{figure}
    \framebox[\textwidth]{
        \parbox{\textwidth}{
            \vspace*{-7px}
            \centering
            \begin{prooftree}
                \rootAtBottom
                \AXC{}
                \noLine
                \UICm{\neg (\exists x .\; D(x) \Rightarrow \forall y \; D(y)), \neg(D(c) \Rightarrow \forall y \; D(y)), D(c), \neg(\forall y \; D(y)) \vdash}
                \RLm{\neg_\Rightarrow}
                \UICm{\neg (\exists x .\; D(x) \Rightarrow \forall y \; D(y)), \hlm{\neg(D(c) \Rightarrow \forall y \; D(y))} \vdash}
                \RLm{\neg_\exists}
                \UICm{\hlm{\neg (\exists x .\; D(x) \Rightarrow \forall y \; D(y))} \vdash}
            \end{prooftree}
            \subcaption{First steps of the proof.}
            \label{fig:translationFirstSteps}

            \begin{prooftree}
                \rootAtBottom
                \AXC{}
                \noLine
                \UICm{\neg (\exists x .\; D(x) \Rightarrow \forall y \; D(y)), \neg(\forall y \; D(y)) \vdash}
                \RL{w}
                \UICm{\neg (\exists x .\; D(x) \Rightarrow \forall y \; D(y)), \hlm{D(c)}, \neg(\forall y \; D(y)) \vdash}
                \RL{w}
                \UICm{\neg (\exists x .\; D(x) \Rightarrow \forall y \; D(y)), \hlm{\neg(D(c) \Rightarrow \forall y \; D(y))}, D(c), \neg(\forall y \; D(y)) \vdash}
                \RLm{\color{gray}\neg_\Rightarrow}
                \UICm{\color{gray}\neg (\exists x .\; D(x) \Rightarrow \forall y \; D(y)), \neg(D(c) \Rightarrow \forall y \; D(y)) \vdash}
                \RLm{\color{gray}\neg_\exists}
                \UICm{\color{gray}\neg (\exists x .\; D(x) \Rightarrow \forall y \; D(y)) \vdash}
            \end{prooftree}
            \subcaption{Cleaning the offending formulas.}
            \label{fig:translationCleaning}

            \begin{prooftree}
                \rootAtBottom
                \AXC{}
                \RL{ax}
                \UICm{\neg (\exists x .\; D(x) \Rightarrow \forall y \; D(y)), \neg(D(c) \Rightarrow \forall y \; D(y)), \hlm{D(c)}, \neg(\forall y \; D(y)), \hlm{\neg D(c)} \vdash}
                \RLm{\neg_\Rightarrow}
                \UICm{\neg (\exists x .\; D(x) \Rightarrow \forall y \; D(y)), \hlm{\neg(D(c) \Rightarrow \forall y \; D(y))}, \neg(\forall y \; D(y)), \neg D(c) \vdash}
                \RLm{\neg_\exists}
                \UICm{\hlm{\neg (\exists x .\; D(x) \Rightarrow \forall y \; D(y))}, \neg(\forall y \; D(y)), \neg D(c) \vdash}
                \RLm{\neg_\forall}
                \UICm{\neg (\exists x .\; D(x) \Rightarrow \forall y \; D(y)), \hlm{\neg(\forall y \; D(y))} \vdash}
                \RL{{\color{gray}w}}
                \UICm{\color{gray}\neg (\exists x .\; D(x) \Rightarrow \forall y \; D(y)), D(c), \neg(\forall y \; D(y)) \vdash}
                \RL{{\color{gray}w}}
                \UICm{\color{gray}\neg (\exists x .\; D(x) \Rightarrow \forall y \; D(y)), \neg(D(c) \Rightarrow \forall y \; D(y)), D(c), \neg(\forall y \; D(y)) \vdash}
                \RLm{\color{gray}\neg_\Rightarrow}
                \UICm{\color{gray}\neg (\exists x .\; D(x) \Rightarrow \forall y \; D(y)), \neg(D(c) \Rightarrow \forall y \; D(y)) \vdash}
                \RLm{\color{gray}\neg_\exists}
                \UICm{\color{gray}\neg (\exists x .\; D(x) \Rightarrow \forall y \; D(y)) \vdash}
            \end{prooftree}
            \subcaption{Skolemization, applying back $\mathcal{R}$'s rules and finalization.}
            \label{fig:translationFinalization}
        }
    }
    \caption{Sound translation into \gs{} of the drinker paradox in inner Skolemization.}
    \label{fig:drinker_gs3}
\end{figure}

Consequently, we have developed~\citep{LPAR2024:Generic_Deskolemization_Strategy} an
extensible strategy to \emph{deskolemize} $\delta$-optimized tableaux into \gs{} proofs;
thereby providing a syntactic justification for Skolemization rules satisfying a syntactic
criterion. This strategy is inspired from both \citet{bibel82atp} and
\citet{hahnle1994delta+}, which introduce a binary relation between $\delta$-formulas named
\emph{critical occurrence} or \emph{relevant formula} corresponding to the order in which
$\delta$-rules must be applied to yield a valid ground tableau. However, instead of computing
this order---which can be very hard, due to inter-branch dependencies (\eg{}
\cref{fig:inter-branch-dep} which is a simple example of such a phenomenon)---we avoid this
problem by ignoring it: we translate rules \emph{locally}, and, before applying a
$\delta$-rule, we simply remove offending formulas, \ie{} the ones in which the Skolem symbol
generated by the $\delta$-rule appears. The deskolemization steps to generate a \gs{} proof
from a tableau can be summarized as follows:

\begin{enumerate}
\item\label{step:1} If the rule applied is not a $\delta$-rule, then apply the corresponding \gs{} rule (\cref{fig:translationFirstSteps}).
\item\label{step:2} Otherwise, let $D$ be the $\delta$-rule that should be applied. If a
  $\delta$-rule has already been applied on $D$, then skip this rule and go back to
  Step~\ref{step:1}.  Otherwise, let $\delta_D$ be the Skolem term generated by applying the
  $\delta$-rule on $D$. If a previous Skolemization step on $D'$ already introduced
  $\delta_D$ and $D \neq D'$, then generate a new Skolem symbol
  $\delta_D := \mathrm{fresh}()$. Then, weaken the \gs{} tree of all the formulas in which
  $\delta_D$ appears, but record the rules that were used to derive these formulas in their
  application order in $\mathcal{R}$ (\cref{fig:translationCleaning}).
\item Proceed with applying the $\delta$-rule on $D$ (\cref{fig:translationFinalization}).
\item\label{step:4} Apply back the rules in $\mathcal{R}$ if they are from the same branch as
  the original $\delta$-rule (\cref{fig:translationFinalization}). \hfill ($\star$)
\item If a leaf has not been reached, go back to Step~\ref{step:1}.
\end{enumerate}
This immediately gives the following result:
\begin{lemma}[Validity of the Translated \gs{} Tree]\label{lem:validity}
  Every rule applied by the translation strategy is a valid \gs{} rule.
\end{lemma}
\begin{proof}
  This is trivially the case for non $\delta$-rules. For $\delta$-rules, a Skolemization step in
  \gs{} can only be applied with a fresh Skolem symbol. As all the rules containing the
  Skolem symbol $\delta_{D}$ introduced by the $\delta$-rules are weakened, it makes $\delta_D$ fresh.
\end{proof}

Moreover, if the strategy terminates, it yields a valid \gs{} proof:
\begin{lemma}[Soundness]
  If the strategy terminates on a tableau $T$ and $\pi$ is the translation of $T$ by the
  strategy, then $\pi$ is a valid \gs{} proof.
\end{lemma}
\begin{proof}
  As all the expansion and weakening rules are valid by \cref{lem:validity}, it suffices
  to check whether the leaves of the proof-tree are also valid axioms. As the leaf of a
  branch in $\pi$ contains at least all the formulas of its corresponding leaf in $T$, the
  contradiction in the leaf of $T$ is also present in the leaf of $\pi$.
\end{proof}

A formal account of those statements and proofs is given by
\citet{LPAR2024:Generic_Deskolemization_Strategy}, using a mapping between the \gs{} tree
being built by the translation and the original tableau proof together with an order on
this mapping, which is shown to be
terminating~\citep[Thm. 21]{LPAR2024:Generic_Deskolemization_Strategy}. The idea of the
termination is that the progress in the order comes from the fact that the number of
relevant (or critical) formulas increases once \emph{enough}\footnote{We leave this notion
  vague on purpose here.} rules have been replayed.

In Step~\ref{step:2}, the condition on $\delta_D$ that has been introduced by another formula
$D'$ is necessary to manage the quotienting of \eg{} the ${\delta^+}^+$- or
$\delta^{*}$-rules. For example, assume that two formulas $D, D'$ in a
${\delta^+}^+$-tableau introduce the same Skolem symbol. It means that $D$ and $D'$ are equal
up to (free) variable renaming. Consequently, either their free variables are instantiated
with the same terms and, in this case, we do not have to do anything as the right Skolem
symbol and the right descendants are already in the branch; or they are not, which make
$D\sigma \neq D'\sigma$ and requires instantiating a new Skolem symbol. But in the algorithm, checking
this precondition is easy---because we have the full Skolemized terms, we simply need to
compare them to know whether we need to generate a new one or not.

Moreover, note that Step~\ref{step:4} is marked by a star as the actual \emph{strategy}
leaves this step abstract, to be instantiated by a rule depending on the target
$\delta$-rule---this is where the syntactic criterion mentioned earlier comes into play. Here, we
have actually described the algorithm for $\delta^+$- and ${\delta^+}^+$-rules.

\begin{conjecture}
  This algorithm is also sufficient to deskolemize $\delta^{*}$-tableaux.
\end{conjecture}

However, this strategy is rooted in the practical side of automated theorem proving and
has a significant downside: elaborating \eg{} a $\delta^{*}$-tableau into a \gs{} proof-tree
has a non-elementary complexity, making it difficult to use in practice for
Skolemization-heavy problems. Investigating Skolemization from a more
(proof-/type-)theoretic point of view
\citep{DBLP:journals/corr/abs-2305-10016,DBLP:journals/corr/abs-2305-03322} could lead to
an improvement over our algorithm.

\subsection{Deep Embedding of Tableaux Proofs}
\label{sec:deep-embedding}

Using a proof translation from tableaux to \gs{}---shallowly embedded into a stronger
logical system---has the advantage of being compositional: (i) a tableau proof is
output by a proof-search procedure, (ii) the tableau gets translated into a \gs{} proof by
the deskolemization strategy; and (iii) the \gs{} proof is checked in the target
system. Then, it is easy to remove step (ii) for simple $\delta$- or ground tableaux, and add
it back for more optimized strategies.

However, the possibility of a non-elementary increase of the proof-size makes it less
practical than desired. Indeed, in such a case, even if the proof search terminates, the
output proof cannot be checked due to the absurd amount of time that would be required by
the translation step.

An alternative solution explored by \citet{DBLP:conf/itp/RosainC26} is to encode the
free-variable tableaux calculus directly as terms of a stronger logical system. In
\emph{op. cit.}, it is done in a dependent type theory via an inductive predicate
\hasTableau{\delta}{\Gamma}{\sigma}; which is read as ``there is a $\delta$-tableau proof with root
$\Gamma$ under the substitution $\sigma$''. Afterwards, if the calculus is properly defined, \ie{} if
it satisfies the soundness theorem:
\begin{theorem}[{{\citet[Thm. 9]{DBLP:conf/itp/RosainC26}}}]
  If \hasTableau{\delta}{\Gamma \triangleright \neg F}{\sigma} and $\Gamma \triangleright \neg F$ is closed; then $\Gamma \models F$.
\end{theorem}
Then, as long as the semantic interpretation is sensible,\footnote{By that, we mean that
  $\Gamma \models F$ should be a commonly known semantic of first-order logic. In \emph{op. cit.},
  Tarski's semantic is implemented, which satisfies our notion of ``sensible''
  interpretation.} checking a $\delta$-tableau proof simply becomes a matter of translating the
original proof into the internal language of the encoding, \ie{} into a witness of
\hasTableau{\delta}{\Gamma \triangleright \neg F}{\sigma}. As remarked in \emph{op. cit.}, this is a straightforward
endeavor as there is a one-to-one mapping between $\delta$-tableaux and \hasTableau{\delta}{-}{-}.

This method has two main advantages over the shallow embedding.
\begin{enumerate}[label=(\roman*)]
\item Each rule can be encoded directly as-is, removing the need of the step of
  translating into an intermediary system.
\item The proof-checking time is linear w.r.t. the size of the $\delta$-tableau proof; netting
  a significant increase in performance in Skolemization-heavy proofs~\citep[\S 4,
  Fig. 6]{DBLP:conf/itp/RosainC26}.
\end{enumerate}
However, it also has a significant drawback: each feature of a $\delta$-tableau calculus must
be implemented and thoroughly justified, which makes adding extensions like rank-1
polymorphism, deduction modulo theory or even equality reasoning difficult. Case in point,
the mechanization of \emph{op. cit.} includes only $\delta$- and $\delta^+$-rules, and no other
extension. Nevertheless, this solution strikes a good balance between usability and
proof-checking speed, and further investigation may show that extending the core calculus
is not as great a difficulty as one might think.



\section{\goeland: an Implementation of the Concurrent Proof-Search Procedure}
\label{sec:implementation}
This section describes \goeland{}~\citep{cailler2022goeland}, the automated theorem prover
that implements the concurrent proof-search procedure of \cref{sec:procedure}, along with
the typing mechanism of \cref{sec:polymorphism}, and its proof outputs detailed in
\cref{sec:shallow-embedding,sec:deep-embedding}. We start by describing how we leverage
lightweight threads to implement the proof-search procedure and the type-checking
algorithm; and afterwards, in \cref{sec:proof-extraction}, we explain the main challenges
we faced to extract a proof, and we give the different formats in which one can be
exported.  \goeland{} is available on GitHub at
\url{https://github.com/GoelandProver/Goeland}.

\subsection{Implementing the Free-Variable Tableau Calculus and its Extensions}
\label{sec:implem-main}

\goeland{} is written in the \go{} programming language. \go{} is notable for its support
of concurrency and parallelism, which is primarily facilitated through lightweight
execution threads known as \emph{goroutines}~\citep{tsoukalos2019go}. Goroutines are
executed according to a so-called hybrid threading (or $M\!\!:\!\!N$) model: $M$
goroutines are executed over $N$ effective threads and scheduling is managed by both the
\go{} runtime and the operating system. This threading model allows the execution of a
large number of goroutines with a reasonable consumption of system resources. Goroutines
use channels to exchange messages so that the implementation is close to the presentation 
in \cref{sec:procedure}. Other interesting \go{} features include fine memory
management via pointers and, notably, pattern-matching on types. However, as it lacks
algebraic datatypes (ADTs), pattern-matching is executed over all the possible concrete
structures available in the program.

Consequently, datatypes such as first-order terms or formulas are implemented as an
interface; and each specific term (\eg{} a bound variable, a function, \ldots{}) or formula
(\eg{} a predicate, an $n$-ary logical and, a universal quantifier, \ldots{}) is defined as a
structure that satisfies their interface. In turn, it makes it possible to use these
interfaces to emulate a standard pattern-matching on ADTs.

We now detail the key points of the procedure that leverages concurrency.

\paragraph{Proof Search Structure and Communication.} In \goeland{}, each proof-search
node corresponds to a \emph{goroutine}. The creation of a new node occurs under two
conditions: (i) when a twin is generated, typically resulting from the application of a
substitution or a rewriting rule, or (ii) when a $\beta$-rule is applied, leading to the
generation of two nodes. Nodes interact with each other solely through parent-child
communication, meaning that a node can exclusively send messages to its parent or its
children.

The messages exchanged between nodes encompass substitutions, lists of formulas, or
termination commands. When a node is terminated, it also
terminates any potential child nodes it may have spawned. Furthermore, due to the
concurrent nature of \goeland, multiple executions of the system may not necessarily yield
identical outputs. This is because substitutions are managed using a \emph{first received,
  first tried} approach. Consequently, when multiple potential substitutions are
available, the final proofs may diverge.

\paragraph{Unification.}

The performance of unification relies heavily on the chosen term indexing method and the
unification algorithm itself. Consequently, selecting the appropriate approach is a
pivotal decision in designing an automated theorem prover. Drawing from
\citet{nieuwenhuis2001indexing}, we opted to implement \emph{code trees} as described by
\citet{voronkov1995anatomyofvampire}, with extensions tailored to unification. Code trees
can be thought of as a compiled version of discrimination trees, with both structures
exclusively storing atoms.

Using a tree-like structure makes it possible to explore multiple unification paths in
parallel, each diverging path spawning a new goroutine. Once all the paths die, each one
returning a (possibly empty) list of unifiers, we collect all of those into a single
list and end the unification process.


\paragraph{Heuristic Mode.}

While completeness is an important characteristic of any theorem prover, it may slow down
the proof-search procedure. In \goeland, completeness is mostly ensured by the prohibition
of certain substitutions in cases where the agreement mechanism does not succeed on the
first attempt.  Empirically, disabling completeness enhances proof-search speed with only
a minor loss in problem-solving capability. This is primarily because, in most cases, the
first solution found by one of the branches suffices to solve the problem, and
completeness delays backtracking to higher nodes. To address this, we developed a
heuristic mode that no longer consider forbidden substitutions in the procedure described
in \cref{sec:procedure}. This prevents resuming the proof search if no agreement
has been found during the first attempt of reconciliation. Instead, we return the message
that no solution has been found to the parent node. These substitutions prevent the
resumption of proof search if no agreement is reached during the initial reconciliation
attempt, allowing faster backtracks, but also a loss of completeness.




\paragraph{Equality Reasoning.}

To deal with equality, \goeland{} implements two mechanisms: congruence closure and the
\emph{basic rigid superposition} calculus $\mathcal{BSE}$. While both are triggered to
find a contradiction from the equational problem extracted from the current branch, the
former, being quite cheap, is called whenever an atom is generated. The latter is more
costly and is only launched before reintroducing free variables---an operation that would
increase the number of agreement layers and be even more expensive than triggering
$\mathcal{BSE}$.

\emph{Congruence closure}~\citep{nelson1980congruence} is a generic procedure that decides
ground equalities by maintaining equivalence classes between terms. In \goeland{}, since
this method does not instantiate any variable, if a solution is found then the branch is
closed without any substitution and no substitution has to be reported to the parent.

Equality reasoning with free variables is more technical and requires an advanced
technique. \goeland{} also implements \emph{basic rigid
  superposition}~\citep{degtyarev1998what,nieuwenhuis1995theorem}, a complete procedure
for equality reasoning which computes a (finite) set of solutions to
rigid E-unification problems, \ie{} deciding whether two terms are equal under a set of
equalities.

For two literals in which their atoms share the head constant, a set of such problems
sharing the same equalities is extracted, each one corresponding to a pair of terms that
have to be equal (for instance, for $P(a, b)$ and $\neg P(X, d)$ under the set of equations
$E = \{b \approx d\}$, two problems are created: one with $[E, (a, X)]$ and one with
$[E, (b, d)]$). A substitution closes the branch only if it is a solution for all of them.
In order to be solved, a problem can apply a set of rules that can modify either the two
terms that are tested (right rules) or the set of equalities $E$ (left rules).  In
\goeland{}, the resolution of these problems is done sequentially, but the resolution of a
single problem (\ie{} the application of the rules) is done in parallel (a goroutine is
launched for each applicable right rule).  The parent waits for the answers of all its
children and stops at the first one that finds a solution, then kills the others by a stop
order propagated down the tree.  The left rules, which rewrite an equality of the problem,
are only launched if no right rule succeeded, as suggested by
\citet{franssen2008implementing}.

Finally, since one pair of complementary literals is enough to close a branch, the reasoning stops as soon as one set has a solution. Its state is saved, to be possibly reopened at a subsequent step.

\paragraph{Polymorphism.} In the implementation, we have followed the typed procedure
given in \cref{sec:extended-procedure-complete}. The sole slight change is that we treat
typed free variables in a first-order fashion and translate them back to type variables
before substitution---this is justified by \cref{lem:subst-is-valid}: a free variable can
only be unified by one that shares the same type, so typed free variables will be unified
with a type, and term free variables will be unified with a term.

\subsection{Extracting a Certified Proof}
\label{sec:proof-extraction}

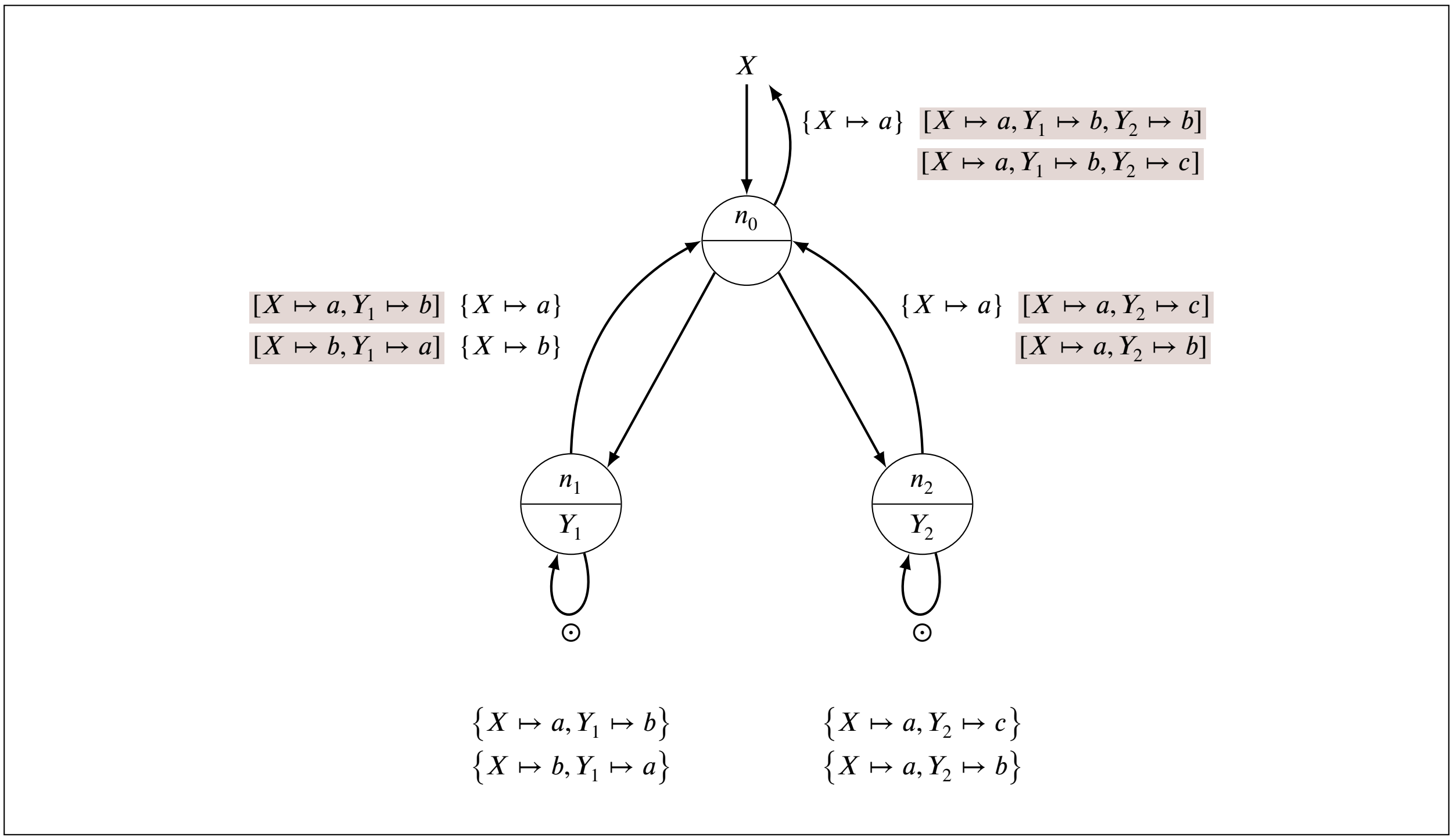
\begin{figure*}
    \framebox[\textwidth]{
        \parbox{\textwidth}{
            \begin{center}
                \begin{tikzpicture}
                    \node[shape=circle split, draw, align=center] (parent) at (0,0) {$n_0$};
                    \node[shape=circle split, draw, align=center] (child1) at (-2, -3) {$n_1$\nodepart{lower}$Y_1$};
                    \node[shape=circle split, draw, align=center] (child2) at (2, -3) {$n_2$\nodepart{lower}$Y_2$};
                    \draw[thick, -latex] (parent.south west) to (child1.north east);
                    \draw[thick, -latex] (parent.south east) to (child2.north west);
                    \draw[thick, -latex] (child1.north) to[bend left=30] node[left, xshift=-10pt]{\shortstack{$\hlsubst{[X \mapsto a, Y_1 \mapsto b]}~\setof{X\mapsto a}$\\$\hlsubst{[X \mapsto b, Y_1 \mapsto a]}~\setof{X\mapsto b}$}} (parent.west);
                    \draw[thick, -latex] (child2.north) to[bend right=30] node[right]{\shortstack{$\setof{X\mapsto a}~\hlsubst{[X \mapsto a, Y_2 \mapsto c]}$\\$\phantom{\setof{X\mapsto b}}~\hlsubst{[X \mapsto a, Y_2 \mapsto b]}$}} (parent.east);
                    \node (s1) at (-2, -5.75) {\shortstack{$\setof{X\mapsto a, Y_1\mapsto b}$\\$\setof{X\mapsto b, Y_1 \mapsto a}$}};
                    \draw[-latex, thick] (child1) to[loop below] node[below]{$\odot$} (child1);
                    \node (s2) at (2, -5.75) {\shortstack{$\setof{X\mapsto a, Y_2\mapsto c}$\\$\setof{X\mapsto a, Y_2\mapsto b}$}};
                    \draw[-latex, thick] (child2) to[loop below] node[below]{$\odot$} (s2);
                    \node (x) at (0, 2) {$X$};
                    \draw[-latex, thick] (x) to (parent);
                    \draw[-latex, thick] (parent) to[bend right=30] node[right]{\shortstack{$\setof{X \mapsto a}~\hlsubst{[X \mapsto a, Y_1 \mapsto b, Y_2 \mapsto b]}$\\$\phantom{\setof{X\mapsto a}}~\hlsubst{[X \mapsto a, Y_1 \mapsto b, Y_2\mapsto c]}$}} (x.south east);
                \end{tikzpicture}
            \end{center}
    }}
    \caption{Unification management and global unifier in the proof-search procedure.}
    \label{fig:goelandReconciliation}
\end{figure*} 

Building a proof-tree during the proof-search procedure is easy as the procedure applies
tableaux rules. However, maintaining a coherent substitution is difficult; as specified in
\cref{fig:interactions_abstract_procedure_rules}, a child node does not return the
substitution for its local free variables. Indeed, in this case, for any substitution of
non-local free variables, we have a corresponding substitution of the local ones that
close the branch. But, as illustrated in \cref{fig:goelandReconciliation}, this can lead
to unsound proofs, as it is easy to select a wrong substitution locally.

\paragraph{Proof Construction.} In practice, each child maintains a record of the rules
they have applied all along the proof-search and transmit this history to their parent
when a solution is found. This sequence of rules constitutes the \emph{local proof} of a
child, which is subsequently merged with those of the other children by the parent
node. The union of these local proofs forms the final proof.

As free variables are carried uninstantiated during the proof search, the final proof also
contains free variables, which have to be eventually replaced. In order to do this, a
substitution is linked to each local proof, to build a \emph{global unifier} and apply it
to the final proof. This substitution is however distinct from the one used by the
agreement mechanism (see \cref{sec:procedure}), as the latter only needs a subset of all
the free variable carried by the proof record.

\cref{fig:goelandReconciliation} illustrates this mechanism. The parent $n_0$
selects the common answer $\setof{X \mapsto a}$ and thus, both $n_1$ and $n_2$ can be
closed. Since free variables are instantiated at the end, we merge all the compatible
answer in order to keep track that, for instance, $Y_1$ need to be mapped to $b$ if
$\setof{X \mapsto a}$ is chosen. This mechanism offers \textit{at least} one unifier that closes
it when the proof-search procedure ends, thus outputting a sound proof.

Nevertheless, the merging of many different substitutions induce non trivial
combinatorics, which accordingly slows down the proof-search process. Further
investigation is required in order to refine the data-structure of the unifier to mitigate
this issue.

\paragraph{Skolemizations.} As described in \cref{sec:certif}, Skolemization is a key
point in optimizing a tableau proof search. \goeland{} implements the standard
$\delta$-rule, as well as the $\delta^+$- and ${\delta^+}^+$-rule. By default, it uses the former, but the latter two can be activated using the flags \texttt{-inner} (resp. \texttt{-preinner}).

\paragraph{Certified Proofs by Translation.} In order to certify the soundness of its
proofs, \goeland{} provides an implementation of the algorithm given in
\cref{sec:shallow-embedding}, translating a $\delta^+$- or ${\delta^+}^+$-tableau to a \gs{}
proof. Afterwards, a shallow embedding into a selected format is realized; with the
following formats being available: native \goeland{} output, \textsf{Rocq},
\textsf{LambdaPi}, \textsf{TPTP} and \textsf{SC-TPTP}~\citep{cailler2024sc} (which in turn
allows proof to be imported into \textsf{Lisa}~\citep{guilloud2023lisa}, \textsf{HOL
  Light}, and \textsf{Lean}). Examples of each output, for each Skolemization strategy,
are available in the \textsf{GoelandBenchmarks} repository (folder
\texttt{PROOF\_OUTPUTS}) at \url{https://github.com/GoelandProver/GoelandBenchmarks}. Note
that the implemented algorithm supports rewrite rules, and thus the extension of the
calculus to deduction modulo theory. Indeed, even though we have no theoretic guarantee of
termination with them, we conjecture that there is no issue to treat them in the same
manner as the others unary rules in the translation.  Moreover, we also conjecture that
integrating equality for $\delta$- and $\delta^+$-rules is trivial. It is, however, not the case for
${\delta^{+}}^+$-rules: as the Skolem symbol can be reused between formulas with different free
variables, we can end up in a situation where $P(sko(a), a)$ and $\neg P(sko(b), b)$ close a
branch due to $a = b$. But, during deskolemization, each Skolem term is replaced by a
fresh constant; and the corresponding \gs{} proof-tree would only see $P(c_1, a)$ and
$\neg P(c_2, b)$ on which equality reasoning is not sufficient to conclude. Consequently, we
provide a \emph{best effort} implementation in this case, which does not solve this issue
but, hopefully, works most of the time.

\paragraph{Certified Proofs by Deep Embedding.} \goeland{} also provides an export into
the \textsf{TableauxRocq} format. Crucially, with this option, it does not need to
translate anything; hence, implementing the output is straightforward. However,
\textsf{TableauxRocq} does not support ${\delta^{+}}^+$-rules, and neither equality nor
deduction modulo theory.


\section{Experiments and Analysis}
\label{sec:experiments}

This section evaluates \goeland{}, together with other provers, on the Thousands of Problems for Theorem Provers (TPTP) library~\citep{stucliffe2017TPTP} (v10.0.0), the standard benchmark for first-order provers.
To begin, we perform a comparative analysis of the different variants of \goeland{}, aiming to identify the most effective combination of options (\cref{sec:variants}).
Subsequently, we evaluate the selected variants against state-of-the-art theorem provers (\cref{sec:comparison}).
The provers were evaluated on the first-order (FOF) theorems from the TPTP library.
All the experiments were run on the Grid'5000 testbed,\footnote{\url{https://www.grid5000.fr}} on nodes with two Intel Xeon Gold 6130 processors (32 physical cores) and 192\,GB of memory. 
Each proof attempt was given 4 cores, 20\,GB of memory, and a wall-clock limit of 120 seconds. 
For performance reasons, \goeland{} is run in its heuristic mode (\cref{sec:implementation}). 
The version of \goeland{} used for these experiments differs slightly from the one on the current repository. The modified version is available on Zenodo~\citep{goeland_2026_25685176}.

\subsection{Comparison Between the Variants of \goeland{}}
\label{sec:variants}

First of all, we evaluated multiple combinations of \goeland{} on two problem categories with FOF theorems in the TPTP library: syntactic problems (SYN) and problems of set theory (SET). 
The former was chosen for its elementary nature, whereas the latter was picked primarily to evaluate the performance of deduction modulo theory (DMT), given that set theory axioms are suitable for rewriting.

The comparison involved eighteen variations of \goeland{}, corresponding to the combination of the following modes: 
\begin{itemize}
    \item deduction modulo theory (\texttt{-dmt}), possibly polarized (\texttt{-polarized});
    \item Skolemization rule: $\delta$, $\delta^+$ (\texttt{-inner}) or ${\delta^+}^+$ (\texttt{-preinner});
    \item $n$-ary conjunctions and disjunctions (\texttt{-flatten}), which turn nested conjunctions and disjunctions into a single one.
\end{itemize}

The results of these combinations on the theorems of two aforementioned domains are available in \cref{table:variants}.
This table shows the number of theorems proved, the number of theorems proved by the combination but not by the default configuration ($+$) and conversely ($-$), and the average time per proved theorem.
For instance, in the SET category, \goeland{} proves $103$ theorems in its default configuration and $174$ with \texttt{-dmt}: $101$ theorems are proved with \texttt{-dmt} but not by default, and $30$ by default but not with \texttt{-dmt}.

\begin{table}
    \begin{center}
        \small
        \begin{tabular}{|l|r@{\ }l|r@{\ }l|c|}
            \hline
            Options & \multicolumn{2}{c|}{\makecell{SYN\\(288 problems)}} & \multicolumn{2}{c|}{\makecell{SET\\(464 problems)}} & \makecell{Average\\time (s)} \\ \hline
            none & 209 &  & 103 &  & 2.0 \\ \hline
            \texttt{-inner} & 208 & ($+3$, $-4$) & 116 & ($+17$, $-4$) & 2.3 \\ \hline
            \texttt{-preinner} & \textbf{212} & ($+3$, $-0$) & 121 & ($+24$, $-6$) & 2.5 \\ \hline
            \texttt{-flatten} & 208 & ($+0$, $-1$) & 104 & ($+5$, $-4$) & 1.6 \\ \hline
            \texttt{-flatten -inner} & 209 & ($+2$, $-2$) & 120 & ($+21$, $-4$) & 2.2 \\ \hline
            \texttt{-flatten -preinner} & 211 & ($+3$, $-1$) & 126 & ($+27$, $-4$) & 2.6 \\ \hline
            \texttt{-dmt} & 208 & ($+0$, $-1$) & 174 & ($+101$, $-30$) & 0.9 \\ \hline
            \texttt{-dmt -inner} & 210 & ($+2$, $-1$) & 185 & ($+106$, $-24$) & 1.5 \\ \hline
            \texttt{-dmt -preinner} & 211 & ($+4$, $-2$) & \textbf{200} & ($+116$, $-19$) & 2.6 \\ \hline
            \texttt{-flatten -dmt} & 209 & ($+0$, $-0$) & 173 & ($+97$, $-27$) & 1.4 \\ \hline
            \texttt{-flatten -dmt -inner} & 210 & ($+2$, $-1$) & 187 & ($+108$, $-24$) & 1.9 \\ \hline
            \texttt{-flatten -dmt -preinner} & 210 & ($+3$, $-2$) & 199 & ($+113$, $-17$) & 1.5 \\ \hline
            \texttt{-dmt -polarized} & 204 & ($+0$, $-5$) & 179 & ($+99$, $-23$) & 1.1 \\ \hline
            \texttt{-dmt -polarized -inner} & 205 & ($+3$, $-7$) & 185 & ($+105$, $-23$) & 1.5 \\ \hline
            \texttt{-dmt -polarized -preinner} & 208 & ($+4$, $-5$) & \textbf{200} & ($+116$, $-19$) & 2.5 \\ \hline
            \texttt{-flatten -dmt -polarized} & 204 & ($+0$, $-5$) & 178 & ($+99$, $-24$) & 1.4 \\ \hline
            \texttt{-flatten -dmt -polarized -inner} & 206 & ($+2$, $-5$) & 183 & ($+104$, $-24$) & 1.2 \\ \hline
            \texttt{-flatten -dmt -polarized -preinner} & 209 & ($+3$, $-3$) & 195 & ($+111$, $-19$) & 1.9 \\ \hline
        \end{tabular}
    \end{center}
    \caption{Number of theorems proved by the different variants of \goeland{} on the SYN and SET categories. The numbers between parentheses correspond to the number of theorems proved by the combination but not by the default configuration ($+$) and conversely ($-$). The best result of each column is in bold, and the last column provides the average time per proved theorem.}
    \label{table:variants}
\end{table}

The variants of \goeland{} perform similarly in the SYN category, where they prove between 204 and 212 theorems.
This is primarily due to the SYN problems containing few axioms, which are the triggers for rewrite rules, so deduction modulo theory does not help.
In addition, the proof-search procedure is non-deterministic, as it can follow different search plans for the same input depending on the reception order of the children's answers, so some variations in terms of theorems proved are to be expected.

On the other hand, in the SET category, \DMT{} brings the largest gain, confirming previous findings on its efficiency for set theory~\citep{bury2015typeDMT,bury2018methodB}: \texttt{-dmt} proves 174 theorems against 103 for the default configuration, and 200 together with \texttt{-preinner}.
The Skolemization rules come next, as their Skolem terms depend on fewer variables, which can shorten proofs (c.f., \cref{sec:certif}): on SET, the ${\delta^+}^+$-rule adds between 17 and 26 theorems to each combination of the other options, and the $\delta^+$-rule between 5 and 16.

In contrast, \texttt{-flatten} changes the number of theorems proved by at most five, and the few theorems it gains and loses (5 and 4 on SET without other option) most likely come from this non-determinism.

Note that each option also loses a few theorems, such as the 30 theorems of SET proved by default but not with \texttt{-dmt}, which can be due either to this non-determinism or to the application of rewrite rules by deduction modulo theory, which also modifies the search.

Polarized deduction modulo theory, on the other hand, does not improve on its non-polarized counterpart: each polarized combination proves between eight fewer and one more theorem of SYN and SET than the same combination without \texttt{-polarized}.
A possible explanation is that polarized deduction modulo theory also turns implications into rewrite rules, so that \goeland{} rewrites more often and can get lost in rewriting steps that do not lead to a proof.

The two best configurations, \texttt{-dmt -preinner} and \texttt{-flatten -dmt -preinner}, prove 411 and 409 theorems of SYN and SET together.
This gap can be attributed to the natural variation of \goeland{} from one run to another: we ran the benchmarks several times and observed differences of the same order between two runs of the same configuration, but, empirically, the addition of \texttt{-flatten} usually gave better results, especially in terms of time.

We thus kept two versions of \goeland{} for the comparison with other theorem provers: its default configuration, \goeland{}, and \goelandplus{}, which combines deduction modulo theory, the ${\delta^+}^+$-rule and $n$-ary connectives (\texttt{-flatten -dmt -preinner}) and represents the most advanced version of \goeland{}.
We also kept \goeland{} with \texttt{-flatten -preinner}, \ie{} \goelandplus{} without deduction modulo theory, for further experiments, as it isolates the effect of deduction modulo theory on the whole library.

\subsection{Comparison with Other Provers}
\label{sec:comparison}

In order to evaluate the overall performance of \goeland{}, we ran it on a larger set of problems and compared it against various state-of-the-art theorem provers.
For this larger-scale experiment, we chose all the FOF theorems of the TPTP library, \ie{} 7\,241 problems divided into 41 domains.
We compared the two versions of \goeland{} selected above with five other provers: three tableau-based provers, \zenon{} (v0.8.5)~\citep{delahaye2007zenon}, \zenonmodulo{} (v0.5.0)~\citep{delahaye2013zenonmodulo}, which extends \zenon{} with deduction modulo theory, and \princess{} (v2026-05-20)~\citep{rummer2008constraint}, as well as two saturation-based provers, \vampire{} (v5.1.2)~\citep{kovacs2013first} and \eprover{} (v3.5.14)~\citep{schulz2002brainiac}.

The provers were given the same resources and run in their strongest configuration: \vampire{} in CASC mode (\texttt{--mode casc --cores 4}), \eprover{} with its automatic scheduler on 4 cores (\texttt{--auto-schedule=4}), \princess{} in CASC portfolio mode on 4 threads (\texttt{-portfolio=casc -threads=4}), and \zenon{} with its default options (except for the memory limit, raised to 19\,GB with an unbounded stack). \zenonmodulo{} uses the same settings, with the rewrite system built from the axioms by its heuristic (\texttt{-modulo-heuri}).

\cref{table:fof_domains} gives the number of theorems proved by each prover in each domain of the library, together with the average time per proved theorem, while \cref{fig:fof_plot} shows, for each prover, the cumulative time needed to prove a given number of theorems on the whole library.

\begin{table}[pos=p]
    \begin{center}
        \small
        \begin{tabular}{|l|r|r|r|r|r|r|r|r|r|}
            \hline
            Domain & \# & \goeland{} & \makecell{\goeland{}\\\texttt{-flatten}\\\texttt{-preinner}} & \goelandplus{} & \zenon{} & \zenonmodulo{} & \princess{} & \eprover{} & \vampire{} \\ \hline
            AGT & 52 & 4 & 4 & 1 & 17 & 14 & 11 & 33 & \textbf{52} \\
            ALG & 220 & 12 & 15 & 6 & 59 & 50 & 158 & 168 & \textbf{197} \\
            BIO & 2 & 0 & 0 & 0 & 0 & 0 & 0 & 0 & \textbf{2} \\
            BOO & 1 & 0 & 0 & 0 & 0 & 0 & 0 & 0 & \textbf{1} \\
            CAT & 48 & 0 & 0 & 0 & 2 & 2 & 5 & 11 & \textbf{27} \\
            COM & 57 & 1 & 2 & 1 & 18 & 18 & 44 & \textbf{55} & \textbf{55} \\
            CSR & 580 & 24 & 24 & 20 & 131 & 129 & 161 & 497 & \textbf{569} \\
            GEO & 569 & 75 & 75 & 88 & 223 & 217 & 289 & 453 & \textbf{497} \\
            GRA & 19 & 0 & 0 & 0 & 3 & 3 & 9 & \textbf{19} & \textbf{19} \\
            GRP & 183 & 1 & 1 & 1 & 5 & 6 & 23 & 98 & \textbf{109} \\
            HAL & 6 & 0 & 0 & 0 & 1 & 1 & \textbf{5} & \textbf{5} & \textbf{5} \\
            HWV & 51 & 0 & 0 & 0 & 5 & 0 & 0 & 2 & \textbf{36} \\
            ITP & 99 & 8 & 8 & 5 & 10 & 12 & 15 & 44 & \textbf{56} \\
            KLE & 223 & 5 & 6 & 5 & 7 & 12 & 100 & 182 & \textbf{186} \\
            KRS & 87 & 29 & 28 & 56 & 72 & 53 & 64 & \textbf{86} & \textbf{86} \\
            LAT & 352 & 1 & 1 & 1 & 12 & 11 & 40 & 140 & \textbf{234} \\
            LCL & 347 & 25 & 26 & 28 & 58 & 59 & 87 & 227 & \textbf{246} \\
            MED & 9 & 0 & 0 & 0 & 7 & 7 & 3 & \textbf{9} & \textbf{9} \\
            MGT & 97 & 21 & 22 & 29 & 57 & 72 & 92 & \textbf{97} & \textbf{97} \\
            MSC & 5 & 3 & 3 & 3 & \textbf{5} & \textbf{5} & \textbf{5} & \textbf{5} & \textbf{5} \\
            NLP & 25 & 6 & 5 & 7 & 10 & 12 & 22 & \textbf{25} & \textbf{25} \\
            NUM & 647 & 26 & 25 & 24 & 108 & 102 & 317 & 444 & \textbf{509} \\
            NUN & 67 & 0 & 0 & 0 & 8 & 7 & 10 & 51 & \textbf{57} \\
            PHI & 9 & 6 & 7 & 7 & 8 & 8 & \textbf{9} & \textbf{9} & \textbf{9} \\
            PRD & 1 & 0 & 0 & 0 & 0 & 0 & 0 & \textbf{1} & \textbf{1} \\
            PRO & 63 & 0 & 0 & 0 & 0 & 1 & 16 & 54 & \textbf{59} \\
            PUZ & 23 & 6 & 8 & 8 & 16 & 14 & \textbf{22} & \textbf{22} & \textbf{22} \\
            REL & 108 & 1 & 1 & 0 & 0 & 1 & 7 & 89 & \textbf{96} \\
            RNG & 138 & 2 & 2 & 0 & 29 & 28 & 91 & \textbf{129} & 123 \\
            SCT & 53 & 8 & 8 & 8 & 9 & 2 & 19 & 23 & \textbf{30} \\
            SET & 464 & 103 & 126 & 199 & 148 & 226 & 322 & 419 & \textbf{455} \\
            SEU & 893 & 45 & 53 & 45 & 95 & 105 & 408 & 586 & \textbf{662} \\
            SEV & 104 & 3 & 3 & 1 & 9 & 9 & 25 & 37 & \textbf{87} \\
            SWB & 134 & 17 & 20 & 19 & 23 & 14 & 54 & 93 & \textbf{125} \\
            SWC & 422 & 39 & 37 & 46 & 55 & 54 & 235 & 369 & \textbf{384} \\
            SWV & 322 & 82 & 85 & 82 & 150 & 167 & 273 & 296 & \textbf{301} \\
            SWW & 266 & 7 & 8 & 7 & 20 & 14 & 75 & 150 & \textbf{167} \\
            SWX & 92 & 2 & 2 & 1 & 1 & 0 & 11 & 25 & \textbf{51} \\
            SYN & 288 & 209 & 211 & 210 & 269 & 266 & 224 & 285 & \textbf{286} \\
            SYO & 13 & 0 & 0 & 0 & 6 & 7 & 3 & \textbf{13} & \textbf{13} \\
            TOP & 102 & 2 & 2 & 2 & 4 & 3 & 14 & 39 & \textbf{54} \\
            \hline Total & 7\,241 & 773 & 818 & 910 & 1\,660 & 1\,711 & 3\,268 & 5\,290 & 6\,004 \\
            \hline \multicolumn{2}{|l|}{Average time (s)} & 5.5 & 6.0 & 3.6 & 3.8 & 5.0 & 5.9 & 5.3 & 3.8 \\ \hline
        \end{tabular}
    \end{center}
    \caption{Number of theorems proved by each prover in each domain of the TPTP library (FOF problems with status Theorem). \# represents the number of theorems of the domain, and the best result of each row is in bold. The last line provides the average time per proved theorem, and \goeland{} \texttt{-flatten -preinner} corresponds to \goelandplus{} without deduction modulo theory.}
    \label{table:fof_domains}
\end{table}

\input{figures/tables/plot_fof.tex}

On the whole library, the saturation-based provers prove the most theorems: \vampire{} proves 6\,004 of them (83\%) and \eprover{} 5\,290 (73\%), then comes \princess{} with 3\,268 (45\%), \zenonmodulo{} with 1\,711 (24\%), which slightly outperforms \zenon{} and its 1\,660 theorems (23\%), and finally \goelandplus{} with 910 (13\%) and \goeland{} with 773 (11\%).
\vampire{} is the best prover in every domain but RNG, where \eprover{} proves 129 theorems against 123 for \vampire{}.
Regarding the time taken, \goelandplus{} has the lowest average time per proved theorem, 3.6 seconds against 3.8 for \vampire{} and \zenon{}, 5.0 for \zenonmodulo{}, 5.3 for \eprover{}, 5.5 for \goeland{}, and 5.9 for \princess{}, but these averages are computed over different sets of theorems.
On the 614 theorems that every prover proves (\cref{table:common_times}), \goeland{} and \goelandplus{} are in fact the slowest provers, with 3.4 and 2.6 seconds per theorem on average, against between 0.03 seconds for \vampire{} and 0.59 for \zenonmodulo{}.

\begin{table}
    \begin{center}
        \small
        \begin{tabular}{|l|r|r|r|r|r|r|r|}
            \hline
             & \goeland{} & \goelandplus{} & \zenon{} & \zenonmodulo{} & \princess{} & \eprover{} & \vampire{} \\ \hline
            Average time (s) & 3.38 & 2.57 & 0.31 & 0.59 & 0.56 & 0.06 & \textbf{0.03} \\ \hline
            Median time (s) & 0.06 & 0.08 & 0.03 & 0.03 & 0.04 & \textbf{0.01} & 0.02 \\ \hline
            Cumulative time (s) & 2\,073 & 1\,579 & 188 & 360 & 346 & 38 & \textbf{16} \\ \hline
        \end{tabular}
    \end{center}
    \caption{Time taken by each prover on the 614 theorems of the TPTP library that every prover proves. The best result of each row is in bold.}
    \label{table:common_times}
\end{table}

As \cref{fig:fof_plot} shows, every prover finds most of its proofs quickly: between 72\% (\princess{}) and 83\% (\zenon{}) of the theorems it proves take less than one second, hence the flat start and the steep end of every curve.
This behavior is standard and expected in automated theorem proving, where most proofs are found in the first seconds of the search.
The heights of the curves differ more than their lengths: \vampire{} proves its 6\,004 theorems in 22\,717 seconds in total, less than the 27\,886 seconds \eprover{} needs for 5\,290 theorems.
Likewise, the curve of \goelandplus{} stays below the one of \goeland{} and goes further, with 910 theorems in 3\,252 seconds against 773 in 4\,218: \goelandplus{} proves more theorems than \goeland{}, and proves them faster.
Conversely, \zenonmodulo{} proves more theorems than \zenon{} (1\,711 against 1\,660), but needs more time to do so (8\,559 seconds against 6\,341).

The gap between the two families of provers depends mostly on the use of equality and on the size of the problems, counted in formulas once the axiom files are included.
The tableau-based provers come close to the saturation-based ones on small problems with little equality: on SYN, where half of the problems consist of a single formula, \zenon{} proves 269 theorems and \goelandplus{} 210, against 286 for \vampire{}, and on KRS, where only 16\% of the problems contain equality, 72 and 56, against 86.
They fall behind on the domains where every problem contains equality: none of the tableau-based provers proves more than 7 of the 108 theorems of REL, against 96 for \vampire{} and 89 for \eprover{}. This is mostly expected, since the superposition calculus, on which \vampire{} and \eprover{} are based, is built around equality~\citep{kovacs2013first,schulz2002brainiac}.
The gap is also wide on the domains with large problems, such as CSR, GRP, and LAT, where half of the problems have more than 3\,000 formulas: on LAT, \zenon{} proves 12 of the 352 theorems, \princess{} 40, and \goelandplus{} 1, against 140 for \eprover{} and 234 for \vampire{}.

On the whole library, \goeland{} and \goelandplus{} thus prove the fewest theorems, \zenon{} being the closest prover.
The gap is reduced on SYN, where \goelandplus{} proves 210 theorems against 269 for \zenon{}, and reverses on SET, where it proves 199 theorems against 148 for \zenon{}, but fewer than \zenonmodulo{} (226).
A large part of the gap comes from memory: 1\,206 attempts of \goeland{} and 725 of \goelandplus{} stop on the 20\,GB limit, which the other provers almost never reach (at most 3 times). In addition, more than a quarter of these memory exhaustions of \goelandplus{} (205) occur in domains where at least half of the problems have a large number of formulas (more than 3\,000), although these domains hold only 18\% of the theorems. This shows that \goeland{} currently struggles on huge problems, and suggests that its memory management can be improved.

The additional options of \goelandplus{}, mainly deduction modulo theory, bring their largest gains to \goeland{} on the domains whose axioms are well suited to rewriting: \goelandplus{} proves 199 theorems of SET against 103 for \goeland{}, 56 of KRS against 29, and 88 of GEO against 75.
Deduction modulo theory accounts for most of these gains: with \texttt{-flatten -preinner}, \goeland{} proves 126 theorems of SET, 28 of KRS, and 75 of GEO.
\zenonmodulo{} also gains on SET (226 theorems against 148) and MGT (72 against 57), but, interestingly, loses theorems on KRS (53 against 72).
This might be because the rewrite system built by its heuristic is less suited for KRS\@.

Overall on FOF, deduction modulo theory adds 92 theorems to \goeland{} (910 for \goelandplus{} against 818 with \texttt{-flatten -preinner}), against 51 to \zenon{}; the other 45 theorems that \goelandplus{} gains over \goeland{} come from \texttt{-flatten -preinner}.
It also speeds \goeland{} up, from 3.9 to 3.4 seconds per theorem on average on the 729 theorems that both \goelandplus{} and \texttt{-flatten -preinner} prove, whereas it slows \zenon{} down, from 2.5 to 4.3 seconds on the 1\,524 theorems that both \zenon{} and \zenonmodulo{} prove.
In both provers, rewriting has a cost on the easy theorems, but it pays off on the hard ones for \goeland{} only: on the 72 of these theorems that take \texttt{-flatten -preinner} 10 seconds or more, \goelandplus{} reduces the cumulative time by 41\% (1\,465 seconds against 2\,466), whereas \zenonmodulo{} needs more time than \zenon{} on the 103 corresponding theorems (4\,893 seconds against 3\,132).
A possible explanation is that an axiom turned into a rewrite rule is no longer instantiated by the $\gamma$-rule, whose applications are bounded and make the proof search restart with a higher limit when no proof is found (\cref{sec:procedure}): on the hardest theorems, rewriting can thus spare \goeland{} several restarts.
As this benefit depends on the restart mechanism of \goeland{}, \zenonmodulo{} may mostly pay the cost of rewriting, which matches each new formula against the rewrite rules and unfolds atoms into their definitions, thereby producing larger formulas to decompose.

Although it proves fewer theorems, \goeland{} proves theorems that the other tableau-based provers miss (\cref{table:complementarity}).
On the whole FOF category, \goelandplus{} proves 144 theorems that \zenon{} does not prove, 127 that \zenonmodulo{} does not prove, and 57 that \princess{} does not prove.
\cref{table:goeland_only} (\cref{sec:appendix-experiments}) lists the 29 theorems that \goeland{} or \goelandplus{} proves and that none of the three others prove: 21 of them belong to SET, and \goelandplus{} proves 19 of them in less than two seconds.
\eprover{} does not prove 12 of the theorems of \goelandplus{}, all in SET, and three of them, SET169+3, SET171+3, and SET613+3, are only proved by \goeland{} and \vampire{}.
No theorem is proved by \goeland{} alone.

\begin{table}
    \begin{center}
        \small
        \begin{tabular}{|l|c|c|}
            \hline
            Not proved by & \goeland{} & \goelandplus{} \\ \hline
            \zenon{} & 73 & 144 \\ \hline
            \zenonmodulo{} & 87 & 127 \\ \hline
            \princess{} & 19 & 57 \\ \hline
            \zenon{}, \zenonmodulo{}, or \princess{} & 6 & 27 \\ \hline
            \eprover{} & 1 & 12 \\ \hline
            \vampire{} & 0 & 0 \\ \hline
        \end{tabular}
    \end{center}
    \caption{Number of theorems of the TPTP library proved by \goeland{} and \goelandplus{} and not by another prover.}
    \label{table:complementarity}
\end{table}

\subsection{Certification}
\label{sec:exp-certification}

We finally evaluated the certification of the proofs found by \goeland{} with its \coq{}
output, which deskolemizes the tableau proof into a \gs{} proof before translating it.  As
this output does not handle $n$-ary connectives yet, we considered the three variants of
\goeland{} with deduction modulo theory and without \texttt{-flatten}: \texttt{-dmt},
\texttt{-dmt -inner}, and \texttt{-dmt -preinner}. 
The reason behind these choices is twofold. First, we wanted to evaluate the deskolemization algorithm, which depends on the Skolemization rule: we thus needed three outputs, one for each of the $\delta$-, $\delta^+$- and ${\delta^+}^+$-rules. Second, we wanted to evaluate the certification on as many problems as possible, hence the choice of deduction modulo theory, as \coq{} supports rewrite rules. For the same reason, we left aside \texttt{-polarized}, which does not provide substantial improvements compared to its non-polarized counterpart on SYN and SET, in addition to \texttt{-flatten}, which is not supported by \coq{}.

 Each variant was run on the theorems
of the TPTP library that it proves within 120 seconds, on the same nodes, with the \coq{}
output enabled and a limit of one hour, so that large proofs can be output.  The proofs
were then checked one at a time by \coq{} (v9.0.1) on a laptop with an Intel Core Ultra 7
155H processor, with 12\,GB of memory and 30 minutes per proof.
\cref{table:certification} gives, for each variant, the number of proofs output and
accepted by \coq{}, and the cumulative time of each step.

\begin{table}
    \begin{center}
        \small
        \begin{tabular}{|l|r|r|r|r|r|r|r|}
            \hline
            Options & Theorems & \makecell{Proofs\\output} & \makecell{Accepted\\by \coq{}} & \makecell{Proof\\search (s)} & \makecell{Deskolem-\\ization (s)} & \makecell{Translation\\to \coq{} (s)} & \makecell{Checking\\by \coq{} (s)} \\ \hline
            \texttt{-dmt} & 860 & 848 & 848 & 9\,299 (0.076) & 120 (0.001) & 210 (0.005) & 1\,607 (0.202) \\ \hline
            \texttt{-dmt -inner} & 887 & 873 & 873 & 8\,438 (0.086) & 153 (0.002) & 217 (0.005) & 1\,631 (0.199) \\ \hline
            \texttt{-dmt -preinner} & 909 & 898 & 898 & 9\,544 (0.075) & 327 (0.003) & 226 (0.006) & 1\,666 (0.211) \\ \hline
        \end{tabular}
    \end{center}
    \caption{Certification of the theorems of the TPTP library proved by three variants of \goeland{}: number of proofs output within one hour and accepted by \coq{}, and cumulative time of each step over the accepted proofs, with the median time per proof in parentheses.}
    \label{table:certification}
\end{table}

The most important thing is that \coq{} accepts every proof output by \goeland{}, \ie{} 2\,619 proofs over the three variants, regardless of the Skolemization rule.
The 11 to 14 theorems left by each variant are not proved when the proof output is enabled, as their search exceeds one hour or 20\,GB of memory.
For instance, \texttt{-dmt -preinner} proves SYN723+1 in 6.5 seconds without proof output, but not within one hour with it, which suggests that recording the proof during the search has a cost on some problems.

The certification itself is cheap compared to the proof search: deskolemization and
translation take between 3\% and 6\% of the search time, with a median of a few
milliseconds per proof.  About two thirds of this time come from three proofs, those of
SYN007+1.014, LCL686+1.015, and LCL686+1.020, and it is dominated by the memory management
of the current implementation (which copies a formula each time one of its subformulas is
accessed, and could thus be reduced with some implementation efforts).  In particular,
deskolemization remains very cheap: in most cases, it does not modify the proof and only
converts the tableau into a \gs{} proof. Its cumulative time only increases from 120
seconds to 153 and 327 seconds with the $\delta^+$- and ${\delta^+}^+$-rules.  This is expected, as
the TPTP library contains few problems that heavily use Skolemization.

Checking the proofs takes 0.2 seconds per proof in median, and at least 93\% of the proofs
are checked in less than one second.  Only three proofs, the same for the three variants,
take more than one minute: those of LCL686+1.015, LCL686+1.020, and SYN007+1.014, the
longest, whose checking time takes 12 minutes.

The interaction between the ${\delta^+}^+$-rule and equality can however make the certification fail (\cref{sec:proof-extraction}): as this case depends on the substitution chosen during the proof search, it does not occur on every run, and it did not occur in our benchmarks.


\section{Conclusion}
\label{sec:conclusion}

We have presented \goeland{}, a concurrent, certifying theorem prover based on
free-variable tableaux. Its proof-search procedure combines eager closure with
an agreement mechanism that reconciles the closing substitutions proposed by
independently explored branches. Nested agreement layers, twins, backtracking,
and the recording of unsuccessful candidates allow the search to recover from
incompatible instantiations and resume expansion when needed.

Our central theoretical contribution is a completeness proof for this
non-monotonic procedure. The proof combines iterative deepening on
$\gamma$-rule applications with mappings into a reference closed tableau to
account for progress despite backtracking. We have also presented extensions
for deduction modulo theory and rank-1 polymorphism, together with the
implementation of equality reasoning. Proof reconstruction and deskolemization
connect the free-variable tableau calculus to sequent-calculus proofs, enabling
the production of independently checkable certificates in several formats.

The implementation in Go uses goroutines and channels to organize concurrent
proof search. Our experiments on the TPTP library evaluate its main
configurations and compare them with other provers. They show the practical
benefits of deduction modulo theory, particularly on problems whose axioms are
suited to rewriting, while also identifying limitations in coverage and memory
consumption. The certification experiments further demonstrate that the
generated proofs can be checked independently, with modest translation costs
on the evaluated problems.

\paragraph{Future Work.}

The completeness argument developed in this paper suggests a methodology that could be
adapted to other tableau-based proof-search procedures with eager closure.
Such an adaptation would require identifying the invariants and progress
measures appropriate to their treatment of substitutions and backtracking.
Separating these general principles from the agreement mechanism specific to
\goeland{} is a promising direction for further work.

To extend this work to higher-order logic, a possible approach is to use its
formulation in first-order \DMT{} given by \citet{dowek1999hol} and
\citet{dowek2003proofnormalization}, the latter offering a more immediate route
to implementation. Both approaches may require extending our current support
for \DMT{} to include rewriting on terms.

Combining equality reasoning with term rewriting in \DMT{} remains an open
problem for our procedure, which we have not yet explored. This combination
calls for a study of the interactions between equational reasoning, rewriting,
and the agreement mechanism, as well as their consequences for completeness
and proof certification.

\goeland{} is still a young prover, and many optimizations remain to be
integrated. The current implementation provides a basis for evaluating the
mechanisms described in this paper, but leaves considerable room for
improvement in formula sharing, memory management, substitution handling, and
the scheduling of concurrent tasks. Addressing these issues should help reduce
the overhead of proof search and proof recording, and improve performance on
larger problems.

\section*{Acknowledgements}
We are indebted to Gilles Dowek, whose
contributions have been an essential source for this work on at least
three counts. His most obvious influence concerns our implementation
of proof search for \DMT{}, but his work on \dedukti{} and on the
necessity of producing skeptically re-checkable proof traces has been
inspirational for the certification work described in
\cref{sec:certif} and \cref{sec:implementation}, let
alone the target \lambdapi{}, in direct relationship with
\dedukti{}. Lastly, his contributions on modernizing Skolem's theorem
and the Skolemization problem also have been of importance for our own
contribution. 

\section*{Declaration of GenAI use in the Manuscript Preparation Process}

During the preparation of this work the authors used OpenAI's ChatGPT to review the
manuscript. Anthropic's Claude has also been used in order to find and fix bugs in the
modified implementation of \goeland{} that we provide. The authors take full
responsibility for the content of the article.


\bibliographystyle{els-cas-templates/cas-model2-names}
\bibliography{bib}

@article{robinson1965resolution,
  author     = {Robinson, John Alan},
  title      = {{A Machine-Oriented Logic Based on the Resolution Principle}},
  year       = {1965},
  issue_date = {Jan. 1965},
  publisher  = {Association for Computing Machinery},
  address    = {New York, NY, USA},
  volume     = {12},
  number     = {1},
  issn       = {0004-5411},
  url        = {https://doi.org/10.1145/321250.321253},
  doi        = {10.1145/321250.321253},
  journal    = {J. ACM},
  pages      = {23--41},
  numpages   = {19}
}

@book{dagostino1999handbook,
  title     = {{Handbook of Tableau Methods}},
  author    = {D'Agostino, Marcello and Gabbay, Dov M and H{\"a}hnle, Reiner and Posegga, Joachim},
  year      = {1999},
  publisher = {Springer}
}

@article{beckert1998analytic,
  title   = {{Analytic Tableaux}},
  author  = {Beckert, Bernhard and H{\"a}hnle, Reiner},
  journal = {Automated Deduction: A Basis for Applications},
  volume  = {1},
  pages   = {11--41},
  year    = {1998}
}

@book{beth1962tableaux,
  author    = {Beth, Evert Willem},
  title     = {{Formal Methods: An Introduction to Symbolic Logic and to the
               Study of Effective Operations in Arithmetic and Logic}},
  publisher = {D. Reidel Pub. Co.},
  series    = {Synthese Library},
  volume    = 4,
  year      = 1962
}

@article{hintikka1955tableaux,
  author  = {Hintikka, Jaakko},
  title   = {{Two Papers on Symbolic Logic: Form and Content in Quantification
             Theory and Reductions in the Theory of Types}},
  journal = {Societas Philosophica, Acta philosophica Fennica},
  volume  = 8,
  pages   = {7--55},
  year    = 1955
}

@incollection{reiner2001tableaux,
  author    = {Hähnle, Reiner},
  editor    = {Robinson, John Alan and Voronkov, Andrei},
  title     = {{Tableaux and Related Methods}},
  booktitle = {Handbook of Automated Reasoning (Volume~1)},
  publisher = {Elsevier and MIT Press},
  pages     = {100--178},
  year      = 2001,
  note      = {ISBN~0-444-50813-9}
}

@incollection{reinhold1999tableaux,
  author    = {Letz, Reinhold},
  editor    = {D'Agostino, Marcello and Gabbay, Dov M. and Hähnle, Reiner and
               Posegga, Joachim},
  title     = {{First-Order Tableau Methods}},
  booktitle = {Handbook of Tableau Methods},
  publisher = {Springer},
  pages     = {125--196},
  year      = 1999,
  note      = {ISBN~978-94-017-1754-0}
}

@article{letz1994controlled,
  title     = {{Controlled Integration of the Cut Rule into Connection Tableau Calculi}},
  author    = {Letz, Reinhold and Mayr, Klaus and Goller, Christoph},
  journal   = {Journal of Automated Reasoning},
  volume    = {13},
  number    = {3},
  pages     = {297--337},
  year      = {1994},
  publisher = {Springer}
}

@book{troelstra2000basic,
  author    = {Anne Sjerp Troelstra and
               Helmut Schwichtenberg},
  title     = {{Basic Proof Theory, Second Edition}},
  series    = {Cambridge tracts in theoretical computer science},
  volume    = {43},
  publisher = {Cambridge University Press},
  year      = {2000},
  isbn      = {978-0-521-77911-1}
}

@inproceedings{giese2001incremental,
  title        = {{Incremental Closure of Free Variable Tableaux}},
  author       = {Giese, Martin},
  booktitle    = {International Joint Conference on Automated
                  Reasoning},
  pages        = {545--560},
  year         = 2001,
  organization = {Springer}
}

@phdthesis{cailler2023designing,
  author = {Cailler, Julie},
  title  = {{Designing an Automated Concurrent Tableau-Based Theorem Prover for First-Order Logic}},
  school = {Université de Montpellier},
  year   = {2023}
}

@inproceedings{cailler2022goeland,
  title     = {{Go{\'e}land: A Concurrent Tableau-Based Theorem Prover (System Description)}},
  author    = {Cailler, Julie and Rosain, Johann and Delahaye, David and
               Robillard, Simon and Bouziane, Hinde Lilia},
  booktitle = {IJCAR 2022-11th International Joint Conference on
               Automated Reasoning},
  volume    = {13385},
  pages     = {359--368},
  year      = {2022}
}

@inproceedings{rummer2008constraint,
  title        = {{A Constraint Sequent Calculus for First-Order Logic with Linear Integer Arithmetic}},
  author       = {R{\"u}mmer, Philipp},
  booktitle    = {Logic for Programming, Artificial Intelligence and Reasoning},
  pages        = {274--289},
  year         = 2008,
  organization = {Springer}
}

@article{beckert1995leantap,
  title   = {{{leanTAP}: Lean Tableau-Based Deduction}},
  author  = {Beckert, Bernhard and Posegga, Joachim},
  journal = {Journal of Automated Reasoning},
  volume  = 15,
  number  = 3,
  pages   = {339--358},
  year    = 1995
}

@inproceedings{delahaye2007zenon,
  title        = {{Zenon: An Extensible Automated Theorem Prover Producing Checkable Proofs}},
  author       = {Bonichon, Richard and Delahaye, David and Doligez,
                  Damien},
  booktitle    = {Logic for Programming, Artificial Intelligence and Reasoning},
  pages        = {151--165},
  year         = 2007,
  organization = {Springer}
}

@inproceedings{delahaye2013zenonmodulo,
  author    = {Delahaye, David
               and Doligez, Damien
               and Gilbert, Fr{\'e}d{\'e}ric
               and Halmagrand, Pierre
               and Hermant, Olivier},
  editor    = {McMillan, Ken
               and Middeldorp, Aart
               and Voronkov, Andrei},
  title     = {{Zenon Modulo: When Achilles Outruns the Tortoise Using Deduction Modulo}},
  booktitle = {Logic for Programming, Artificial Intelligence, and Reasoning},
  year      = {2013},
  publisher = {Springer Berlin Heidelberg},
  pages     = {274--290}
}

@article{stucliffe2017TPTP,
  author  = {Sutcliffe, Geoff},
  title   = {{The TPTP Problem Library and Associated Infrastructure. From CNF
             to TH0, TPTP v6.4.0}},
  journal = {Journal of Automated Reasoning (JAR)},
  volume  = 59,
  number  = 4,
  pages   = {483--502},
  year    = 2017
}

@inproceedings{kovacs2013first,
  title        = {{First-Order Theorem Proving and {Vampire}}},
  author       = {Kov{\'a}cs, Laura and Voronkov, Andrei},
  booktitle    = {International Conference on Computer Aided Verification},
  pages        = {1--35},
  year         = {2013},
  organization = {Springer}
}

@article{schulz2002brainiac,
  title     = {{E--A Brainiac Theorem Prover}},
  author    = {Schulz, Stephan},
  journal   = {Ai Communications},
  volume    = {15},
  number    = {2-3},
  pages     = {111--126},
  year      = {2002},
  publisher = {IOS Press}
}

@inproceedings{otten2016nanocop,
  title        = {{{nanoCoP}: A Non-Clausal Connection Prover}},
  author       = {Otten, Jens},
  booktitle    = {Automated Reasoning: 8th International Joint Conference, IJCAR 2016, Coimbra, Portugal, June 27--July 2, 2016, Proceedings 8},
  pages        = {302--312},
  year         = {2016},
  organization = {Springer}
}

@unpublished{assaf2016dedukti,
  title   = {{Dedukti: A Logical Framework Based on the {$\lambda$$\Pi$}-Calculus Modulo Theory}},
  author  = {Assaf, Ali and Burel, Guillaume and Cauderlier, Rapha{\"e}l and Delahaye, David and Dowek, Gilles and Dubois, Catherine and Gilbert, Fr{\'e}d{\'e}ric and Halmagrand, Pierre and Hermant, Olivier and Saillard, Ronan},
  note    = {Manuscript},
  url     = {https://inria.hal.science/hal-04281492},
  year    = {2016}
}

@article{beckert2003depth,
  title     = {{Depth-First Proof Search without Backtracking for Free-Variable Clausal Tableaux}},
  author    = {Beckert, Bernhard},
  journal   = {Journal of Symbolic Computation},
  volume    = 36,
  number    = {1-2},
  pages     = {117--138},
  year      = 2003,
  publisher = {Elsevier}
}

@article{korf1985IDFS,
  title   = {{Depth-First Iterative-Deepening: An Optimal Admissible Tree Search}},
  journal = {Artificial Intelligence},
  volume  = {27},
  number  = {1},
  pages   = {97-109},
  year    = {1985},
  author  = {Richard E. Korf}
}

@inproceedings{nieuwenhuis2001indexing,
  title     = {{On the Evaluation of Indexing Techniques for Theorem Proving}},
  author    = {Robert Nieuwenhuis and Thomas Hillenbrand and Alexandre Riazanov and Andrei Voronkov},
  year      = {2001},
  isbn      = {3540422544},
  volume    = {2083},
  series    = {Lecture Notes in Computer Science},
  publisher = {Springer Nature},
  pages     = {257--271},
  booktitle = {1st International Joint Conference on Automated Reasoning, IJCAR 2001}
}

@article{voronkov1995anatomyofvampire,
  title     = {{The Anatomy of {Vampire} - Implementing Bottom-Up Procedures with Code Trees}},
  author    = {Andrei Voronkov},
  year      = {1995},
  month     = jun,
  doi       = {10.1007/BF00881918},
  language  = {English},
  volume    = {15},
  pages     = {237--265},
  journal   = {Journal of Automated Reasoning},
  issn      = {0168-7433},
  publisher = {Springer Nature},
  number    = {2}
}

@article{dershowitz1979multisetorder,
  author     = {Dershowitz, Nachum and Manna, Zohar},
  title      = {{Proving Termination with Multiset Orderings}},
  year       = {1979},
  issue_date = {Aug. 1979},
  publisher  = {Association for Computing Machinery},
  address    = {New York, NY, USA},
  volume     = {22},
  issn       = {0001-0782},
  url        = {https://doi.org/10.1145/359138.359142},
  doi        = {10.1145/359138.359142},
  journal    = {Commun. ACM},
  pages      = {465--476},
  numpages   = {12}
}

@inproceedings{baumgartner1999confluent,
  title        = {{A Confluent Connection Calculus}},
  author       = {Baumgartner, Peter and Eisinger, Norbert and Furbach, Ulrich},
  booktitle    = {Conference on Automated Deduction (CADE)},
  pages        = {329--343},
  volume       = {1632},
  year         = {1999},
  series       = {Lecture Notes in Computer Science (LNCS)},
  organization = {Springer}
}

@inproceedings{billon1996disconnection,
  title        = {{The Disconnection Method: A Confluent Integration of Unification in the Analytic Framework}},
  author       = {Billon, Jean-Paul},
  booktitle    = {International Workshop on Theorem Proving with Analytic Tableaux and Related Methods},
  pages        = {110--126},
  year         = {1996},
  organization = {Springer}
}

@inproceedings{beckert1993delta++,
  author    = {Beckert, Bernhard
               and H{\"a}hnle, Reiner
               and Schmitt, Peter H.},
  editor    = {Gottlob, Georg
               and Leitsch, Alexander
               and Mundici, Daniele},
  title     = {{The Even More Liberalized $\delta$-Rule in Free Variable Semantic Tableaux}},
  booktitle = {Computational Logic and Proof Theory},
  year      = {1993},
  publisher = {Springer Berlin Heidelberg},
  address   = {Berlin, Heidelberg},
  pages     = {108--119},
  isbn      = {978-3-540-47943-7}
}

@inproceedings{giese1999deltaepsilon,
  author    = {Giese, Martin
               and Ahrendt, Wolfgang},
  editor    = {Murray, Neil V.},
  title     = {{Hilbert's $\epsilon$-Terms in Automated Theorem Proving}},
  booktitle = {Automated Reasoning with Analytic Tableaux and Related Methods},
  year      = {1999},
  publisher = {Springer Berlin Heidelberg},
  address   = {Berlin, Heidelberg},
  pages     = {171--185},
  isbn      = {978-3-540-48754-8}
}

@inproceedings{baaz1995delta*,
  author    = {Matthias Baaz and
               Christian G. Ferm{\"{u}}ller},
  editor    = {Peter Baumgartner and
               Reiner H{\"{a}}hnle and
               Joachim Posegga},
  title     = {{Non-Elementary Speedups between Different Versions of Tableaux}},
  booktitle = {{TABLEAUX} '95},
  series    = {Lecture Notes in Computer Science},
  volume    = {918},
  pages     = {217--230},
  publisher = {Springer},
  year      = {1995}
}

@article{hahnle1994delta+,
  author  = {Reiner H{\"{a}}hnle and
             Peter H. Schmitt},
  title   = {{The Liberalized $\delta$-Rule in Free Variable Semantic Tableaux}},
  journal = {J. Autom. Reason.},
  volume  = {13},
  number  = {2},
  pages   = {211--221},
  year    = {1994}
}

@inproceedings{cantone98delta**,
  author    = {Domenico Cantone and
               Marianna Nicolosi Asmundo},
  editor    = {Ricardo Caferra and
               Gernot Salzer},
  title     = {{A Further and Effective Liberalization of the $\delta$-Rule in Free Variable Semantic Tableaux}},
  booktitle = {Automated Deduction in Classical and Non-Classical Logics, Selected
               Papers},
  series    = {Lecture Notes in Computer Science},
  volume    = {1761},
  pages     = {109--125},
  publisher = {Springer},
  year      = {1998}
}

@inproceedings{bury2018methodB,
  author    = {Bury, Guillaume and Cruanes, Simon and Delahaye, David and
               Euvrard, Pierre-Louis},
  title     = {{An Automation-Friendly Set Theory for the B Method}},
  booktitle = {Abstract State Machines, Alloy, B, VDM, and Z (ABZ)},
  publisher = {Springer},
  series    = {Lecture Notes in Computer Science (LNCS)},
  volume    = 10817,
  pages     = {409--414},
  year      = 2018
}

@article{burel2020DMT,
  author  = {Burel, Guillaume and Bury, Guillaume and Cauderlier, Raphaël and
             Delahaye, David and Halmagrand, Pierre and Hermant, Olivier},
  title   = {{First-Order Automated Reasoning with Theories: When Deduction
             Modulo Theory Meets Practice}},
  journal = {Journal of Automated Reasoning (JAR)},
  volume  = 64,
  number  = 6,
  pages   = {1001--1050},
  year    = 2020
}

@article{dowek2003theoremprovingmodulo,
  author  = {Dowek, Gilles and Hardin, Thérèse and Kirchner, Claude},
  title   = {{Theorem Proving Modulo}},
  journal = {Journal of Automated Reasoning (JAR)},
  volume  = 31,
  number  = 1,
  pages   = {33--72},
  year    = 2003
}

@inproceedings{bonichon2004tamed,
  title        = {{TaMeD: A Tableau Method for Deduction Modulo}},
  author       = {Bonichon, Richard},
  booktitle    = {International Joint Conference on Automated Reasoning},
  pages        = {445--459},
  year         = {2004},
  organization = {Springer}
}

@inproceedings{bonichon2006tamed,
  author    = {Bonichon, Richard and Hermant, Olivier},
  title     = {{A Semantic Completeness Proof for TaMeD}},
  booktitle = {Logic for Programming, Artificial Intelligence, and Reasoning (LPAR)},
  series    = {Lecture Notes in Computer Science},
  volume    = {4246},
  pages     = {167--181},
  publisher = {Springer},
  year      = {2006}
}

@inproceedings{hermant18polarized,
  title     = {{Polarized Rewriting and Tableaux in B Set Theory}},
  author    = {Olivier Hermant},
  booktitle = {SETS@ABZ},
  year      = {2018},
  pages     = {67--72},
  series    = {CEUR Workshop Proceedings},
  volume    = {2199},
  publisher = {CEUR-WS.org},
  url       = {https://ceur-ws.org/Vol-2199/paper6.pdf}
}

@inproceedings{dowek1999hol,
  title        = {{HOL-$\lambda$$\sigma$: An Intentional First-Order Expression of Higher-Order Logic}},
  author       = {Dowek, Gilles and Hardin, Th{\'e}rese and Kirchner, Claude},
  booktitle    = {International Conference on Rewriting Techniques and Applications},
  pages        = {317--331},
  year         = {1999},
  organization = {Springer}
}

@article{dowek2003proofnormalization,
  author       = {Gilles Dowek and
                  Benjamin Werner},
  title        = {{Proof Normalization Modulo}},
  journal      = {J. Symb. Log.},
  volume       = {68},
  number       = {4},
  pages        = {1289--1316},
  year         = {2003},
  url          = {https://doi.org/10.2178/jsl/1067620188},
  doi          = {10.2178/JSL/1067620188},
  bibsource    = {dblp computer science bibliography, https://dblp.org}
}

@inproceedings{burel2011dmt,
  author    = {Burel, Guillaume},
  editor    = {Bj{\o}rner, Nikolaj
               and Sofronie-Stokkermans, Viorica},
  title     = {{Experimenting with Deduction Modulo}},
  booktitle = {Automated Deduction -- CADE-23},
  year      = {2011},
  publisher = {Springer Berlin Heidelberg},
  address   = {Berlin, Heidelberg},
  pages     = {162--176},
  isbn      = {978-3-642-22438-6}
}

@article{dowek2015deduction,
  title   = {{Deduction Modulo Theory}},
  author  = {Dowek, Gilles},
  journal = {arXiv preprint arXiv:1501.06523},
  year    = {2015}
}

@article{burel2010regaining,
  title     = {{Regaining Cut Admissibility in Deduction Modulo Using Abstract Completion}},
  author    = {Burel, Guillaume and Kirchner, Claude},
  journal   = {Information and Computation},
  volume    = {208},
  number    = {2},
  pages     = {140--164},
  year      = {2010},
  publisher = {Elsevier}
}

@inproceedings{dowek2002theory,
  title        = {{What Is a Theory?}},
  author       = {Dowek, Gilles},
  booktitle    = {STACS 2002: 19th Annual Symposium on Theoretical Aspects of Computer Science Antibes-Juan les Pins, France, March 14--16, 2002 Proceedings 19},
  pages        = {50--64},
  year         = {2002},
  organization = {Springer}
}

@book{bibel82atp,
  author    = {Wolfgang Bibel},
  title     = {{Automated Theorem Proving}},
  publisher = {Vieweg},
  year      = {1982},
  isbn      = {3528085207}
}

@article{degtyarev1998what,
  title     = {{What You Always Wanted to Know about Rigid E-Unification}},
  author    = {Degtyarev, Anatoli and Voronkov, Andrei},
  journal   = {Journal of Automated Reasoning},
  volume    = {20},
  pages     = {47--80},
  year      = {1998},
  publisher = {Springer}
}

@article{nieuwenhuis1995theorem,
  title     = {{Theorem Proving with Ordering and Equality Constrained Clauses}},
  author    = {Nieuwenhuis, Robert and Rubio, Albert},
  journal   = {Journal of Symbolic Computation},
  volume    = {19},
  number    = {4},
  pages     = {321--351},
  year      = {1995},
  publisher = {Elsevier}
}

@techreport{franssen2008implementing,
  title     = {{Implementing Rigid {E}-Unification}},
  author    = {Franssen, M. G. J.},
  year      = {2008},
  institution = {Technische Universiteit Eindhoven},
  type      = {Computer Science Reports},
  number    = {0824},
  url       = {https://pure.tue.nl/ws/files/2805442/639021.pdf}
}

@unpublished{hermant2013syntactic,
  author = {Bonichon, Richard and Hermant, Olivier},
  title  = {{A Syntactic Soundness Proof for Free-Variable Tableaux with On-the-Fly Skolemization}},
  year   = {2013},
  note   = {Unpublished manuscript}
}

@inproceedings{bury2015typeDMT,
  author    = {Bury, Guillaume and Delahaye, David and Doligez, Damien and
               Halmagrand, Pierre and Hermant, Olivier},
  editor    = {Fehnker, Ansgar and McIver, Annabelle and Sutcliffe, Geoff and
               Voronkov, Andrei},
  title     = {{Automated Deduction in the B Set Theory Using Typed Proof Search and Deduction Modulo}},
  booktitle = {Logic for Programming, Artificial Intelligence and Reasoning
               (LPAR)},
  publisher = {EasyChair},
  series    = {EPiC Series in Computing},
  volume    = 35,
  pages     = {42--58},
  year      = 2015
}

@inproceedings{blanchette2013tff1,
  author    = {Jasmin Christian Blanchette and
               Andrei Paskevich},
  title     = {{{TFF1:} The {TPTP} Typed First-Order Form with Rank-1 Polymorphism}},
  booktitle = {{CADE}},
  series    = {Lecture Notes in Computer Science},
  volume    = {7898},
  pages     = {414--420},
  publisher = {Springer},
  year      = {2013}
}

@article{hoare1978communicating,
  title     = {{Communicating Sequential Processes}},
  author    = {Hoare, Charles Antony Richard},
  journal   = {Communications of the ACM},
  volume    = {21},
  number    = {8},
  pages     = {666--677},
  year      = {1978},
  publisher = {ACM New York, NY, USA}
}

@incollection{bonacina2018parallel,
  author    = {Bonacina, Maria Paola},
  title     = {{Parallel Theorem Proving}},
  booktitle = {Handbook of Parallel Constraint Reasoning},
  publisher = {Springer},
  pages     = {179--235},
  year      = 2018
}

@book{tsoukalos2019go,
  author    = {Tsoukalos, Mihalis},
  title     = {{Mastering Go: Create Golang Production Applications Using Network Libraries, Concurrency, Machine Learning, and Advanced Data Structures}},
  publisher = {Packt Publishing Ltd.},
  edition   = {Second},
  note      = {pp. 439--463},
  year      = 2019
}

@inproceedings{LPAR2024:Generic_Deskolemization_Strategy,
  author    = {Johann Rosain and Richard Bonichon and Julie Cailler and Olivier Hermant},
  title     = {{A Generic Deskolemization Strategy}},
  booktitle = {Proceedings of 25th Conference on Logic for Programming, Artificial Intelligence and Reasoning},
  editor    = {Nikolaj Bj{\o}rner and Marijn Heule and Andrei Voronkov},
  series    = {EPiC Series in Computing},
  volume    = {100},
  pages     = {246--263},
  year      = {2024},
  publisher = {EasyChair},
  bibsource = {EasyChair, https://easychair.org},
  issn      = {2398-7340},
  url       = {https://easychair.org/publications/paper/VgpS},
  doi       = {10.29007/g1tm}
}

@inproceedings{cailler2024sc,
  title     = {{SC-TPTP: An Extension of the TPTP Derivation Format for Sequent-Based Calculus}},
  author    = {Cailler, Julie and Guilloud, Simon},
  booktitle = {9th Workshop on Practical Aspects of Automated Reasoning},
  year      = {2024},
  pages     = {37--56},
  series    = {CEUR Workshop Proceedings},
  volume    = {3717},
  publisher = {CEUR-WS.org},
  url       = {https://ceur-ws.org/Vol-3717/}
}

@book{DBLP:books/daglib/0082098,
  author       = {Melvin Fitting},
  title        = {{First-Order Logic and Automated Theorem Proving, Second Edition}},
  series       = {Graduate Texts in Computer Science},
  publisher    = {Springer},
  year         = {1996},
  url          = {https://doi.org/10.1007/978-1-4612-2360-3},
  doi          = {10.1007/978-1-4612-2360-3},
  isbn         = {978-1-4612-7515-2},
  bibsource    = {dblp computer science bibliography, https://dblp.org}
}

@InProceedings{DBLP:conf/itp/RosainC26,
  author =	{Johann Rosain and Julie Cailler},
  title =	{{TableauxRocq: A Deep Embedding of Free-Variable Tableaux in Rocq}},
  booktitle =	{The 17th International Conference on Interactive Theorem Proving ({ITP} 2026), Lisbon, Portugal, July 26-29, 2026},
  pages =	{12:1--12:22},
  series =	{Leibniz International Proceedings in Informatics (LIPIcs)},
  ISBN =	{978-3-95977-436-9},
  ISSN =	{1868-8969},
  year =	{2026},
  volume =	{382},
  editor =	{Komendantskaya, Ekaterina and Nipkow, Tobias},
  publisher =	{Schloss Dagstuhl -- Leibniz-Zentrum f{\"u}r Informatik},
  address =	{Dagstuhl, Germany},
  URL =		{https://drops.dagstuhl.de/entities/document/10.4230/LIPIcs.ITP.2026.12},
  URN =		{urn:nbn:de:0030-drops-269869},
  doi =		{10.4230/LIPIcs.ITP.2026.12},
}

@article{DBLP:journals/corr/abs-2305-10016,
  author       = {Gilles Dowek and
                  Benjamin Werner},
  title        = {{A Constructive Proof of Skolem Theorem for Constructive Logic}},
  journal      = {CoRR},
  volume       = {abs/2305.10016},
  year         = {2023},
  url          = {https://doi.org/10.48550/arXiv.2305.10016},
  doi          = {10.48550/ARXIV.2305.10016},
  eprinttype   = {arXiv},
  eprint       = {2305.10016},
  bibsource    = {dblp computer science bibliography, https://dblp.org}
}

@article{DBLP:journals/corr/abs-2305-03322,
  author       = {Gilles Dowek},
  title        = {{Skolemization in Simple Type Theory: The Logical and the Theoretical Points of View}},
  journal      = {CoRR},
  volume       = {abs/2305.03322},
  year         = {2023},
  url          = {https://doi.org/10.48550/arXiv.2305.03322},
  doi          = {10.48550/ARXIV.2305.03322},
  eprinttype   = {arXiv},
  eprint       = {2305.03322},
  bibsource    = {dblp computer science bibliography, https://dblp.org}
}

@inproceedings{hondet2020rewriting,
  author    = {Hondet, Gabriel and Blanqui, Fr{\'e}d{\'e}ric},
  title     = {{The New Rewriting Engine of Dedukti (System Description)}},
  booktitle = {5th International Conference on Formal Structures for
               Computation and Deduction (FSCD 2020)},
  editor    = {Ariola, Zena M.},
  series    = {Leibniz International Proceedings in Informatics (LIPIcs)},
  volume    = 167,
  pages     = {35:1--35:16},
  publisher = {Schloss Dagstuhl -- Leibniz-Zentrum f{\"u}r Informatik},
  year      = 2020,
  doi       = {10.4230/LIPIcs.FSCD.2020.35},
  url       = {https://drops.dagstuhl.de/entities/document/10.4230/LIPIcs.FSCD.2020.35}
}

@article{blanqui2023modular,
  author  = {Blanqui, Fr{\'e}d{\'e}ric and Dowek, Gilles and
             Grienenberger, Emilie and Hondet, Gabriel and Thir{\'e}, Fran{\c{c}}ois},
  title   = {{A Modular Construction of Type Theories}},
  journal = {Logical Methods in Computer Science},
  volume  = 19,
  number  = 1,
  pages   = {12:1--12:28},
  year    = 2023,
  doi     = {10.46298/LMCS-19(1:12)2023},
  url     = {https://lmcs.episciences.org/10959}
}

@article{nelson1980congruence,
  author  = {Nelson, Greg and Oppen, Derek C.},
  title   = {{Fast Decision Procedures Based on Congruence Closure}},
  journal = {Journal of the ACM},
  volume  = {27},
  number  = {2},
  pages   = {356--364},
  year    = {1980}
}

@phdthesis{DBLP:phd/hal/Winterhalter20,
  author       = {Th{\'{e}}o Winterhalter},
  title        = {{Formalisation and Meta-Theory of Type Theory. (Formalisation et M{\'{e}}ta-Th{\'{e}}orie
                  de la Th{\'{e}}orie des Types)}},
  school       = {University of Nantes, France},
  year         = {2020},
  url          = {https://tel.archives-ouvertes.fr/tel-05425836},
  bibsource    = {dblp computer science bibliography, https://dblp.org}
}

@article{DBLP:journals/jcss/Milner78,
  author       = {Robin Milner},
  title        = {{A Theory of Type Polymorphism in Programming}},
  journal      = {J. Comput. Syst. Sci.},
  volume       = {17},
  number       = {3},
  pages        = {348--375},
  year         = {1978},
  url          = {https://doi.org/10.1016/0022-0000(78)90014-4},
  doi          = {10.1016/0022-0000(78)90014-4},
  bibsource    = {dblp computer science bibliography, https://dblp.org}
}

@article{DBLP:journals/tams/Hindley69,
  author  = {J. Roger Hindley},
  title   = {{The Principal Type-Scheme of an Object in Combinatory Logic}},
  journal = {Transactions of the American Mathematical Society},
  volume  = {146},
  pages   = {29--60},
  year    = {1969}
}

@article{DBLP:journals/corr/abs-2001-11334,
  author       = {Marco Patrignani},
  title        = {{Why Should Anyone Use Colours? Or, Syntax Highlighting beyond Code Snippets}},
  journal      = {CoRR},
  volume       = {abs/2001.11334},
  year         = {2020},
  url          = {https://doi.org/10.48550/arXiv.2001.11334},
  doi          = {10.48550/ARXIV.2001.11334},
  eprinttype   = {arXiv},
  eprint       = {2001.11334},
  bibsource    = {dblp computer science bibliography, https://dblp.org}
}

@inproceedings{guilloud2023lisa,
  title     = {{LISA---A Modern Proof System}},
  author    = {Guilloud, Simon and Gambhir, Sankalp and Kun{\v{c}}ak, Viktor},
  booktitle = {14th International Conference on Interactive Theorem Proving},
  year      = {2023},
  pages     = {17:1--17:19},
  series    = {Leibniz International Proceedings in Informatics (LIPIcs)},
  volume    = {268},
  publisher = {Schloss Dagstuhl -- Leibniz-Zentrum f{\"u}r Informatik},
  doi       = {10.4230/LIPIcs.ITP.2023.17}
}

@misc{rocq,
  author    = {{The Rocq Development Team}},
  title     = {{The Rocq Prover}},
  month     = sep,
  year      = 2025,
  howpublished = {Zenodo},
  note      = {Software, version 9.1.0},
  doi       = {10.5281/zenodo.17473943},
  url       = {https://doi.org/10.5281/zenodo.17473943}
}

@book{nipkow2002isabelle,
  title     = {{Isabelle/HOL: A Proof Assistant for Higher-Order Logic}},
  author    = {Nipkow, Tobias and Wenzel, Markus and Paulson, Lawrence C},
  year      = {2002},
  publisher = {Springer}
}

@misc{goeland_2026_25685176,
  author       = {Cailler, Julie and
                  Rosain, Johann},
  title     = {{Goéland}},
  month     = dec,
  year      = 2026,
  howpublished = {Zenodo},
  note      = {Software},
  doi       = {10.5281/zenodo.25685177},
  url       = {https://doi.org/10.5281/zenodo.25685176}
}

\clearpage
\appendix

\section{Additional Proofs for the Typed Tableau Calculus}
\label{sec:appendix-polymorphism}

\subsection{Proof of the Adequacy Theorem}
\label{sec:proof-of-adequacy}

We wish to show the adequacy theorem between rank-1 polymorphic formulas and their
monomorphized and erased first-order version:%
\adequacy*

In order to do so, we must start by formally defining our notion of models. A first-order
interpretation \interpFol{I} for a language composed of function and predicate symbols
is constructed as follows. We start by taking a non-empty set $\mathbb{U}$ that we call the
\emph{universe}. An $n$-ary predicate symbol $P$ is interpreted as a relation
$P^{\interpFol{I}} \subseteq \mathbb{U}^n$ and an $n$-ary function symbol $f$ is interpreted as a
functional relation, $f^{\interpFol{I}} \subseteq \mathbb{U}^n \times \mathbb{U}$. Interpretation of terms and formulas
are defined as usually done, using a \emph{variable valuation} $\xi$ mapping every variable
to an element of $\mathbb{U}$:
\begin{alignat*}{2}
  \interpFol{I}[\xi](X) &\triangleq \STAR &\qquad \interpFol{I}[\xi](P(t_1, \cdots, t_n)) &\triangleq P^{\interpFol{I}}(\interpFol{I}[\xi](t_1), \cdots, \interpFol{I}[\xi](t_n)) \\
  \interpFol{I}[\xi](x) &\triangleq \xi(x) & \interpFol{I}[\xi](\neg P) &\triangleq \neg\interpFol{I}[\xi](P) \\
  \interpFol{I}[\xi](f(t_1, \cdots, t_n)) &\triangleq f^{\interpFol{I}}(\interpFol{I}[\xi](t_1), \cdots, \interpFol{I}[\xi](t_n)) & \interpFol{I}[\xi](P \star Q) &\triangleq \interpFol{I}[\xi](P) \star \interpFol{I}[\xi](Q) \quad \star \in \setof{\land, \lor, \Rightarrow, \Leftrightarrow} \\
  && \interpFol{I}[\xi](\exists x.\ P) &\triangleq \exists a \in \mathbb{U}.\ \interpFol{I}[\xi[x \mapsto a]](P) \\
  \interpFol{I}[\xi](\fol{$\top$})&\triangleq \top & \interpFol{I}[\xi](\forall x.\ P) &\triangleq \forall a \in \mathbb{U}.\ \interpFol{I}[\xi[x \mapsto a]](P) \\
  \interpFol{I}[\xi](\fol{$\bot$})&\triangleq \bot &&
\end{alignat*}
Note that we use \STAR{} for free-variable valuations, which is an arbitrary element of
$\mathbb{U}$. It always exists as $\mathbb{U}$ is inhabited. We could also ignore this case as we only work
on closed formulas, as we will see in the next proofs.

The interpretation of rank-1 polymorphic formulas, defined in~\citet[\S
3]{blanchette2013tff1} is an extension of interpretations of multi-sorted logic, and is
defined only on well-typed formulas. An interpretation \interpTff{I} for a language
composed of type constructors, function symbols and predicate symbols is built upon a
nonempty collection $\mathbb{D}$ of nonempty sets, the \emph{domains} by which we interpret our
types. The union of all domains is the universe $\mathbb{U}$. Then, an $n$-ary type constructor
$\kappa$ is interpreted as a functional relation
$\kappa^{\interpTff{I}} \subseteq \mathbb{D}^n \times \mathbb{D}$. A predicate symbol $P$ of type
$\forall \alpha_1, \ldots, \alpha_k.\ \tau_1 \times \cdots \times \tau_n \to o$ is interpreted as a relation
$P^{\interpTff{I}} \subseteq \mathbb{D}^k \times \mathbb{U}^n$, and a function symbol
$f : \forall \alpha_1, \ldots, \alpha_k. \tau_1 \times \cdots \times \tau_{n} \to \tau$ is a functional relation
$f^{\interpTff{I}} \subseteq (\mathbb{D}^k \times \mathbb{U}^n) \times \mathbb{U}$. In the rank-1 polymorphic setting, we have to
evaluate both terms and types, for which we introduce a \emph{type variable valuation}
$\theta$ and where we keep the \emph{variable valuation} $\xi$. Then, interpreting types, terms
and formulas can be done as follows:
\begin{alignat*}{2}
  \interpTff{I}[][\theta](A) &\triangleq \STAR &\qquad \interpTff{I}[\xi][\theta](P(\vec{\sigma} ; \vec{t})) &\triangleq P^{\interpTff{I}}(\interpTff{I}[][\theta](\vec{\sigma}), \interpTff{I}[\xi][\theta](\vec{t})) \\
  \interpTff{I}[][\theta](\alpha) &\triangleq \theta(\alpha) & \interpTff{I}[\xi][\theta](\neg P) &\triangleq \neg\interpTff{I}[\xi][\theta](P) \\
  \interpTff{I}[][\theta](\kappa(\sigma_1, \cdots, \sigma_n)) &\triangleq \kappa^{\interpTff{I}}(\interpTff{I}[][\theta](\sigma_1), \cdots, \interpTff{I}[][\theta](\sigma_n)) & \interpTff{I}[\xi][\theta](P \star Q) &\triangleq \interpTff{I}[\xi][\theta](P) \star \interpTff{I}[\xi][\theta](Q) \quad \star \in \setof{\land, \lor, \Rightarrow, \Leftrightarrow} \\
                         && \interpTff{I}[\xi][\theta](\exists x : \tau.\ P) &\triangleq \exists a \in \interpTff{I}[][\theta](\tau).\ \interpTff{I}[\xi[x \mapsto a]][\theta](P) \\
                         \interpTff{I}[\xi][](X) &\triangleq \STAR & \interpTff{I}[\xi][\theta](\forall x : \tau.\ P) &\triangleq \forall a \in \interpTff{I}[][\theta](\tau).\ \interpTff{I}[\xi[x \mapsto a]][\theta](P) \\
  \interpTff{I}[\xi][](x) &\triangleq \xi(x) & \interpTff{I}[\xi][\theta](\forall \alpha : \tType.\ P) &\triangleq \forall D \in \mathbb{D}.\ \interpTff{I}[\xi][\theta[\alpha \mapsto D]](P) \\
  \interpTff{I}[\xi][\theta](f(\vec{\sigma}, \vec{t})) &\triangleq f^{\interpTff{I}}(\interpTff{I}[][\theta](\vec{\sigma}), \interpTff{I}[\xi][\theta](\vec{t})) & \interpTff{I}[\xi][\theta](\tff{$\top$})&\triangleq \top \\
  &&\interpTff{I}[\xi][\theta](\tff{$\bot$})&\triangleq \bot
\end{alignat*}
Once again, we interpret (typed) free variables as a nonempty element of their respective
universes. We now define the semantic implication between closed formulas $F$ and $G$ as
follows for both systems:
\[
  F \models G \iff \forall \mathfrak{I}.\ \mathfrak{I}(F) \implies \mathfrak{I}(G).
\]
We can define the \emph{monomorphization} of an interpretation of rank-1 polymorphic
formulas, which simply uses the indexing type information inside the monomorphized
language to recover the interpretation.
\begin{definition}[Monomorphization of a Rank-1 Polymorphic Interpretation]
  Let \interpTff{I} be a rank-1 polymorphic interpretation and $\theta$ a type bound-variable
  valuation. The monomorphization $\mono{\interpTff{I}[][\theta]}$ of \interpTff{I} is a
  first-order interpretation over the monomorphized language $\mono{\Sigma}$ defined as
  follows:
  \begin{itemize}
  \item The universe $\mathbb{U}$ of $\mono{\interpTff{I}[][\theta]}$ is the universe
    $\mathbb{U}$ of \interpTff{I}.
  \item If $f$ is a function symbol, assume w.l.o.g. that $f$ is a monomorphized symbol
    $f_{\vec{\sigma}}$ (if it is not, then $\vec{\sigma}$ is simply empty). Then,
    $f_{\vec{\sigma}}^{\mono{\interpTff{I}[][\theta]}} = f^{\interpTff{I}}(\interpTff{I}^{\theta}(\vec{\sigma})) \subseteq
    \mathbb{U}^n \times \mathbb{U}$. By the fact that $f^{\interpTff{I}}$ is a functional relation, then so is
    $f_{\vec{\sigma}}^{\mono{\interpTff{I}[][\theta]}}$.
  \item If $P$ is a predicate symbol, assume w.l.o.g. that $P$ is a monomorphized symbol
    $P_{\vec{\sigma}}$ (if it is not, then $\vec{\sigma}$ is simply empty). Then,
    $P_{\vec{\sigma}}^{\mono{\interpTff{I}[][\theta]}} =
    P^{\interpTff{I}}(\interpTff{I}^{\theta}(\vec{\sigma})) \subseteq \mathbb{U}^n$. Moreover, if
    $P$ is a unary predicate $\isOfType{\tau}$, $P = \interpTff{I}[][\theta](\tau) \subseteq \mathbb{U}$.
  \end{itemize}
\end{definition}
Conversely, we can freely embed a first-order interpretation to a rank-1 polymorphic one
by sending every type to the single domain $\mathbb{U}$.
\begin{definition}[Lifting of a First-Order Interpretation]
  Let \interpFol{I} be a first-order interpretation. The lifting
  $(\lift{\interpFol{I}})$ of $\interpFol{I}$ is a rank-1 polymorphic interpretation and
  is defined as follows:
  \begin{itemize}
  \item $\mathbb{D} = \setof{(\mathbb{U}, a) \mid a \in \mathbb{U}}$.
    $\mathbb{D}$ is a non-empty collection of non-empty sets as $\mathbb{U}$ is not empty. As domains are
    simply pointed sets, a domain can be deduced from a single point of $\mathbb{U}$, and
    conversely. The interpretation of $b \in D$ for $D \in \mathbb{D}$ is then $b \in \pi_1(D)$.
  \item If $T$ is an $n$-ary type constructor, then
    $T^{\lift{\interpFol{I}}} = (\vec{D} : \mathbb{D}^n) \mapsto (\mathbb{U}, T_f^{\interpFol{I}}(\overrightarrow{\pi_2(D)}))$.
  \item If
    $f : \forall \alpha_1, \ldots, \alpha_k.\ \tau_1 \times \cdots \times \tau_n \to \tau$, then
    $f^{\lift{\interpFol{I}}} = (\vec{D} : \mathbb{D}^k) \mapsto f^{\interpFol{I}}(\overrightarrow{\pi_2(D)})$.
    As $f^{\interpFol{I}}$ is a functional relation, $f^{\lift{\interpFol{I}}}$ is also a functional relation.
  \item If
    $P : \forall \alpha_1, \ldots, \alpha_k.\ \tau_1 \times \cdots \times \tau_n \to o$, then
    $P^{\lift{\interpFol{I}}} = (\vec{D} : \mathbb{D}^k) \mapsto P^{\interpFol{I}}(\overrightarrow{\pi_2(D)})$.
  \end{itemize}
\end{definition}
The interpretation of terms between a monomorphized interpretation and the original one
coincide. This is also the case for lifted interpretations.
\begin{lemma}\label{lem:mono-interp-natural}
  If \tff{t} is a closed rank-1 polymorphic term such that
  $\wfterm{\Sigma}{\Gamma}{\tff{t}}{\tau}$ and \interpTff{I} is a rank-1 polymorphic interpretation,
  then for every $\xi$ and $\theta$, $\interpTff{I}_{\xi}^{\theta}(\tff{t}) = \mono{\interpTff{I}[][\theta]}_{\xi}(\mono{\tff{t}})$.
\end{lemma}
\begin{proof}
  By induction on \tff{t}. There are 2 cases: as \tff{t} is closed, it cannot be a
  free variable.\footnote{The closure condition is important here: even though the
    evaluation of a free variable is defined similarly, the \STAR{} that is referred to is
    not the same---in the rank-1 polymorphic case, it is the chosen element of the non-empty
    domain which types the free variable, while in the first-order case, it is the chosen
    element of the non-empty universe. These do not coincide in general.}

  \paragraph{Case \tff{t} is a bound variable.}
  $\interpTff{I}_{\xi}^{\theta}(x) = \xi(x) = \mono{\interpTff{I}}_{\xi}(\mono{x})$. As
  $\mathbb{D}_k \subseteq \mathbb{U}$, the valuation $\xi(x)$ is also valid in the first-order case.

  \paragraph{Case \tff{t} is $f(\vec{\sigma}, \vec{t})$.} The induction hypothesis gives
  $\interpTff{I}[\xi][\theta](\vec{t}) = \mono{\interpTff{I}[][\theta]}_{\xi}(\mono{\vec{t}})$. Then,
  \begin{align*}
    \interpTff{I}_{\xi}^{\theta}(f(\vec{\sigma}, \vec{t})) &= f^{\interpTff{I}}(\interpTff{I}[][\theta](\vec{\sigma}), \interpTff{I}[\xi][\theta](\vec{t})) \\
                                               &= f^{\interpTff{I}}(\interpTff{I}[][\theta](\vec{\sigma}))(\interpTff{I}[\xi][\theta](\vec{t})) \\
                                               &= f^{\interpTff{I}}(\interpTff{I}[][\theta](\vec{\sigma}))(\mono{\interpTff{I}[][\theta]}_{\xi}(\mono{\vec{t}})) \\
                                               &= f_{\vec{\sigma}}^{\mono{\interpTff{I}[][\theta]}}(\mono{\interpTff{I}[][\theta]}_{\xi}(\mono{\vec{t}})) \\
    &= \mono{\interpTff{I}[][\theta]}_{\xi}(\mono{f(\vec{\sigma}, \vec{t})})
  \end{align*}
\end{proof}
\begin{lemma}\label{lem:lift-interp-natural-ty}
  If $\tau$ is a closed atomic type such that
  $\wfterm{\Sigma}{\Gamma}{\tau}{\tType}$ and \interpFol{I} is a first-order interpretation, then for
  every $\xi$, $\theta$ and $\theta'$, if $\theta'(\alpha) = (\mathbb{U}, \xi(\theta(\alpha)))$ then
  $(\mathbb{U}, \interpFol{I}[\xi](\erasure{\tau})) = (\lift{\interpFol{I}})_{\xi}^{\theta'}(\tau)$.
\end{lemma}
\begin{proof}
  By induction on $\tau$; there are 2 cases as $\tau$ is closed.

  \paragraph{Case $\tau$ is a bound variable.}
  \begin{align*}
    (\mathbb{U}, \interpFol{I}[\xi](\erasure{\alpha})) &= (\mathbb{U}, \interpFol{I}[\xi](\theta(\alpha))) \\
                                       &= (\mathbb{U}, \xi(\theta(\alpha))) \\
                                       &= \theta'(\alpha) \\
                                       &= (\lift{\interpFol{I}})_{\xi}^{\theta'}(\alpha)
  \end{align*}

  \paragraph{Case $\tau = T(\tau_1, \ldots, \tau_n)$.}
  \begin{align*}
    (\mathbb{U}, \interpFol{I}[\xi](\erasure{T(\tau_1, \ldots, \tau_n)})) &= (\mathbb{U}, \interpFol{I}[\xi](T_f(\interpFol{I}[\xi](\erasure{\tau_1}), \ldots, \interpFol{I}[\xi](\erasure{\tau_n})))) \\
                                                    &= (\mathbb{U}, T_f^{\interpFol{I}}(\interpFol{I}[\xi](\erasure{\tau_1}), \ldots, \interpFol{I}[\xi](\erasure{\tau_n}))) \\
                                                    &= (\mathbb{U}, T_f^{\interpFol{I}}(\pi_2(\mathbb{U}, \interpFol{I}[\xi](\erasure{\tau_1})), \ldots, \pi_2(\mathbb{U}, \interpFol{I}[\xi](\erasure{\tau_n})))) \\
                                                    &= (\mathbb{U}, T_f^{\interpFol{I}}(\pi_2((\lift{\interpFol{I}})_{\xi}^{\theta'}(\tau_1)), \ldots, \pi_2((\lift{\interpFol{I}})_{\xi}^{\theta'}(\tau_n)))) \\
                                                    &= T^{\lift{\interpFol{I}}}(\lift{\interpFol{I}}_{\xi}^{\theta'}(\tau_1), \ldots, \lift{\interpFol{I}}_{\xi}^{\theta'}(\tau_n)) \\
    &= (\lift{\interpFol{I}})_{\xi}^{\theta'}(T(\tau_1, \ldots, \tau_n))
  \end{align*}
\end{proof}

\begin{lemma}\label{lem:lift-interp-natural}
  If \tff{t} is a closed rank-1 polymorphic term such that
  $\wfterm{\Sigma}{\Gamma}{\tff{t}}{\tau}$ and \interpFol{I} is a first-order interpretation, then for
  every $\xi$, $\theta$ and $\theta'$ such that $\theta'(\alpha) = (\mathbb{U}, \xi(\theta(\alpha)))$,
  $\interpFol{I}[\xi](\erasure{\tff{t}}) = (\lift{\interpFol{I}})_{\xi}^{\theta'}(\tff{t})$.
\end{lemma}
\begin{proof}
  There are 2 cases.

  \paragraph{Case \tff{t} is a bound variable.}
  $\interpFol{I}_{\xi}(\erasure{x}) = \interpFol{I}_{\xi}(x) = \xi(x) =
  (\lift{\interpFol{I}})_{\xi}^{\theta'}(x)$.

  \paragraph{Case \tff{t} is $f(\vec{\sigma}, \vec{t})$.} By induction hypothesis,
  $\interpFol{I}_{\xi}(\erasure{\vec{t}}) =
  (\lift{\interpFol{I}})_{\xi}^{\theta'}(\vec{t})$. Moreover, by
  \cref{lem:lift-interp-natural-ty},
  $(\mathbb{U}, \interpFol{I}[\xi](\erasure{\sigma_i})) = (\lift{\interpFol{I}})_{\xi}^{\theta'}(\sigma_i)$. Hence:
  \begin{align*}
    f^{\lift{\interpFol{I}}}(\vec{\sigma}, \vec{t}) &= f^{\interpFol{I}}(\overrightarrow{\pi_2((\lift{\interpFol{I}})_{\xi}^{\theta'}(\sigma))}, (\lift{\interpFol{I}})_{\xi}^{\theta'}(\vec{t})) \\
    &= f^{\interpFol{I}}(\overrightarrow{\pi_2((\mathbb{U}, \interpFol{I}[\xi](\erasure{\sigma})))}, \interpFol{I}_{\xi}(\erasure{\vec{t}})) \\
    &= f^{\interpFol{I}}(\interpFol{I}[\xi](\erasure{\vec{\sigma}}), \interpFol{I}_{\xi}(\erasure{\vec{t}})) \\
    &= \interpFol{I}[\xi](\erasure{f(\vec{\sigma}, \vec{t})})
  \end{align*}
\end{proof}

Then, we can show that the valuation on monomorphized interpretations and on lifted
interpretation correspond to the original one.
\begin{lemma}\label{lem:interp-iff}
  If \tff{F} is a closed rank-1 polymorphic formula and $\wfterm{\Sigma}{\cdot}{\tff{F}}{o}$, then:
  \begin{itemize}
  \item If \interpTff{I} is a rank-1 polymorphic interpretation, $\xi$ a bound-variable
    valuation, $\theta$ type-variable valuations and $\Theta$ a non-empty map of bound type
    variables to types, such that
    $\theta(\alpha) \in \setof{\interpTff{I}[\xi][\theta](\tau) \mid \tau \in \Theta(\alpha)}$, then
    $\interpTff{I}[\xi][\theta](\tff{F})$ implies
    $\mono{\interpTff{I}[][\theta]}_{\xi}(\mono{\tff{F}}[\Theta][\theta])$; and
  \item If \interpFol{I} is a first-order interpretation, $\xi$ a bound-variable valuation,
    $\theta$ maps type bound variables to term bound variables and $\theta'$ a type-variable
    valuation such that $(\mathbb{U}, \xi(\theta(\alpha))) = \theta'(\alpha)$, then
    $\interpFol{I}[\xi](\erasure{\tff{F}}) = (\lift{\interpFol{I}})_{\xi}^{\theta'}(\tff{F})$.
  \end{itemize}
\end{lemma}

\begin{proof}
  By induction of \tff{F}.

  \paragraph{Case \tff{F} is $\bot$ or $\top$.} This is trivially true.

  \paragraph{Case \tff{F} is $P(\vec{\sigma}, \vec{t})$.}
  By inversion on the typing hypothesis, every term in $\vec{t}$ is well typed, and of
  type $\rho(\tau_i)$. Moreover, as \tff{F} is closed, every term of $\vec{t}$ is also closed.
  Let $\Theta := \setof{\alpha \mapsto \setof{\theta(\alpha)}}$.

  By \cref{lem:mono-interp-natural}, we have the following equation steps:
  \begin{align*}
    \mono{\interpTff{I}[][\theta]}_{\xi}(\mono{P(\vec{\sigma},\vec{t})}[\Theta][\theta]) &= \mono{\interpTff{I}[][\theta]}_{\xi}(P_{\theta(\vec{\sigma})}(\mono{\vec{t}}[\Theta][\theta])) \\
                                                             &= P^{\interpTff{I}}(\interpTff{I}^{\theta}(\vec{\sigma}), \mono{\interpTff{I}[][\theta]}(\mono{\vec{t}}[\Theta][\theta])) \\
                                                              &= P^{\interpTff{I}}(\interpTff{I}^{\theta}(\vec{\sigma}), \interpTff{I}[\xi][\theta](\vec{t})) \\
    &= \interpTff{I}[\xi][\theta](P(\vec{\sigma}, \vec{t})).
  \end{align*}
  which concludes the first part of this case.

  Then, By \cref{lem:lift-interp-natural,lem:lift-interp-natural-ty}, we get the following
  equation steps:
  \begin{align*}
    P^{\lift{\interpFol{I}}}(\vec{\sigma}, \vec{t}) &= P^{\interpFol{I}}(\overrightarrow{\pi_2((\lift{\interpFol{I}})_{\xi}^{\theta'}(\sigma))}, (\lift{\interpFol{I}})_{\xi}^{\theta'}(\vec{t})) \\
    &= P^{\interpFol{I}}(\overrightarrow{\pi_2((\mathbb{U}, \interpFol{I}[\xi](\erasure{\sigma})))}, \interpFol{I}_{\xi}(\erasure{\vec{t}})) \\
    &= P^{\interpFol{I}}(\interpFol{I}[\xi](\erasure{\vec{\sigma}}), \interpFol{I}_{\xi}(\erasure{\vec{t}})) \\
    &= \interpFol{I}[\xi](\erasure{P(\vec{\sigma}, \vec{t})})
  \end{align*}
  which concludes the second part of this case.

  \paragraph{Case \tff{F} is $\neg \tff{G}$.} As, by definition,
  $\interpTff{I}[\xi][\theta](\neg
  \tff{$\phi$}) = \neg \interpTff{I}[\xi][\theta](\tff{$\phi$})$ and
  $\interpFol{I}[\xi](\neg \fol{$\phi$}) = \neg \interpFol{I}[\xi](\fol{$\phi$})$, and \tff{G} is closed
  and well-typed by inversion, it suffices to apply the induction hypotheses to conclude
  this case.

  \paragraph{Case \tff{F} is \tff{$F_1$}~$\star$~\tff{$F_2$}.} \tff{$F_1$} and \tff{$F_2$} are
  closed and well-typed by inversion. Hence, like in the previous case, it suffices to
  apply the induction hypotheses.

  \paragraph{Case \tff{F} is $\beta (x : \tau).\ \tff{G}$.}
  Again, $\tff{G}$ is closed and well-typed by inversion. Consequently, the induction
  hypotheses hold on $\tff{G}$. To prove these cases, we rely on the precise
  interpretation of the $\isOfType{\tau}$ predicate in the monomorphized interpretation:
  \begin{align*}
    \mono{\interpTff{I}[][\theta]}_{\xi}(\mono{\beta (x : \tau).\ \tff{G}}[\Theta][\theta]) &= \mono{\interpTff{I}[][\theta]}_{\xi}(\beta x.\ \isOfType{\theta(\tau)}(x) \star \mono{\tff{G}}[\Theta][\theta]) & \star \in \setof{\land, \Rightarrow}\\
                                                             &= \beta a \in \mathbb{U}.\ \mono{\interpTff{I}[][\theta]}_{\xi[x \mapsto a]}(\isOfType{\theta(\tau)}(x)) \star \mono{\interpTff{I}[][\theta]}_{\xi[x \mapsto a]}(\mono{\tff{G}}[\Theta][\theta]) \\
                                                             &= \beta a \in \mathbb{U}.\ a \in \interpTff{I}[][\theta](\tau) \star \mono{\interpTff{I}[][\theta]}_{\xi[x \mapsto a]}(\mono{\tff{G}}[\Theta][\theta]) \\
&= \beta a \in \interpTff{I}[][\theta](\tau).\  \mono{\interpTff{I}[][\theta]}_{\xi[x \mapsto a]}(\mono{\tff{G}}[\Theta][\theta]) \\
                                                             &\Longleftarrow \beta a \in \interpTff{I}[][\theta](\tau).\ \interpTff{I}[\xi[x \mapsto a]][\theta](\tff{G}) \\
    &= \interpTff{I}[\xi][\theta](\beta (x : \tau).\ \tff{G}).
  \end{align*}

  For the second point:
  \begin{align*}
    \interpFol{I}[\xi](\erasure{\beta (x : \tau).\ \tff{G}}) &= \interpFol{I}[\xi](\beta x.\ \erasure{\tff{G}}) \\
                                                   &= \beta a \in \mathbb{U}.\ \interpFol{I}[\xi[x \mapsto
                                                     a]](\erasure{\tff{G}})
  \end{align*}
  As $x$ is not a type bound variable, $\xi[x \mapsto a](\theta(\alpha)) = \theta'(\alpha)$; hence:
  \[
    \beta a \in \mathbb{U}.\ \interpFol{I}[\xi[x \mapsto a]](\erasure{\tff{G}}) = \beta a \in \mathbb{U}.\ (\lift{\interpFol{I}})_{\xi[x \mapsto a]}^{\theta'}(\tff{G})
  \]
  Moreover, as whatever $D \in \mathbb{D}$ corresponds to, $D = (\mathbb{U}, a')$, $a \in \pi_1(D)$. Thus:
  \[
    \beta a \in \mathbb{U}.\ (\lift{\interpFol{I}})_{\xi[x \mapsto a]}^{\theta'}(\tff{G}) = \beta a \in \pi_1((\lift{\interpFol{I}})_{\xi[x \mapsto a]}^{\theta'}(\tau)).\ (\lift{\interpFol{I}})_{\xi[x \mapsto a]}^{\theta'}(\tff{G}) =
    (\lift{\interpFol{I}})_{\xi}^{\theta'}(\beta (x : \tau).\ \tff{G}).
  \]

  \paragraph{Case \tff{F} is $\forall (\alpha : \tType).\ \tff{G}$.} For every closed type
  $\tau$, $\tff{G}$ is also closed and by inversion on the typing hypothesis, it is
  well-typed. Let $\rho$ be a function that chooses a type given $D \in \mathbb{D}$.

  \begin{align*}
    \interpTff{I}[\xi][\theta](\forall (\alpha : \tType).\ \tff{G}) &= \forall D \in \mathbb{D}.\ \interpTff{I}[\xi][\theta[\alpha \mapsto D]](\tff{G}) \\
                                                 &\implies \bigwedge_{D \in \mathbb{D}' \subseteq_{\mathrm{fin}} \mathbb{D}} \interpTff{I}[\xi][\theta[\alpha \mapsto D]](\tff{G}) \\
                                                 &= \bigwedge_{\tau \in \Theta(\alpha)} \interpTff{I}[\xi][\theta[\alpha \mapsto \interpTff{I}[\xi][\theta](\tau)]](\tff{G}) & \text{by hypothesis that}~\theta(\alpha) \in \setof{\interpTff{I}[\theta][\xi](\tau) \mid \tau \in \Theta(\alpha)} \\
                                                 &\implies \bigwedge_{\tau \in \Theta(\alpha)} \mono{\interpTff{I}[][\theta[\alpha \mapsto \interpTff{I}[\xi][\theta](\tau)]]}_{\xi}(\mono{\tff{G}}[\Theta][\theta[\alpha \mapsto \interpTff{I}[\xi][\theta](\tau)]]) \\
    &= \mono{\interpTff{I}[][\theta]}_{\xi}(\mono{\forall(\alpha : \tType).\ \tff{G}}[\Theta][\theta])
  \end{align*}

  For the second point, we have the following equation steps:
  \begin{align*}
    \interpFol{I}[\xi](\erasure{\forall (\alpha : \tType).\ \tff{G}}) &= \interpFol{I}[\xi](\forall x.\ \erasure{\tff{G}}[\theta[\alpha \mapsto x]]) \\
                                                        &= \forall b \in \mathbb{U}.\ \interpFol{I}[\xi[x \mapsto b]](\erasure{\tff{G}}[\theta[\alpha \mapsto x]]) \\
                                                        &= \forall b \in \mathbb{U}.\ (\lift{\interpFol{I}})_{\xi}^{\theta'[\alpha \mapsto (\mathbb{U}, b)]}(\tff{G}) & \text{as}~(\mathbb{U}, \xi(\theta(\alpha))) = (\mathbb{U}, \xi(x)) = (\mathbb{U}, b) = \theta'(\alpha)\\
                                                        &= \forall D \in \mathbb{D}.\ (\lift{\interpFol{I}})_{\xi}^{\theta'[\alpha \mapsto D]}(\tff{G}) & \text{as}~\pi_2(\mathbb{D}) = \mathbb{U}\\
    &= (\lift{\interpFol{I}})_{\xi}^{\theta'}(\forall (\alpha : \tType).\ \tff{G})
  \end{align*}
\end{proof}

The adequacy theorem then becomes a simple corollary of the previous lemma.
\adequacy*
\begin{proof}
  Let \tff{F} be a (bound and free-variable) closed well-typed rank-1 polymorphic
  formula. If $\mono{\tff{F}}$~\fol{$\models \bot$}, we have to show that
  $\interpTff{I}[\xi][\theta](\tff{F})$ is false, where \interpTff{I} is a rank-1 polymorphic
  interpretation, $\xi$ is a bound-variable valuation and $\theta$ is a type-variable
  valuation. But by contraposition of \cref{lem:interp-iff}, this is the case as long as
  $\mono{\interpTff{I}[][\theta]}_{\xi}(\mono{\tff{F}})$ is false and we give a non-empty
  $\Theta$. The former is the case by assumption, and the latter is done by adding all ground
  types of a sufficiently large depth to $\Theta(\alpha)$; for every $\alpha$ bound variable appearing in
  \tff{F} and in the domain of $\theta$.

  If \tff{F~$\models \bot$}, we have to prove that, given a first-order interpretation
  \interpFol{I} and a bound-variable valuation $\xi$,
  $\interpFol{I}[\xi](\erasure{\tff{F}})$ is false for some $\theta$. Here, as \tff{F} is closed,
  we can set $\theta$ to be the empty valuation. Moreover, we can also ignore the
  bound-variable valuation $\xi$ and set it to be empty. Then, by contraposition of
  \cref{lem:interp-iff}, we know that this is the case as long as
  $(\lift{\interpFol{I}})_{\xi}^{\theta'}(\tff{F})$ is false, for
  $\theta'$ the empty valuation, which is the case by assumption.
\end{proof}

\subsection{Additional Proofs for the Soundness Theorem}
\label{sec:additional-proofs-soundness}

The goal of this section is to show the result that implies soundness, \ie{}
\translationToMono*

Actually, we are going to show a slightly weaker version of this statement; but on which
the adequacy still holds.\footnote{This is a trivial extension of \cref{lem:interp-iff}, see \cref{lem:trivial-ext-adequacy}.}
Given a type-and-term substitution $\rho$, we denote
$\rho = \rho_{\tType} \cup \rho_{\tau}$ where $\rho_{\tType}$ is the part of the substitution over free type
variables and $\rho_{\tau}$ is the part of the substitution over free first-order
variables. Then, we build the \emph{typing context} of $\mono{\tff{F}}[\rho_{\tType}]$ as
follows:
\[
  \Gamma \triangleq \setof{\isOfType{\rho(\tau)}(\rho(X)) \mid X_{\tau} \in \mathrm{dom}(\rho_{\tau})}
\]
Actually, considering $\rho$ in its context, \ie{} originating from a closed type tableau, we
take the convention that every free variable appearing in the tableau that do not get
replaced are mapped to themselves in $\rho$. Note that we see $\rho_{\tType}$ as a mapping from
bound variables to set of types---by unicity of free variables, it is easy to know which
formula (re)introduced it; and thus which bound variable it corresponds to. Moreover,
here, we suppose w.l.o.g. that $\rho$ maps open types to closed types; if this is not the
case, we can easily update $\rho$ to do so while leaving it valid.

We are ready to translate a closed typed tableau $(T, \rho)$ of \tff{F} to a first-order
tableau for $\Gamma \cup \setof{\mono{\tff{F}}[\rho_{\tType}]}$. We write the translation as a
rewriting system, mapping a typed tableau $T$ to a first-order one.

\begin{align*}
  \AXC{} \RLm{\odot_{\bot}} \UIC{\tff{$\bot$}} \DisplayProof \qquad &\longrightarrow\qquad
  \AXC{} \RLm{\odot_{\bot}} \UIC{\fol{$\bot$}} \DisplayProof \\
  \AXC{} \RLm{\odot_{\neg\top}} \UIC{\tff{$\neg\top$}} \DisplayProof \qquad &\longrightarrow\qquad
  \AXC{} \RLm{\odot_{\neg\top}} \UIC{\fol{$\neg\top$}} \DisplayProof \\
  \AXC{} \RLm{\odot_{\rho}, \tff{F}\rho = \tff{G}\rho} \UICm{\neg\tff{F}, \tff{G}} \DisplayProof \qquad &\longrightarrow\qquad
  \AXC{} \RLm{\odot_{\rho}, \mono{\tff{F}}[\rho_{\tType}]\rho_{\tau} = \mono{\tff{G}}[\rho_{\tType}]\rho_{\tau}} \UICm{\neg\mono{\tff{F}}[\rho_{\tType}], \mono{\tff{G}}[\rho_{\tType}]} \DisplayProof \\
  \AXCm{T} \RLm{\alpha_{\neg\neg}} \UICm{\neg\neg\tff{F}} \DisplayProof \qquad &\longrightarrow\qquad
  \AXCm{T} \RLm{\alpha_{\neg\neg}} \UICm{\neg\neg\mono{\tff{F}}[\rho_{\tType}]} \DisplayProof \\
  \AXCm{T} \RLm{\alpha_{\land}} \UICm{\tff{F} \land \tff{G}} \DisplayProof \qquad &\longrightarrow\qquad
  \AXCm{T} \RLm{\alpha_{\land}} \UICm{\mono{\tff{F}}[\rho_{\tType}] \land \mono{\tff{G}}[\rho_{\tType}]} \DisplayProof \\
  \AXCm{T} \RLm{\alpha_{\neg\lor}} \UICm{\neg(\tff{F} \lor \tff{G})} \DisplayProof \qquad &\longrightarrow\qquad
  \AXCm{T} \RLm{\alpha_{\neg\lor}} \UICm{\neg(\mono{\tff{F}}[\rho_{\tType}] \lor \mono{\tff{G}}[\rho_{\tType}])} \DisplayProof \\
  \AXCm{T} \RLm{\alpha_{\neg\Rightarrow}} \UICm{\neg(\tff{F} \Rightarrow \tff{G})} \DisplayProof \qquad &\longrightarrow\qquad
  \AXCm{T} \RLm{\alpha_{\neg\Rightarrow}} \UICm{\neg(\mono{\tff{F}}[\rho_{\tType}] \Rightarrow \mono{\tff{G}}[\rho_{\tType}])} \DisplayProof \\
  \AXCm{T_1} \AXCm{T_2} \RLm{\beta_{\lor}} \BICm{\tff{F} \lor \tff{G}} \DisplayProof \qquad &\longrightarrow\qquad
  \AXCm{T_1} \AXCm{T_2} \RLm{\beta_{\lor}} \BICm{\mono{\tff{F}}[\rho_{\tType}] \lor \mono{\tff{G}}[\rho_{\tType}]} \DisplayProof \\
  \AXCm{T_1} \AXCm{T_2} \RLm{\beta_{\Rightarrow}} \BICm{\tff{F} \Rightarrow \tff{G}} \DisplayProof \qquad &\longrightarrow\qquad
  \AXCm{T_1} \AXCm{T_2} \RLm{\beta_{\Rightarrow}} \BICm{\mono{\tff{F}}[\rho_{\tType}] \Rightarrow \mono{\tff{G}}[\rho_{\tType}]} \DisplayProof \\
  \AXCm{T_1} \AXCm{T_2} \RLm{\beta_{\neg\land}} \BICm{\neg(\tff{F} \land \tff{G})} \DisplayProof \qquad &\longrightarrow\qquad
  \AXCm{T_1} \AXCm{T_2} \RLm{\beta_{\neg\land}} \BICm{\neg(\mono{\tff{F}}[\rho_{\tType}] \land \mono{\tff{G}}[\rho_{\tType}])} \DisplayProof \\
  \AXCm{T_1} \AXCm{T_2} \RLm{\beta_{\Leftrightarrow}} \BICm{\tff{F} \Leftrightarrow \tff{G}} \DisplayProof \qquad &\longrightarrow\qquad
  \AXCm{T_1} \AXCm{T_2} \RLm{\beta_{\Leftrightarrow}} \BICm{\mono{\tff{F}}[\rho_{\tType}] \Leftrightarrow \mono{\tff{G}}[\rho_{\tType}]} \DisplayProof \\
  \AXCm{T_1} \AXCm{T_2} \RLm{\beta_{\neg\Leftrightarrow}} \BICm{\neg(\tff{F} \Leftrightarrow \tff{G})} \DisplayProof \qquad &\longrightarrow\qquad
  \AXCm{T_1} \AXCm{T_2} \RLm{\beta_{\neg\Leftrightarrow}} \BICm{\neg(\mono{\tff{F}}[\rho_{\tType}] \Leftrightarrow \mono{\tff{G}}[\rho_{\tType}])} \DisplayProof \\
  \AXCm{T} \RLm{\delta_{\exists}} \UICm{\exists (x : \tau).\ \tff{F}} \DisplayProof \qquad &\longrightarrow\qquad
  \AXCm{T} \UICm{\isOfType{\tau}(sko(X_1, \ldots, X_n)), \mono{\tff{F}}[\rho_{\tType}]} \RLm{\alpha_{\land}} \UICm{\isOfType{\tau}(sko(X_1, \ldots, X_n)) \land \mono{\tff{F}}[\rho_{\tType}]} \RLm{\delta_{\exists}} \UICm{\exists x.\ \isOfType{\tau}(sko(X_1, \ldots, X_n)) \land \mono{\tff{F}}[\rho_{\tType}]} \DisplayProof \\
  \AXCm{T} \RLm{\delta_{\neg\forall}} \UICm{\neg \forall (x : \tau).\ \tff{F}} \DisplayProof \qquad &\longrightarrow\qquad
  \AXCm{T} \UICm{\isOfType{\tau}(sko(X_1, \ldots, X_n))} \RLm{\alpha_{\neg\neg}} \UICm{\neg\neg\isOfType{\tau}(sko(X_1, \ldots, X_n)), \mono{\tff{F}}[\rho_{\tType}]} \RLm{\alpha_{\neg\Rightarrow}} \UICm{\neg(\isOfType{\tau}(sko(X_1, \ldots, X_n)) \Rightarrow \mono{\tff{F}}[\rho_{\tType}])} \RLm{\delta_{\neg\forall}} \UICm{\neg \forall x.\ \isOfType{\tau}(x) \Rightarrow \mono{\tff{F}}[\rho_{\tType}]} \DisplayProof \\
  \AXCm{T} \RLm{\gamma_{\forall}} \UICm{\forall (x : \tau).\ \tff{F}} \DisplayProof \qquad &\longrightarrow\qquad
  \AXCm{} \RLm{\odot_{\rho}} \UICm{\neg\isOfType{\tau}(X), \isOfType{\tau}(\rho_{\tau}(X))} \AXCm{T} \UICm{\mono{\tff{F}}[\rho_{\tType}]} \RLm{\beta_{\Rightarrow}} \BICm{\isOfType{\tau}(X) \Rightarrow \mono{\tff{F}}[\rho_{\tType}]} \RLm{\gamma_{\forall}} \UICm{\forall x.\ \isOfType{\tau}(x) \Rightarrow \mono{\tff{F}}[\rho_{\tType}]} \DisplayProof \\
  \AXCm{T} \RLm{\gamma_{\neg\exists}} \UICm{\neg \exists (x : \tau).\ \tff{F}} \DisplayProof \qquad &\longrightarrow\qquad
                                                                         \AXCm{} \RLm{\odot_{\rho}} \UICm{\neg\isOfType{\tau}(X), \isOfType{\tau}(\rho_{\tau}(X))} \AXCm{T} \UICm{\mono{\tff{F}}[\rho_{\tType}]} \RLm{\beta_{\neg\land}} \BICm{\neg(\isOfType{\tau}(X) \land \mono{\tff{F}}[\rho_{\tType}])} \RLm{\gamma_{\neg\exists}} \UICm{\neg \exists x.\ \isOfType{\tau}(x) \land \mono{\tff{F}}[\rho_{\tType}]} \DisplayProof \\
  \AXCm{T} \RLm{\delta_{\neg\forall_{\tType}}} \UICm{\neg\forall (\alpha : \tType).\ \tff{F}}\DisplayProof \qquad&\longrightarrow \qquad
  \AXCm{T[\alpha \mapsto \sigma_0]} \UICm{\neg\mono{\tff{F}[\alpha \mapsto \sigma_0]}[\rho_{\tType}]} \AXCm{T[\alpha \mapsto \sigma_1]} \UICm{\neg\mono{\tff{F}[\alpha \mapsto \sigma_1]}[\rho_{\tType}]} \AXCm{\cdots} \AXCm{T[\alpha \mapsto \sigma_k]} \UICm{\neg\mono{\tff{F}[\alpha \mapsto \sigma_k]}[\rho_{\tType}]} \RLm{\beta_{\neg\wedge}}\QICm{\neg\bigwedge_{\sigma \in \rho_{\tType}(\alpha)} \mono{\tff{F}[\alpha \mapsto \sigma]}[\rho_{\tType}]} \DisplayProof \\
  \AXCm{T} \RLm{\gamma_{\forall_{\tType}}} \UICm{\forall (\alpha : \tType).\ \tff{F}}\DisplayProof \qquad&\longrightarrow \qquad
  \AXCm{T} \UICm{\mono{\tff{F}[\alpha \mapsto \sigma_0]}[\rho_{\tType}], \mono{\tff{F}[\alpha \mapsto \sigma_1]}[\rho_{\tType}], \cdots, \mono{\tff{F}[\alpha \mapsto \sigma_k]}[\rho_{\tType}]} \RLm{\alpha_{\wedge}} \UICm{\bigwedge_{\sigma \in \rho_{\tType}(\alpha)} \mono{\tff{F}[\alpha \mapsto \sigma]}[\rho_{\tType}]} \DisplayProof
\end{align*}

\begin{lemma}\label{lem:translationToMono-valid}
  The algorithm described by the rules above for an empty typed-variable valuation yield a
  valid closed tableau for $\Gamma \cup \setof{\mono{\tff{F}}}$.
\end{lemma}

\begin{proof}
  There are two main concerns to be addressed here: (i) rules are applied on formulas that
  are in the branch, and (ii) each closure rule is indeed a valid one.

  We proceed to show both of those properties by induction on the tableau.

  \paragraph{Case: closure rules.} In the trivial closure cases,
  $\mono{\tff{$\bot$}} = \fol{$\bot$}$ and $\mono{\tff{$\neg\top$}} = \fol{$\neg\top$}$; and the closure of
  the branch is preserved. In the closure-by-substitution case, we have \tff{F} =
  $P(\vec{\sigma}, \vec{t})$ and \tff{G} = $\neg P(\vec{\sigma'}, \vec{t'})$. The monomorphization over
  $\rho_{\tType}$ transforms these literals to:
  \[
    \mono{P(\vec{\sigma}, \vec{t})}[\rho_{\tType}] = P_{\vec{\sigma}}(\mono{\vec{t}}[\rho_{\tType}]) \quad \text{and} \quad \mono{\neg P(\vec{\sigma'}, \vec{t'})} = \neg P_{\vec{\sigma'}}(\mono{\vec{t}}[\rho_{\tType}]).
  \]
  Because $\vec{\sigma}$ and $\vec{\sigma'}$ are both instantiated by $\rho_{\tType}$ at some point, and
  $\rho_{\tType}$ unifies the type free variables, it suffices to show that
  $\rho_{\tau}(\mono{\vec{t}}[\rho_{\tType}]) = \rho_{\tau}(\mono{\vec{t'}}[\rho_{\tType}])$. This is an
  easy induction, given that for function symbols, we have the same property as for
  predicates, and that $\rho(\vec{t}) = \rho(\vec{t'})$ so the term part $\rho_{\tau}$ coincides.

  \paragraph{Case: $\alpha$-, $\beta$-rules.} This is a direct application of the induction
  hypothesis.

  \paragraph{Case $\gamma_{\tType}$-rules.} Because each formula corresponds to a specific
  reintroduction of the formula $\forall(\alpha : \tType).\ \tff{F}$, it is easy to know on which
  formula the rule must be applied by simply looking at $\rho_{\tType}(\tff{F})$; thus, the
  induction hypothesis can be applied here.

  \paragraph{Case $\delta_{\tType}$-rules.} As such formulas cannot be reintroduced, there is
  actually a single valuation for $\alpha$ which is the Skolemized type. Hence, $T$ is not
  modified by the substitution and we can conclude by the induction hypothesis.

  \paragraph{Cases: $\delta$-rules.} By induction hypothesis, we get that
  $T$ which has only $\mono{F}[\rho_{\tType}]$ is a closed tableau. In these cases, the
  context is simply weakened with some additional formulas, which does not change the fact
  that there is a contradiction on the branch.

  \paragraph{Cases: $\gamma$-rules.} By induction hypothesis, one of the branches is
  closed. The other branch, which contains $\neg\isOfType{\tau}(X)$ can also be
  closed: $X \in \mathrm{dom}(\rho)$ as $\rho$ is a closed substitution and $X$ appears as a
  free variable in $T$; hence, it is mapped to an actual term in $\rho$. Consequently,
  $\isOfType{\tau}(\rho_{\tau}(X)) \in \Gamma$ which is at the root of the translated tableau,
  so there is a contradiction on this branch with the global substitution $\rho$ (which
  closes all branches).

\end{proof}

Finally, we argue that, even though we have swept some technicalities under the rug, doing
this translation is still valid; and indeed gives us soundness.

\begin{lemma}\label{lem:trivial-ext-adequacy}
  If $\wfterm{\Sigma}{\cdot}{\tff{F}}{o}$ and $\interpTff{I}[\xi][\theta](\tff{F})$, then
  $\mono{\interpTff{I}[][\theta]}_{\xi}(\mono{\tff{F}}[\rho]) \implies \mono{\interpTff{I}[][\theta]}_{\xi}(\Gamma \cup \setof{\mono{\tff{F}}[\rho]})$.
\end{lemma}

\begin{proof}
  Every formula in $\Gamma$ is $\isOfType{\rho(\tau)}(\rho(X))$, which are always true in any
  interpretation of \tff{F} by well-typedness of \tff{F}. Hence, we want to show a
  tautology, which is true by definition.
\end{proof}

\begin{rmk}
  We may be adding Skolem symbols in $\Gamma$. We do so without loss of generality, as we could
  simply introduce fresh free variables for each element in the domain of $\rho_{\tau}$ and make
  them map to their previous free variable; \ie{}
  $\rho' \triangleq \rho_{\tau} \cup \setof{Y \mapsto X \mid X \in \mathrm{dom}(\rho_{\tau}) \wedge Y~\text{fresh}}$. In this way, we
  do not alter the language of the proof and we can still close all the branches.
\end{rmk}

\subsection{Additional Proofs for the Completeness Theorem}
\label{sec:additional-proofs-completeness}

In order to translate a first-order proof of an erased rank-1 polymorphic formula, it
suffices to (i) apply the $\delta_{\tType}$ rules---which can always be done
first as type-polymorphism is prenex---(ii) verify that the global unifier is a valid
substitution; and (iii) infer the actual value of typed free variables. But first, we need
some properties on valid substitutions.

\begin{lemma}[Composition of Valid Substitutions is Valid]\label{lem:compose-valid-subst}
  If $\wfsubst{\Gamma}{\sigma_1}{\Delta}$ and $\wfsubst{\Delta}{\sigma_2}{\Xi}$, then $\wfsubst{\Gamma}{\sigma_2 \circ \sigma_1}{\Xi}$
\end{lemma}
\begin{proof}
  If $\wfterm{\Sigma}{\Xi}{C}{\tau}$ then
  $\wfterm{\Sigma}{\Delta}{C\sigma_2}{\tau\sigma_2}$ by validity of $\sigma_2$. Moreover, by validity of
  $\sigma_1$, $\wfterm{\Sigma}{\Gamma}{(C\sigma_2)\sigma_1}{(\tau\sigma_2)\sigma_1}$. Consequently, $\sigma_2 \circ \sigma_1$ is valid.
\end{proof}

We start by showing point (ii). As a global unifier is a composition of closing
substitution, and that composing valid substitution yields a valid substitution, we simply
show that the closing substitution of each branch is valid. Moreover, if a branch is
closed by unifying \fol{F} and $\neg\fol{G}$, then they share a common predicate symbol
$P$ such that
$(P : \forall \alpha_1, \ldots, \alpha_k.\ \tau_1 \times \cdots \times \tau_n \to o) \in \Sigma$. Hence, we show that:

\def\?{\stackrel{?}{=}}

\begin{figure}[!thb]
  \centering
  \begin{align*}
    \{t \? t\} \cup \mathcal{P}, \sigma  \qquad&\longrightarrow \qquad \mathcal{P}, \sigma \\
    \{f(\vec{t}) \? f(\vec{u})\} \cup \mathcal{P}, \sigma  \qquad&\longrightarrow \qquad \bigcup_{i \leq k}\{t_i \? u_i\} \cup \mathcal{P}, \sigma \\
    \{X \? t\} \cup \mathcal{P}, \sigma  \qquad&\longrightarrow \qquad \mathcal{P}[X \mapsto t],  \sigma \circ [X \mapsto t] & \text{if}~X \not\in \mathrm{fv}(t) \\
    \{t \? X\} \cup \mathcal{P}, \sigma  \qquad&\longrightarrow \qquad \{X \? t\} \cup \mathcal{P}, \sigma \\
    \{f(\vec{t}) \? g(\vec{u})\} \cup \mathcal{P}, \sigma  \qquad&\longrightarrow \qquad \bot \\
    \{X \? t\} \cup \mathcal{P}, \sigma  \qquad&\longrightarrow \qquad \bot & \text{if}~X \in \mathrm{fv}(t)
  \end{align*}
  \caption{Unification algorithm as a rewrite system. Priority on rule application follows this order.}
  \label{fig:unification}
\end{figure}

\begin{lemma}\label{lem:subst-is-valid}
  If $\sigma$ is a substitution that comes from the unification of two well-typed literals,
  then $\wfsubst{\cdot}{\sigma}{\Gamma}$.
\end{lemma}

\begin{proof}
  We generalize the statement and show that the rewriting system in
  \cref{fig:unification}---that defines the unification algorithm---has subject reduction if
  it succeeds. More precisely, we show that if $\mathcal{P}$ is a well-typed unification problem and
  $\sigma$ a valid substitution; and if
  $\mathcal{P}, \sigma \longrightarrow \mathcal{P}', \sigma'$, then $\mathcal{P}'$ is well-typed and
  $\sigma'$ is valid by well-founded induction. There are four cases.
  \begin{itemize}
  \item If the rewrite step is a trivial step, \ie{} between $t$ and itself, then it
    suffices to apply the induction hypothesis.
  \item If the rewrite step is a decomposition step, \ie{} between $f(\vec{t})$ and
    $f(\vec{u})$, then we know that $t_i$ has the same type as $u_i$ by inversion over the
    well-typedness of $f(\vec{t})$ and $f(\vec{u})$. Hence, the resulting unification
    problem stays well-typed. As the substitution does not change, it is still valid.
  \item If the rewrite step is a variable substitution, \ie{}
    $\mathcal{P} = \{X \? t\} \cup \mathcal{P}'$, it means that $X$ and $t$ have the same type by hypothesis
    and thus $[X \mapsto t]$ is a valid substitution. By definition, substituting by a valid
    substitution preserves typing so $\mathcal{P}'[X \mapsto t]$ is well-typed, and by
    \nameref{lem:compose-valid-subst}, $[X \mapsto t] \circ \sigma$ is also valid.
  \item If the rewrite step is a swap from $t \? X$ to $X \? t$, then we simply apply the
    induction hypothesis.
  \end{itemize}

  This more generic version applies to our case: our starting unification problem is
  $\{ P(\erasure{\vec{\sigma}}[][], \vec{t}) \? P(\erasure{\vec{\tau}}[][], \vec{u}) \}$ which is
  well-typed; and our starting substitution is empty which is obviously valid.
\end{proof}

We wish to apply the previous lemma to claim that every substitution found on the closing
branches is valid, but one of its hypotheses requires well-typedness of the
literals. However, even though we know that the root formula is well-typed, we do not
know \emph{a priori} whether it is the case for all the resulting formulas. Consequently,
we need to show that the \emph{first-order} tableaux rules preserve typing.

\begin{lemma}[Tableaux Rules Preserve Typing]\label{lem:rules-pres-typing}
  If $\wfterm{\Sigma}{\Gamma}{\tff{F}}{o}$, then for every $\theta$, $\nu$ and first-order
  tableau-expansion rule $r$ over $\erasure{\tff{F}}$, there exists a $\Sigma'$ such that
  $\Sigma \subseteq \Sigma'$ and for every $\erasure{\tff{G}}$ that results from the application of
  $r$ on $\erasure{\tff{F}}$, $\wfterm{\Sigma'}{\Gamma}{\tff{G}}{o}$.
\end{lemma}

\begin{proof}
  By case analysis over the expansion rules.

  \paragraph{Case $\alpha$- and $\beta$-rules.} Trivial by inversion of the typing hypothesis.

  \paragraph{Case $\delta$-rules.} Let us take, w.l.o.g., the $\delta_{\exists}$-rule. Then
  $\tff{F} = \exists (x : \tau).\ \tff{G}$; and
  $\erasure{\tff{F}} = \exists x.\ \erasure{\tff{G}}$. The $\delta$-rule generates a new symbol
  $\delta_F$ and takes as parameters all the free variables in $\Gamma$ and the free type variables
  appearing in their types. Consequently, we want to show that
  $\wfterm{\Sigma'}{\Gamma}{\tff{G}[x \mapsto \delta_F(A_1, \ldots, A_k;X_1, \ldots, X_n)]}{o}$ for some
  $\Sigma'$. Moreover, by inversion on the typing hypothesis on $\tff{F}$, we know
  that $\wfterm{\Sigma}{\Gamma, x : \tau}{\tff{G}}{o}$. Making the substitution
  $[x \mapsto \delta_F(A_1, \ldots, A_k;X_1, \ldots, X_n)]$ valid simply requires that
  $\delta_F(A_1, \ldots, A_k;X_1, \ldots, X_n)$ has type $\tau$. But as $\delta_F$ is a fresh function symbol,
  \ie{} $\delta_F \not\in \Sigma$, we can simply set
  $\Sigma' \triangleq \Sigma, \delta_F : \Pi \alpha_1, \ldots, \alpha_k.\ \tau_1 \times \cdots \times \tau_n \to \tau$ where
  $X_i : \rho(\tau_i) \in \Sigma$, where $\rho = [\alpha_i \mapsto A_i]$. Hence,
  $\wfterm{\Sigma'}{\Gamma}{\tff{G}[x \mapsto \delta_F(A_1, \ldots, A_k;X_1, \ldots, X_n)]}{o}$ which concludes this case.

  \paragraph{Case $\gamma$-rules.} This case is similar, but we take
  $\Sigma' \triangleq \Sigma, X : \tau$ where
  $\tff{F} \triangleq \forall (x : \tau).\ \tff{G}$ and $X$ is the fresh free variable generated by applying
  the $\gamma$-rule.
\end{proof}

We can now show the key property of the completeness proof:
\translationToTyped*
\begin{proof}
  As \tff{F} is closed, we can set $\theta$ to be empty here. Actually, as
  $\tff{F} = \tff{$A_1$} \land \tff{$A_2$} \land \cdots \land \tff{$A_n$} \land \tff{$\neg
    G$}$ w.l.o.g., we can Skolemize the type bound variables of $\neg \tff{G}$ by the fact
  that they only appear in a prenex fashion, yielding $\neg \tff{G'}$. By the Skolemization
  theorem, the set $\fol{$\Gamma$} \triangleq
  \setof{\erasure{\tff{$A_1$}}, \erasure{\tff{$A_2$}}, \ldots,
    \erasure{\tff{$A_n$}}, \neg \erasure{\tff{G'}}}$ is equisatisfiable
  w.r.t. \erasure{\tff{F}}; hence, by soundness and completeness of first-order tableaux,
  we can translate a first-order tableau for \erasure{\tff{F}} to a first-order tableau of
  the conjunction of $\fol{$\Gamma$}$. This is necessary in order to ensure that no first-order
  term is parameterizing the Skolem symbols generated by type variables---in this case, we
  would not know how to translate the proof. The other benefit is that, as these terms are
  generated from a context without free variables, the Skolem types are constant.

  Now, let $(T, \rho)$ be the first-order closed tableau with root $\fol{$\Gamma$}$. The
  translation algorithm proceeds as follows.
  \begin{itemize}
  \item If $\tff{F} = \tff{$A_1$} \land \tff{$A_2$} \land \cdots \land \tff{$\neg G$}$, then apply
    an $\alpha_{\land}$ rule.
  \item Afterwards, apply all possible $\delta_{\neg\forall_{\tType}}$-rules; this mimics the first
    steps that we have to take to get to $\fol{$\Gamma$}$.
  \item Then, simply translate every rule of $(T, \rho)$ into a typed one: as there cannot be
    any $\delta_{\forall}$ on types, it means that we only have to elaborate the
    $\gamma_{\forall}$ into either $\gamma_{\forall_{\tType}}$ or
    $\gamma_{\forall_{\tau}}$. This is easy: in this case, it suffices to look at the type of the bound
    variable being erased.
  \end{itemize}

  Let us call $T'$ the tableau that is returned by this algorithm. To finish this proof,
  we need to give a global unifier to $T'$. First, by the combination of
  \cref{lem:subst-is-valid} and \cref{lem:rules-pres-typing}, the local substitution in
  the leaf of every branch is valid. Moreover, as the global unifier is a composition of
  all these local substitutions and as \nameref{lem:compose-valid-subst}, the global
  unifier $\rho$ is a valid \emph{first-order} substitution.

  By the fact that $\rho$ is a valid \emph{first-order} substitution, types are only unified
  with types; and terms are only unified with terms in it; even though these are both
  treated as first-order data. Consequently, $(T', \rho)$ is a valid closed typed tableau
  proof.
\end{proof}



\clearpage
\section{Theorems Proved by Goéland and by No Other Tableau-Based Prover}
\label{sec:appendix-experiments}

\cref{table:goeland_only} lists the theorems of the TPTP library that \goeland{} or \goelandplus{} proves and that none of \zenon{}, \zenonmodulo{}, and \princess{} proves (\cref{sec:comparison}).

\begin{table}[pos=h!]
    \begin{center}
        \small
        \begin{tabular}{|l|r|r|r|r|r|r|r|}
            \hline
            Problem & \goeland{} & \goelandplus{} & \zenon{} & \zenonmodulo{} & \princess{} & \eprover{} & \vampire{} \\ \hline
            GEO215+2 & 40.2 & -- & -- & -- & -- & 0.1 & 0.0 \\
            KRS257+1 & -- & 0.3 & -- & -- & -- & 0.0 & 0.0 \\
            KRS258+1 & -- & 0.1 & -- & -- & -- & 0.0 & 0.2 \\
            KRS259+1 & -- & 1.9 & -- & -- & -- & 0.0 & 0.0 \\
            KRS261+1 & -- & 0.2 & -- & -- & -- & 0.0 & 0.0 \\
            KRS262+1 & -- & 0.8 & -- & -- & -- & 0.0 & 0.0 \\
            SET010+3 & -- & 12.1 & -- & -- & -- & 20.6 & 0.1 \\
            SET011+3 & 10.1 & 0.0 & -- & -- & -- & 1.0 & 0.1 \\
            SET071+1 & -- & 1.6 & -- & -- & -- & 0.0 & 0.0 \\
            SET143+3 & -- & 0.0 & -- & -- & -- & 3.8 & 0.0 \\
            SET144+3 & -- & 5.6 & -- & -- & -- & 46.1 & 0.1 \\
            SET159+3 & -- & 0.8 & -- & -- & -- & 4.7 & 0.0 \\
            SET169+3 & 19.4 & 1.1 & -- & -- & -- & -- & 0.1 \\
            SET171+3 & -- & 0.6 & -- & -- & -- & -- & 0.1 \\
            SET587+3 & -- & 20.5 & -- & -- & -- & 0.0 & 0.0 \\
            SET606+3 & -- & 0.1 & -- & -- & -- & 2.0 & 0.1 \\
            SET607+3 & 7.1 & 0.0 & -- & -- & -- & 3.1 & 0.0 \\
            SET610+3 & -- & 0.1 & -- & -- & -- & 18.2 & 0.0 \\
            SET611+3 & -- & 11.9 & -- & -- & -- & 0.1 & 0.0 \\
            SET612+3 & -- & 0.0 & -- & -- & -- & 21.1 & 0.1 \\
            SET613+3 & -- & 0.0 & -- & -- & -- & -- & 0.1 \\
            SET614+3 & -- & 0.0 & -- & -- & -- & 15.2 & 0.1 \\
            SET615+3 & 26.0 & 0.0 & -- & -- & -- & 15.9 & 0.1 \\
            SET634+3 & -- & 0.0 & -- & -- & -- & 5.7 & 0.0 \\
            SET636+3 & -- & 48.1 & -- & -- & -- & 0.0 & 0.0 \\
            SET637+3 & -- & 6.6 & -- & -- & -- & 0.0 & 0.0 \\
            SET959+1 & -- & 98.5 & -- & -- & -- & 0.0 & 0.0 \\
            SEU142+1 & 6.7 & -- & -- & -- & -- & 0.0 & 0.0 \\
            SEU281+1 & -- & 16.8 & -- & -- & -- & 0.0 & 0.0 \\ \hline
        \end{tabular}
    \end{center}
    \caption{Theorems proved by \goeland{} or \goelandplus{} and by none of \zenon{}, \zenonmodulo{}, and \princess{}, with the time (s) of each prover (a dash when it does not prove the theorem).}
    \label{table:goeland_only}
\end{table}

\end{document}